\documentclass[10pt, oneside]{article}
\usepackage[margin=1in]{geometry}

\usepackage[utf8]{inputenc}
\usepackage{xparse}
\usepackage[normalem]{ulem}

\usepackage{slashed}

\usepackage[most,breakable]{tcolorbox}
\usepackage{changepage}
\usepackage{microtype}
\newtcolorbox{myframe}[1][]{
  enhanced,
  arc=0pt,
  outer arc=0pt,
  colback=white,
  boxrule=0.8pt,
  #1
}

\newcommand{\figfont}{\rmfamily}
\newcommand{\figbf}{\fontseries{b}\selectfont}
\DeclareFontFamily{OT1}{figrm}{}
\DeclareFontShape{OT1}{figrm}{m}{n}{<-> cmr8}{}
\newcommand{\figtiny}{\fontencoding{OT1}\fontfamily{figrm}\fontsize{4.8}{6}\selectfont}

\usetikzlibrary{calc}

\newtcolorbox{algbox}{breakable,colback=gray,colframe=gray,standard jigsaw,opacityback=0.15,opacityframe=0.5,boxrule=0.75pt,before upper={\parindent15pt}}
\allowdisplaybreaks

\usepackage{amsmath, amsthm, amssymb, wasysym, verbatim, bbm, color, graphics, geometry, tikz, braket, tikz-cd}
\usepackage{algorithm2e,setspace}

\usepackage{dsfont}

\usepackage{multirow}
\usepackage{tablefootnote}

\DeclareMathOperator{\Tr}{Tr}
\DeclareMathOperator{\poly}{poly}

\DeclareMathOperator{\polylog}{polylog}

\DeclareMathOperator{\supp}{supp}

\newcounter{relctr} %

\AtBeginDocument{}

\usepackage[sorting=nyt, backend = bibtex, style=alphabetic, maxbibnames=100, backref]{biblatex}

\usepackage{float}
\usepackage{needspace}
\usepackage{placeins}
\usepackage{keytheorems}
\usepackage[colorlinks=true,linkcolor=blue,allcolors=blue]{hyperref}
\usepackage{zref-clever}
\zcsetup{cap=true,nameinlink=true}

\definecolor{boxBlue}{HTML}{3B6EA8}
\definecolor{boxTeal}{HTML}{2C7A7B}
\definecolor{boxAmber}{HTML}{B7791F}
\definecolor{boxRose}{HTML}{A23B72}
\definecolor{boxGray}{HTML}{718096}

\colorlet{thm-theorem}{boxBlue}
\colorlet{thm-prop}{boxBlue}
\colorlet{thm-cor}{boxBlue}
\colorlet{thm-namedtheorem}{boxBlue}
\colorlet{thm-lemma}{boxTeal}
\colorlet{thm-claim}{boxTeal}
\colorlet{thm-fact}{boxTeal}
\colorlet{thm-definition}{boxAmber}
\colorlet{thm-conv}{boxAmber}
\colorlet{thm-assumption}{boxRose}
\colorlet{thm-conjecture}{boxRose}
\colorlet{thm-remark}{boxGray}
\colorlet{thm-example}{boxGray}

\tcbset{
  thmbox/.style={
    enhanced jigsaw, breakable,
    arc=3pt, outer arc=3pt,
    colback=#1!4!white, colframe=#1!35!white, boxrule=0.5pt,
    left=8pt, right=8pt, top=5pt, bottom=5pt,
  },
}
\newcommand{\thmheadshade}{80}

\NewDocumentCommand\newthmbox{O{}O{}m}{%
  \newkeytheoremstyle{thmbox-#3}{%
    headfont=\bfseries\color{thm-#3!\thmheadshade!black},
    tcolorbox-no-titlebar={thmbox=thm-#3,#2},#1}}

\newthmbox{theorem}
\newthmbox{prop}
\newthmbox{cor}
\newthmbox{lemma}
\newthmbox{claim}
\newthmbox{fact}
\newthmbox{definition}
\newthmbox{conv}
\newthmbox{assumption}
\newthmbox{conjecture}
\newthmbox{remark}
\newthmbox{example}

\newkeytheorem{theorem}[parent=section,style=thmbox-theorem]
\newkeytheorem{definition}[sibling=theorem,style=thmbox-definition]
\newkeytheorem{remark}[sibling=theorem,style=thmbox-remark]
\newkeytheorem{lemma}[sibling=theorem,style=thmbox-lemma]
\newkeytheorem{assumption}[sibling=theorem,style=thmbox-assumption]
\newkeytheorem{fact}[sibling=theorem,style=thmbox-fact]
\newkeytheorem{claim}[sibling=theorem,style=thmbox-claim]
\newkeytheorem{conjecture}[sibling=theorem,style=thmbox-conjecture]
\newkeytheorem{example}[sibling=theorem,style=thmbox-example]
\newkeytheorem{conv}[name=Convention,sibling=theorem,refname={Convention,Conventions},style=thmbox-conv]
\newkeytheorem{cor}[name=Corollary,sibling=theorem,refname={Corollary,Corollaries},style=thmbox-cor]
\newkeytheorem{prop}[name=Proposition,sibling=theorem,refname={Proposition,Propositions},style=thmbox-prop]

\newkeytheoremstyle{named}{
  inherit-style=thmbox-theorem, headformat=\NOTE,
  notebraces={}{}, noteseparator={}, notefont=\bfseries,
  headfont=\bfseries\color{thm-namedtheorem!\thmheadshade!black},
  tcolorbox-no-titlebar={thmbox=thm-namedtheorem},
}
\newkeytheorem{namedtheorem}[style=named,numbered=false]

\usepackage{todonotes}

\usepackage{caption}
\usetikzlibrary{decorations.pathmorphing}
\usetikzlibrary{cd,shapes.geometric}
\tikzset{snake it/.style={decorate, decoration=snake}}

\usepackage{physics}

\newcommand{\polyloglog}{\operatorname{polyloglog}}
\newcommand{\loglog}{\operatorname{loglog}}

\newcommand{\CNOT}{\mathsf{CNOT}}
\newcommand{\Had}{\mathsf{H}}
\newcommand{\CCZ}{\mathsf{CCZ}}
\newcommand{\CZ}{\operatorname{CZ}}

\newcommand{\F}{\mathbb{F}_2}

\newcommand{\rowspan}{\operatorname{rowsp}}

\newcommand{\MAJ}{\mathsf{MAJ}}

\newcommand{\FANOUT}{\mathsf{FANOUT}}

\newcommand{\INIT}{\mathsf{INIT}}

\newcommand{\PAULIX}{\mathsf{X}}

\newcommand{\PAULIY}{\mathsf{Y}}
\newcommand{\PAULIZ}{\mathsf{Z}}
\newcommand{\IDENT}{\mathsf{I}}

\newcommand{\p}{\mathfrak{p}}

\newcommand{\inject}{\mathsf{INJECT}}
\newcommand{\EJECT}{\mathsf{EJECT}}

\newcommand{\baderrors}{\mathcal{B}}

\NewDocumentCommand\cqState{O{n_C}O{n_Q}}{%
  \ensuremath{\mathcal{CQ}\left(#1,#2\right)}
}

\NewDocumentCommand\gadget{}{\ensuremath{\mathsf{Gad}}}

\NewDocumentCommand\qcode{o}{\IfNoValueTF{#1}{\ensuremath{{\mathcal{Q}}}}{\ensuremath{{\mathcal{Q}^{(#1)}}}}}

\NewDocumentCommand\ccode{}{\ensuremath{\mathcal{C}}}
\NewDocumentCommand\compCodeType{o}{\ensuremath{\mathsf{CompCode}_{#1}}}
\NewDocumentCommand\qOp{}{\ensuremath{\mathsf{Op}}}

\NewDocumentCommand\weightenum{mm}{\ensuremath{\mathcal{W}{\left(#1;~#2\right)}}}

\NewDocumentCommand\ctype{o}{\IfNoValueTF{#1}{\ensuremath{{\mathsf{ctype}}}}{\ensuremath{{\mathsf{ctype}}_{#1}}}}

\NewDocumentCommand\fault{o}{%
  \IfNoValueTF{#1}
   {\ensuremath{\mathbf{f}}}
   {\ensuremath{\mathbf{#1}}}%
}

\usepackage{authblk}

\title{Factoring on noisy quantum computers \\without mid-circuit fresh qubits}
\author[1]{Anurag Anshu}
\author[1]{Sitan Chen}
\author[1,*]{Yunchao Liu\protect\footnotetext[1]{Currently at IBM Research.}}
\author[2,\textdaggerdbl]{\protect\\Quynh T. Nguyen\protect\footnotetext[3]{Corresponding: \protect\href{mailto:thequynhqb@pm.me}{thequynhqb@pm.me}.}}
\author[2,{\textdagger}]{Christopher A. Pattison\protect\footnotetext[2]{Currently at Atom Computing.}}
\affil[1]{Harvard University}
\affil[2]{UC Berkeley}
\date{}

\makeatletter
\renewcommand\paragraph{\@startsection{paragraph}{4}{\z@}%
  {1.2ex \@plus .5ex \@minus .2ex}%
  {-1em}%
  {\normalfont\normalsize\bfseries}}
\makeatother

\begin{document}

\maketitle
\thispagestyle{empty}

\begin{abstract}
In the theory of quantum fault tolerance, mid-circuit fresh qubit initializations and classical feedback play the crucial role of removing the entropy generated by noise and hence keeping the computation alive. In fact, it has been unclear whether noisy quantum circuits without such primitives can offer computational advantage over classical computation. In this work, we show that any constant-depth quantum computation with unbounded fan-out gates ($\mathsf{QNC}^0_f$) can be simulated by such a noisy quantum circuit. As a corollary, we show that factoring can be solved by a noisy quantum computer without mid-circuit fresh qubits or classical feedback. At the heart of our argument is a new method for the fault-tolerant preparation of a logical qubit with smaller depth overhead relative to Aharonov and Ben-Or's quantum concatenation scheme.

\end{abstract}

\newpage
\thispagestyle{empty}

\setcounter{tocdepth}{2}
\tableofcontents

\newpage
\pagenumbering{arabic}

\section{Introduction}

The power of noisy quantum computation has been one of the most widely
studied questions in the last decade.
Several experiments have been performed with noisy quantum devices
reporting evidence of quantum computational advantage~\cite{arute2019quantum,zhong2020quantum,kim2023evidence,
google2025observation,leviatan2026resolving,barron2026observable}, but the asymptotic computational complexity of these noisy experiments with finite noise are often shown to be classically tractable~\cite{gao2018efficient,Aharonov2023Polynomial,Schuster2025Polynomial,nelson2026polynomial}. This raises the question of whether the basic model of noisy quantum computation, with noisy initial states at the beginning, noisy quantum gates and final measurements~(\zcref{fig:headline}), can perform any task that is classically hard.

In principle, the theory of quantum fault tolerance \cite{shor1996fault, kitaev1997quantum, aharonov2008fault,knill1998resilient} allows one to simulate any quantum computation with a noisy quantum circuit, when noise is below a constant threshold. However, it requires initializing fresh qubits or measure-and-feedback control in the middle of the quantum circuit. The necessity of mid-circuit fresh qubits for performing hard computations comes from the circuit depth overhead of quantum fault tolerance: to encode an $n$-qubit constant-depth quantum circuit that is classically hard to simulate, existing schemes of Aharonov and Ben-Or~\cite{aharonov2008fault} gives a fault tolerant circuit of depth $\polylog(n)$,\footnote{It is shown that constant depth Clifford circuits can be implemented fault tolerantly in constant depth~\cite{bravyi2020noisy}. To our knowledge, these techniques do not apply to classically-hard quantum circuits.} and mid-circuit fresh qubits are necessary to prevent entropy from overwhelming the computation.

What happens to quantum computation when we do not allow fresh qubit initialization and mid-circuit feedback control? It was shown in \cite{aharonov1996limitations} that such noisy circuits can survive for at most logarithmic depth due to fast increase in entropy. Further, \cite{aharonov1996limitations} also showed that a noisy quantum circuit on $n$ qubits with $O(\log n)$ depth that uses mid-circuit fresh qubits can be simulated by initializing fresh qubits at the beginning, with polynomial qubit overhead. So far there has been no evidence that this model can perform a computation that is asymptotically classically intractable.
The crux is therefore to construct a new fault tolerance scheme that encodes hard computations as a log-depth noisy quantum circuit.\footnote{This basic model of noisy quantum circuits is consistent with current noisy intermediate-scale quantum (NISQ) experiments. Ref.~\cite{chen2023complexity} defines a complexity class $\mathsf{NISQ}$ which gives classical computer oracle access to a noisy quantum circuit. In this work we will directly use the terminology ``log-depth noisy quantum circuit''. Note that our work is about the computational complexity of this model, and does not address the power of finite-size NISQ experiments.}

\subsection{Main results}

In this work, we show that $\mathsf{QNC}^0_f$ -- the class of problems solvable by constant-depth quantum circuits augmented with unbounded fanout gates -- can be efficiently simulated by log-depth noisy quantum circuits. This class remarkably contains a myriad of quantum algorithms and tasks: arithmetic circuits~\cite{hoyer2005quantum}, random circuit sampling~\cite{bremner2011classical, hangleiter2023computational, gheorghiu2026verifiable}, pseudorandom unitaries~\cite{foxman2025random}, variational algorithms~\cite{mcclean2016theory, farhi2014quantum}, QMA circuits~\cite{rosgen2007distinguishing,anshu2024circuit}, quantum learning subroutines~\cite{huang2021quantum}, topologically ordered state preparation~\cite{tantivasadakarn2023hierarchy}, quantum Fourier transform, and remarkably, (the quantum part of) Shor's algorithm~\cite{cleve2000fast, hoyer2005quantum}. As a result, this establishes that, under computational assumptions, noisy quantum circuits without any fresh qubits or mid-circuit measurements are already capable of demonstrating verifiable quantum advantage, at least in principle.

More specifically, we consider the following model of computation which characterizes noisy quantum devices.
\begin{enumerate}
  \item \textbf{Noisy state preparation at the start.} The quantum devices have a fixed number of qubits
and cannot bring in fresh qubits during the computation. This means that the device
must prepare all qubits at the start.
\item \textbf{Noisy quantum gates.} The device can execute noisy single and two-qubit gates.
\item \textbf{Noisy measurement at the end.} The quantum devices are limited to perform noisy measurements only at the end of the computation.
\end{enumerate}

In particular, this model does not allow mid-circuit qubit initializations, measurements, or classical computation and feedback. All fault tolerant procedures must be implemented within the noisy quantum circuit, including decoding and error correction. Notably, since we assume all quantum gates are subject to
noise, this means all qubits will accrue entropy throughout the computation. We assume all-to-all connectivity, thus the results are consistent with recent classical algorithms for geometrically local noisy quantum circuits~\cite{nelson2026polynomial}.

To perform computation with this model, we consider the standard model of fault-tolerant simulation. Given the description of a logical quantum circuit, we use an efficient procedure to construct a fault-tolerant circuit, which is implemented with noise below a finite threshold. After collecting the noisy measurement outcomes at the end, an efficient decoding procedure gives a logical output sample that is within small total variation distance to the target output distribution.

Our main result shows that this model can simulate any quantum circuit in $\mathsf{QNC}_f^0$.
\begin{theorem}[Restatement of~\zcref{thm:fanout-ft}]
\label{thm:qncf0nisq}
    Any $n$-qubit quantum circuit in $\mathsf{QNC}^0_f$ can be efficiently simulated by a noisy quantum circuit on $\poly(n)$ qubits with depth $O(\log n)$, without using mid-circuit qubit initializations and measurements.
\end{theorem}

\providecommand{\figfont}{\rmfamily}\providecommand{\figbf}{\bfseries}\providecommand{\figtiny}{\tiny}
\providecolor{hfInk}{HTML}{1A1A1A}
\providecolor{hfBlue}{HTML}{2166AC}
\providecolor{hfBlueL}{HTML}{D6E3F2}
\providecolor{hfGreen}{HTML}{1B7837}
\providecolor{hfGreenL}{HTML}{DCEFD9}
\providecolor{hfPurple}{HTML}{7A5BC7}
\providecolor{hfPurpleL}{HTML}{E9E2FA}
\providecolor{hfGrey}{HTML}{6E6E6E}
\providecolor{hfGreyL}{HTML}{E0E0E0}
\providecolor{hfBg}{HTML}{F6F6F6}
\providecolor{hfFogA}{HTML}{EAEAEA}
\providecolor{hfFogB}{HTML}{CFCFCF}
\providecolor{hfFogC}{HTML}{ABABAB}
\providecolor{hfNoise}{HTML}{B2182B}
\providecolor{hfRed}{HTML}{B2182B}
\pgfdeclarehorizontalshading{hfband}{100bp}{color(0bp)=(hfBg); color(42bp)=(hfBg); color(64bp)=(hfFogA); color(80bp)=(hfFogB); color(100bp)=(hfFogC)}
\tikzfading[name=hffadein, left color=transparent!100, right color=transparent!0]
\begin{figure}[t]
\centering
\sbox0{%
\begin{tikzpicture}[x=1cm,y=1cm,font=\figfont\scriptsize,
  lbl/.style={font=\figfont\scriptsize},
  plet/.style={font=\figfont\figbf\normalsize,anchor=north west,inner sep=0pt},
  ar/.style={-{Stealth[length=4pt,width=3.4pt]},line width=0.8pt},
]
\def\hz{8.3}
\node[plet] at (0.0,5.2) {a};
\shade[shading=hfband,rounded corners=5pt] (0.95,0.55) rectangle (10.2,4.85);
\foreach \y in {0.95,1.45,1.95,2.45,2.95,3.45,3.95,4.45} \draw[white,line width=0.7pt,opacity=0.9] (0.95,\y) -- (10.2,\y);
\pgfmathsetseed{11}
\foreach \k in {1,...,320} {
  \pgfmathsetmacro{\xx}{6.0+4.15*sqrt(rnd)}
  \pgfmathsetmacro{\yy}{0.65+4.1*rnd}
  \pgfmathsetmacro{\rr}{0.012+0.02*rnd}
  \fill[white,opacity=0.6] (\xx,\yy) circle (\rr);
}
\foreach \y in {0.95,1.45,1.95,2.45,2.95,3.45,3.95,4.45} {
  \draw[hfInk!60,line width=0.5pt] (0.71,\y) -- (0.95,\y);
  \fill[white] (0.62,\y) circle (0.085); \draw[hfInk,line width=0.6pt] (0.62,\y) circle (0.085);
}
\node[lbl,rotate=90,text=hfInk] at (0.27,2.7) {$|0\rangle^{\otimes N}$ at depth $0$};
\begin{scope}
  \clip[rounded corners=4pt] (1.15,1.0) rectangle (10.15,2.2);
  \fill[hfGreyL] (1.15,1.0) rectangle (10.2,2.2);
  \def\Lc{13.6}
  \foreach \k/\y/\sh in {0/1.88/62,1/1.6/48,2/1.34/36,3/1.1/26} {
    \pgfmathtruncatemacro{\m}{3^\k}
    \pgfmathsetmacro{\g}{0.05/(1+\k)}
    \foreach \i in {1,...,\m} {
      \pgfmathsetmacro{\xa}{1.27+(\i-1)*\Lc/\m+\g}
      \pgfmathsetmacro{\xb}{1.27+\i*\Lc/\m-\g}
      \fill[hfGrey!\sh,rounded corners=0.8pt] (\xa,\y) rectangle (\xb,\y+0.2);
    }
  }
  \fill[hfFogC,path fading=hffadein] (\hz-0.4,1.0) rectangle (10.2,2.2);
  \pgfmathsetseed{5}
  \foreach \k in {1,...,90} {
    \pgfmathsetmacro{\xx}{\hz+1.9*sqrt(rnd)}
    \pgfmathsetmacro{\yy}{1.03+1.14*rnd}
    \fill[white,opacity=0.7] (\xx,\yy) circle (0.02);
  }
\end{scope}
\node[lbl,anchor=west,text=hfGrey] at (1.15,2.43) {{\figbf concatenated codes}\quad depth $\mathrm{polylog}\,N$};
\def\tau{0.42}\def\T{2.2}\def\ls{3.5}
\fill[white,opacity=0.92,rounded corners=4pt] (1.15,3.0) rectangle (6.55,4.22);
\foreach \j in {0,...,6} {
  \pgfmathsetmacro{\xs}{1.3+\j*\tau}
  \pgfmathsetmacro{\yb}{4.05-\j*0.08}
  \fill[hfPurple!80,rounded corners=0.6pt] (\xs,\yb) rectangle ++(\T,0.052);
}
\fill[hfBlueL,rounded corners=1pt] (1.3,3.12) rectangle (\ls-0.04,3.44);
\foreach \j in {0,...,6} {
  \pgfmathsetmacro{\xs}{\ls+\j*\tau}
  \fill[hfBlue,rounded corners=1pt] (\xs,3.12) rectangle ++(\tau-0.05,0.32);
  \fill[hfGreen] (\xs+0.06,3.49) rectangle ++(\tau-0.17,0.035);
}
\draw[hfInk,line width=0.8pt,rounded corners=4pt] (1.15,3.0) rectangle (6.55,4.22);
\node[lbl,anchor=west,text=hfInk] at (1.15,4.45) {{\figbf this work}\quad depth $O(\log N)$};
\draw[hfInk,line width=0.6pt] (6.55,3.28) -- (6.67,3.28);
\draw[fill=white,draw=hfInk,line width=0.6pt] (6.67,3.1) rectangle (7.09,3.46);
\draw[hfInk,line width=0.5pt] (6.75,3.17) arc (180:0:0.13);
\draw[hfInk,-{Stealth[length=2pt]},line width=0.5pt] (6.88,3.17) -- (6.99,3.37);
\draw[hfNoise,densely dashed,line width=0.9pt] (\hz,0.55) -- (\hz,4.85);
\node[lbl,text=hfNoise,anchor=south] at (\hz,4.9) {noise horizon};
\node[lbl,text=hfNoise,align=center] at (9.25,3.65) {maximally\\mixed};
\draw[ar,draw=hfNoise!75,line width=0.7pt] (2.25,5.02) -- (7.2,5.02);
\node[lbl,text=hfNoise,anchor=east] at (2.18,5.02) {entropy};
\draw[ar,draw=hfGrey] (0.95,0.3) -- (10.25,0.3);
\node[lbl,text=hfGrey,anchor=north] at (4.6,0.2) {circuit depth};
\draw[hfGrey,line width=0.6pt] (0.95,0.22) -- (0.95,0.38); \node[lbl,text=hfGrey,anchor=north] at (0.95,0.2) {$0$};
\draw[hfNoise,line width=0.6pt] (\hz,0.22) -- (\hz,0.38); \node[lbl,text=hfNoise,anchor=north] at (\hz,0.2) {$\sim\log N$};
\begin{scope}[xshift=10.85cm]
  \node[plet] at (-0.05,5.2) {b};
  \node[lbl,anchor=west,text=hfInk] at (0.25,5.04) {{\figbf no measurements, no fresh qubits}};
  \fill[hfBg,rounded corners=5pt] (0,0.55) rectangle (5.4,4.85);
  \draw[hfGrey!35,line width=0.5pt] (0.15,2.72) -- (5.25,2.72);
  \node[lbl,anchor=north west,text=hfGrey] at (0.2,4.72) {standard};
  \foreach \y in {3.05,3.3} \draw[hfGrey!70,line width=0.7pt] (0.3,\y) -- (5.2,\y);
  \draw[hfGrey!70,line width=0.7pt] (0.3,3.6) -- (1.22,3.6);
  \draw[hfGrey!70,line width=0.6pt] (0.9,3.3) -- (0.9,3.6); \fill[hfGrey!70] (0.9,3.3) circle (1.4pt);
  \draw[hfGrey!70,line width=0.6pt,fill=white] (0.9,3.6) circle (2.6pt);
  \draw[hfGrey!70,line width=0.6pt] (0.81,3.6) -- (0.99,3.6) (0.9,3.51) -- (0.9,3.69);
  \draw[fill=white,draw=hfRed,line width=0.8pt,rounded corners=1pt] (1.22,3.45) rectangle (1.6,3.75);
  \draw[hfRed,line width=0.5pt] (1.29,3.51) arc (180:0:0.12);
  \draw[hfRed,-{Stealth[length=2pt]},line width=0.45pt] (1.41,3.51) -- (1.5,3.68);
  \node[draw=hfRed,line width=0.8pt,fill=white,rounded corners=2pt,font=\figtiny,text=hfRed,inner xsep=0pt,inner ysep=2.5pt,minimum width=45.289pt,minimum height=0.38cm] (cc) at (2.55,4.27) {classical computer};
  \draw[hfGrey,double,double distance=1pt,line width=0.4pt] (1.41,3.75) |- (cc.west);
  \draw[hfGrey,double,double distance=1pt,line width=0.4pt] (cc.east) -| (3.65,3.43);
  \draw[fill=white,draw=hfGrey!80,line width=0.6pt,rounded corners=1pt] (3.5,2.93) rectangle (3.8,3.43);
  \node[font=\figfont\tiny,text=hfRed,anchor=east] at (4.38,3.6) {$|0\rangle$};
  \draw[hfRed,line width=0.8pt] (4.43,3.6) circle (2pt);
  \draw[hfGrey!70,line width=0.7pt] (4.5,3.6) -- (5.2,3.6);
  \draw[hfGrey!70,line width=0.6pt] (4.85,3.3) -- (4.85,3.6); \fill[hfGrey!70] (4.85,3.3) circle (1.4pt);
  \draw[hfGrey!70,line width=0.6pt,fill=white] (4.85,3.6) circle (2.6pt);
  \draw[hfGrey!70,line width=0.6pt] (4.76,3.6) -- (4.94,3.6) (4.85,3.51) -- (4.85,3.69);
  \node[lbl,anchor=north west,text=hfInk] at (0.2,2.6) {{\figbf this work}};
  \foreach \y in {1.9,2.04,2.18} {\fill[hfGrey] (0.3,\y) circle (1.3pt); \draw[hfGrey!80,line width=0.5pt] (0.3,\y) -- (4.15,\y) -- (4.43,2.04);}
  \fill[hfGrey] (4.43,2.04) circle (2.2pt);
  \draw[hfInk,line width=0.7pt] (4.43,2.04) -- (5.2,2.04);
  \foreach \y in {0.95,1.2} \draw[hfInk,line width=0.7pt] (0.3,\y) -- (5.2,\y);
  \draw[hfInk,line width=0.7pt] (0.3,1.5) -- (0.9,1.5);
  \draw[hfInk,line width=0.6pt] (0.9,1.2) -- (0.9,1.5); \fill[hfInk] (0.9,1.2) circle (1.4pt);
  \draw[hfInk,line width=0.6pt,fill=white] (0.9,1.5) circle (2.6pt);
  \draw[hfInk,line width=0.6pt] (0.81,1.5) -- (0.99,1.5) (0.9,1.41) -- (0.9,1.59);
  \draw[hfGreen,line width=0.8pt] (1.0,1.5) -- (1.3,1.5);
  \fill[hfGreenL,rounded corners=2pt] (1.3,1.3) rectangle (3.2,1.7);
  \draw[hfGreen,line width=0.8pt,rounded corners=2pt] (1.3,1.3) rectangle (3.2,1.7);
  \node[font=\figtiny,fill=hfPurpleL,draw=hfPurple,line width=0.6pt,rounded corners=2pt,inner sep=0pt,minimum width=15.266pt,minimum height=7.599pt,text=hfPurple!80!black] at (1.72,1.5) {inject};
  \foreach \i in {0,...,4} \fill[hfGreen] (2.2+0.19*\i,1.43) rectangle ++(0.14,0.14);
  \draw[hfGreen,line width=0.8pt] (3.2,1.5) -| (3.65,1.33);
  \draw[fill=white,draw=hfGreen,line width=0.7pt,rounded corners=1pt] (3.5,0.83) rectangle (3.8,1.33);
  \draw[hfInk,line width=0.6pt] (4.85,1.2) -- (4.85,2.04); \fill[hfInk] (4.85,1.2) circle (1.4pt);
  \draw[hfInk,line width=0.6pt,fill=white] (4.85,2.04) circle (2.6pt);
  \draw[hfInk,line width=0.6pt] (4.76,2.04) -- (4.94,2.04) (4.85,1.95) -- (4.85,2.13);
\end{scope}
\end{tikzpicture}}
\ifdim\wd0>\linewidth\resizebox{\linewidth}{!}{\usebox0}\else\usebox0\fi
\caption{\textbf{Fault-tolerant factoring without mid-circuit resets at lower depth.} Under noise (e.g. local depolarizing) and no fresh qubits, an $N$-qubit circuit approaches the maximally mixed state by depth $O(\log N)$~\cite{aharonov1996limitations, ben2013quantum}. (\textbf{a}) The standard schemes based on concatenated codes incur $\mathrm{polylog}\,N$ depth overhead and hence cannot be run without mid circuit initialization. Our construction adds new ingredients. It runs $\mathsf{QNC}^0_f$ circuits (like in the quantum part of Shor's algorithm) in depth $O(\log N)$: resource factories (purple) run ahead of the logical steps (blue), so their startup cost is paid only once, and every logical step costs $\mathrm{polyloglog}\,N$ depth overhead. (\textbf{b})~Standard fault tolerance (top) measures syndromes in the middle of the circuit, processes them on an external classical computer, and brings in fresh qubits (red). We copy each syndrome into a qubit that is thereafter used only as a classical bit, compute the decisions inside the circuit on repetition-code blocks entered through injection (purple), and apply them to the data. The fresh qubits $\ket{0}$ needed later come from the majority vote trick of~\cite{aharonov1996limitations}.}
\label{fig:headline}
\end{figure}
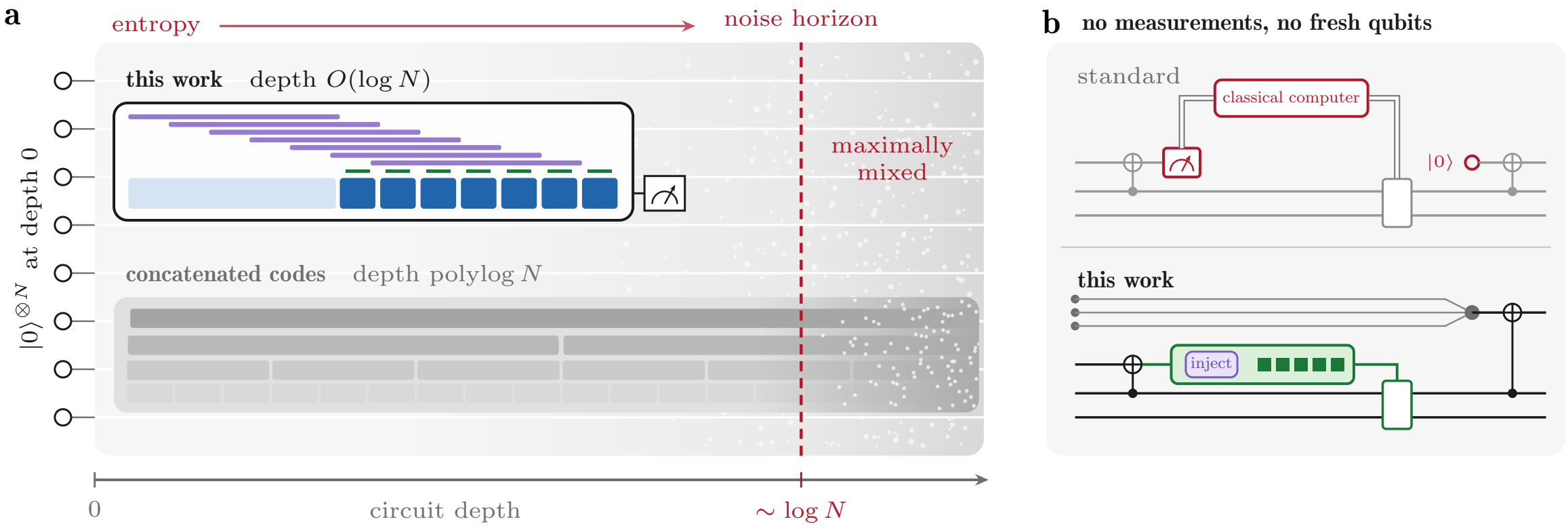

\begin{cor}[Restatement of~\zcref{cor:shor-log-depth}]\label{cor:factoring} Factoring can be solved using a noisy quantum computer with only the three components above.
\end{cor}

We achieve this result by a fault tolerance construction that gives very low depth overhead in quantum fault tolerance, resolving an open question of Aharonov and Ben-Or~\cite{aharonov2008fault}.\footnote{A similar result was claimed in \cite{ahn2004extending} without a complete proof. We have not been able to verify the correctness of their work. See our related works discussion.}

\begin{theorem}[Simplified statement of~\zcref{thm:main}] For any quantum circuit $C$ of width $W$ and depth $D=\poly(W)$, there is a fault-tolerant simulation $\overline C$ with width and depth
\begin{align*}
 \overline W& = W \cdot\polylog (WD),\notag\\
 \overline D& =  D\cdot\polyloglog (WD)
                          +O\left(\log WD \right).
\end{align*}
The circuit $\overline C$ uses only unitary gates and (mid-circuit) qubit initializations, and performs all measurements only at the end.
\end{theorem}

To obtain \zcref{thm:qncf0nisq}, we expand each fanout layer into $O(\log n)$ layers of $\CNOT$ gates. Since logical $\CNOT$ is transversal, each such layer has a constant-depth fault-tolerant implementation, so all fanouts together cost $O(\log n)$ physical depth. The full simulation, including state preparation and the gate injections, still has depth $O(\log n)$. At this total depth, the majority gadget of~\zcref{lem:delayed-initialization}, adapted from~\cite{aharonov1996limitations}, supplies each mid-circuit initialization from polynomially many qubits initialized at time zero. See~\zcref{fig:headline} for a description of this gadget.

\paragraph{Related works.}
The theoretical analysis of quantum fault tolerance was pioneered in the works \cite{shor1996fault, kitaev1997quantum, aharonov2008fault,knill1998resilient}, extending the well established classical theory \cite{von1956probabilistic,pippenger1985networks} to the quantum domain. In the efforts to improve the trade-offs for quantum fault tolerance, the works \cite{gottesman2013fault, fawzi2020constant} highlighted the role of good quantum LDPC codes. This direction has been extended further very recently in
\cite{yamasaki2024time,nguyen2024quantum} to obtain highly efficient space and time trade-offs. We crucially use the analytical techniques for composable fault tolerance developed in \cite{nguyen2024quantum, he2025composable} to prove the fault tolerance of our protocol; and rely on the recent constructions of quantum locally testable codes \cite{bafna2026good, chen2026cubical}.

The works~\cite{bombin2015single,takada2026doubly} reduces the quantum depth overhead but assumes mid-circuit measurements and noiseless classical computation.~\cite{paletta2024robust} constructs a fault-tolerant simulation of IQP circuits using one layer of measurements and classical adaptivity. The work~\cite{bergamaschi2024quantum} similarly considers low-depth fault-tolerant simulation of IQP circuits, but under a weaker model with only input noise.

There is a long line of work on measurement-free quantum error correction and fault tolerance~\cite{pazsilva2010fault,crow2016improved,ercan2018measurement,goto2023measurement,veroni2024optimized,butt2025measurement,veroni2025universal}, dating back to~\cite{aharonov2008fault}. This is motivated by experimental constraints~\cite{heussen2024measurement,perlin2023fault,cory1998experimental,schindler2011experimental,reed2012realization,butt2026demonstration}, where mid-circuit measurements and feed-forwarding their outcomes are slow compared with gates and may disturb nearby qubits, for example on trapped-ion and neutral-atom platforms. These works focus on finite-size quantum code and gadget constructions and experimental demonstrations rather than obtaining a full fault tolerance scheme (with the exception of \cite{aharonov2008fault}). They did not consider reductions of the asymptotic depth overhead or removal of mid-circuit fresh qubits.

Our core method of removing the need for classical computation is inspired by the work of~\cite{ahn2004extending}. In that work, the author proposed a fault-tolerant fanout gadget that is similar to our (ordinary) repetition code injection gadget (\zcref{lem:classical-injection-gadget}). However, the work did not justify what to do when the injection fails, which is a crucial technical component in our work (see~\zcref{prop:replicated-classical},~\zcref{prop:fully-quantum-np25}). It also did not show how to prepare logical states in low depth. This is critical for our $\mathsf{QNC}^0_f$ simulation result, which necessitates our stronger injection procedure below.

\subsection{Outline of fault tolerance scheme}
We now give an overview of the fault tolerance scheme.
\subsubsection{The polylog depth overhead barrier}
\label{sec:polylog}

First, we recall how the fault-tolerance scheme of Aharonov and Ben-Or~\cite{aharonov2008fault} incurs a polylogarithmic depth overhead. The scheme uses a concatenated code, in which  the fault-tolerant circuit is obtained by replacing each gate by a corresponding fault-tolerant gadget, \emph{recursively} $r$ times. The logical error rate suppresses doubly exponentially in $r$, and thus for a circuit of size $S=W\cdot D$, they need $r=\Theta(\loglog S)$ concatenation levels. On the other hand, even if a single elementary gadget has depth $c>1$, the depth of the final fault-tolerant gadget grows as $c^r = \polylog S$ (with the polynomial degree much larger than $1$). In fact, even initializing a single logical zero state with sufficiently small logical error requires a depth of $\polylog S$.

In the following, we give new constructions that prepare all initial logical $\ket{\bar 0}$ states in parallel in depth $O(\log S)$ and implement each subsequent layer of logical gates in depth $\polyloglog S$ once its resource states are ready. By preparing the resource states for later layers in advance, we pay the logarithmic preparation cost only once at the beginning.

\subsubsection{The framework of Nguyen and Pattison}

Our starting point is the recent fault-tolerant scheme of Nguyen and Pattison~\cite{nguyen2024quantum}. A key component of their scheme is a gadget that implements each logical operation in quantum depth $\polyloglog S$. Our setting differs from theirs in two important respects. First, they target \emph{constant space overhead}, which necessitates packing many logical qubits into each qLTC block of size\footnote{\cite{nguyen2024quantum} used the almost-good qLTCs of~\cite{dinur2024expansion}, which led to an additional $\polyloglog S$ factor in the block length. The recent constructions of good qLTCs~\cite{bafna2026good,chen2026cubical} allow us to take $n_L=O(\log S)$.} $n_L =\log^{1+o(1)}(S)$ and incurs a $\log^{1 + o(1)}(S)$ depth overhead in order to serialize and schedule logical operations within a block. In our construction, we prioritize depth and use only one logical qubit per qLTC block of size $n_L=O(\log S)$. This allows all logical gates in a layer to be executed in parallel, at the cost of a larger $\mathrm{polylog}\,S$ space overhead.
Second, \cite{nguyen2024quantum} crucially assumes \emph{noiseless auxiliary classical computation} alongside the quantum circuit, whereas we allow none, so that every classical step must be executed fault-tolerantly within the noisy quantum circuit.

Before describing how to modify the scheme of Nguyen and Pattison, we briefly recall a core technical ingredient from their work. \cite[Lemmas~3.4 and~3.5]{nguyen2024quantum} provide fault-tolerant logical preparation procedures for elementary states, including $\ket{\bar 0}, \ket{\bar +}$, stabilizer resource states for Clifford gates, and the magic CCZ state, to a target logical error $\epsilon$ in quantum depth $ \polylog(n_L, \log (1/\epsilon))$, with noiseless classical computation. With $n_L = O(\log S)$ and $\epsilon = 1/\poly(S)$, this gives $\polyloglog S$ quantum depth.
The key idea is to use the concatenation scheme of~\cite{aharonov2008fault} only for a simpler task: they first prepare many candidate copies of the desired qLTC encoded state in parallel using concatenation, but only to small \emph{constant} logical error. Since the qLTC encoder has $\poly(n_L)$ sites and depth $\polylog n_L$, this only needs $r = O(\log \log n_L)$ levels of concatenation and thus a total depth of $\polylog n_L$.

To further suppress the logical error rate from a small constant to $1/\poly(S)$, \cite{nguyen2024quantum} uses state distillation. A complication is that distillation operates on logical qubits, whereas a failed preparation can leave a candidate arbitrarily far from the codespace. This is where local testability plays a crucial role. They measure the qLTC checks on each candidate and use noiseless classical computation to route those with sufficiently few violated checks to the distillation circuit. By local testability, with high probability all accepted candidates lie within the correction radius of the code. An accepted candidate can still encode the wrong logical state. For example, in preparing $\ket{\bar 0}$, a candidate in the state $\ket{\bar 1}$ would pass every qLTC check. Distillation suppresses precisely these residual logical errors by processing many accepted candidates jointly. With the distilled resource states in hand, \cite{nguyen2024quantum} implement logical gates via gate teleportation. Both distillation and gate teleportation rely on noiseless classical computation to determine the appropriate corrections based on measurement outcomes.

\subsubsection{Removing classical computation}
To make use of the above gadgets for our purposes, the main challenge is to remove the need for noiseless auxiliary classical computation. We do this by using a classical fault-tolerant scheme that is based on repetition codes. While this idea seems natural, there are several technical challenges to make this work and to make sure the circuit depth overhead does not blow up. Below we outline the key components needed to construct our fault tolerant circuits for logical state preparation in $O(\log S)$ depth and gate teleportation with prepared resource states in $\polyloglog S$ depth.

\begin{enumerate}
    \item \textbf{Encoding raw syndrome bits.} The bits we need to perform classical computation on are given in unencoded form (such as the output of a syndrome measurement of the qLTC block). We need to inject these raw inputs, in low depth, to repetition code before we can use classical fault tolerance. After performing fault tolerant classical computation, we use the resulting repetition block directly to control a quantum operation, with its $j$-th bit acting only on the $j$-th coordinate of the target blocks.
    \item \textbf{Repetition code fault tolerance.} Once the classical inputs are encoded, repetition code fault tolerance uses transversal Toffoli gates followed by constant-depth repetition-code error correction and has constant depth overhead.
    \item \textbf{Protecting idle quantum code blocks.} The quantum code blocks must be protected while waiting for the classical computation to be performed. The underlying qLTC we use has constant-depth, measurement-free error correction circuit which can be used to maintain the quantum memory.
    \item \textbf{Accounting for $Z$ errors.} While classical fault tolerance controls $X$ errors, $Z$ errors can spread uncontrolledly within classical computation and could contaminate back the quantum code blocks. We show that this is not an issue by arguing that $Z$ errors on the classical controls contribute relative phases. After applying the controlled operations, we trace out the entire classical register, which removes the relative phases.
\end{enumerate}

\subsubsection{Quantum-classical interface}
The most delicate part of the above outline is the interface between quantum code blocks and fault tolerant classical computation, particularly:
\begin{enumerate}
    \item the injection of raw syndrome bits into the repetition code during state preparation;
    \item producing encoded control bits for gate teleportation.
\end{enumerate}
Realizing these components in low depth is not obvious since the quantum fault tolerance literature usually assumes noiseless classical computation.

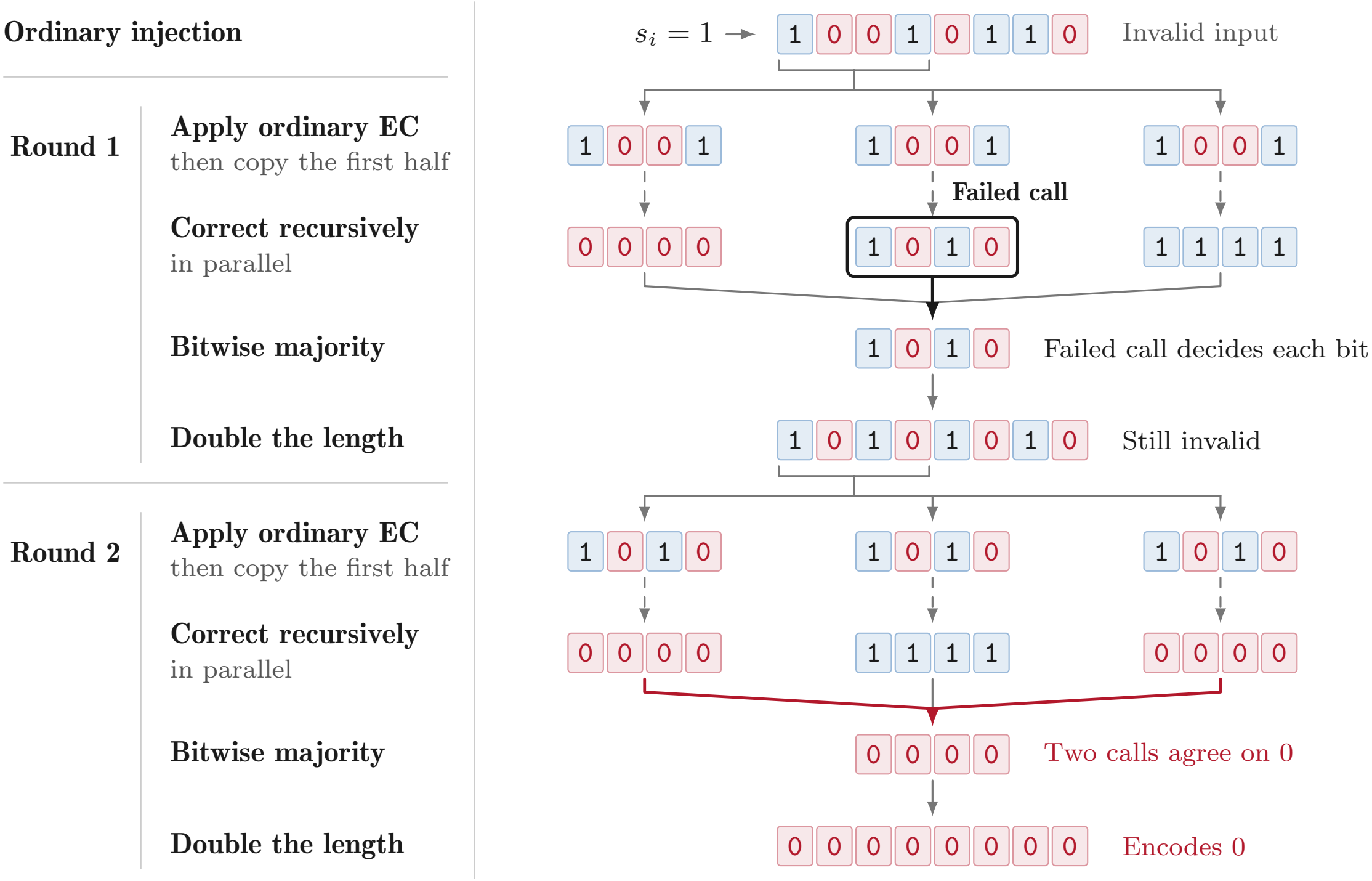
\begin{figure}[t]
\centering
\definecolor{frInk}{HTML}{1A1A1A}
\definecolor{frBlue}{HTML}{2166AC}
\definecolor{frRed}{HTML}{B2182B}
\definecolor{frGrey}{HTML}{555555}
\definecolor{frWire}{HTML}{777777}
\definecolor{frFail}{HTML}{1A1A1A}
\definecolor{frRule}{HTML}{CCCCCC}

\newcommand{\frBlock}[4]{%
  \foreach \frBit [count=\frJ] in {#4}
    \node[fr \frBit] at ({#1+12*(\frJ-(#3+1)/2)},#2) {\frBit};%
}
\newcommand{\frStage}[3]{%
  \node[anchor=west,align=left,text=frGrey] at (51,#1)
    {{\small\figbf\color{frInk}#2}\\[1pt]#3};%
}

\sbox0{%
\begin{tikzpicture}[
  x=1pt,y=-1pt,>=latex,
  every node/.style={font=\footnotesize\figfont,inner sep=0pt,
                     outer sep=0pt,text=frInk},
  wire/.style={draw=frWire,line width=.6pt,line join=round,line cap=round},
  bit/.style={font=\small\ttfamily,rounded corners=1pt,line width=.4pt,
              minimum width=10.8pt,minimum height=12pt},
  fr 1/.style={bit,fill=frBlue!12,draw=frBlue!45,text=frInk},
  fr 0/.style={bit,fill=frRed!10,draw=frRed!45,text=frRed},
  failed/.style={wire,draw=frFail,line width=.95pt},
  note/.style={anchor=west,text=frGrey},
  vote 0/.style={wire,draw=frRed,line width=.9pt}
]
  \draw[frRule,line width=.5pt] (144,0)--(144,268);
  \draw[frRule,line width=.5pt] (0,23)--(136,23) (0,147)--(136,147);
  \node[anchor=west,font=\small\figfont\figbf] at (0,10) {Ordinary injection};
  \node[font=\small] at (205,10) {$s_i=1$};
  \draw[wire,->] (221,10)--(230,10);
  \frBlock{284}{10}{8}{1,0,0,1,0,1,1,0}
  \node[note] at (342,10) {Invalid input};

  \foreach \frRound/\frY in {1/10,2/134}{
    \begin{scope}[yshift=-\frY pt]
      \node[font=\small\figfont\figbf] at (19,34) {Round \frRound};
      \draw[frRule,line width=.5pt] (42,22)--(42,131);
      \frStage{34}{Apply ordinary EC}{then copy the first half}
      \frStage{65}{Correct recursively}{in parallel}
      \node[anchor=west,font=\small\figfont\figbf] at (51,96) {Bitwise majority};
      \node[anchor=west,font=\small\figfont\figbf] at (51,124) {Double the length};

      \draw[wire] (237,8)--(237,11)--(283,11)--(283,8)
                  (260,11)--(260,17) (196,17)--(372,17);
      \foreach \frX in {196,284,372}{
        \draw[wire,->] (\frX,17)--(\frX,25);
        \ifnum\frRound=1
          \frBlock{\frX}{34}{4}{1,0,0,1}
        \else
          \frBlock{\frX}{34}{4}{1,0,1,0}
        \fi
        \draw[wire,->,dashed] (\frX,42)--(\frX,56);
      }
      \frBlock{196}{65}{4}{0,0,0,0}
      \ifnum\frRound=1
        \frBlock{284}{65}{4}{1,0,1,0}
        \frBlock{372}{65}{4}{1,1,1,1}
        \node[note,text=frFail,font=\footnotesize\figfont\figbf]
          at (290,48) {Failed call};
        \draw[failed,rounded corners=2pt] (258,56) rectangle (310,74);
        \foreach \frX in {196,372}
          \draw[wire] (\frX,73)--(\frX,77)--(284,82);
        \draw[failed,->] (284,74)--(284,87.5);
        \frBlock{284}{96}{4}{1,0,1,0}
        \node[note,text=frFail] at (318,96) {Failed call decides each bit};
        \frBlock{284}{124}{8}{1,0,1,0,1,0,1,0}
        \node[note,text=frFail] at (342,124) {Still invalid};
      \else
        \frBlock{284}{65}{4}{1,1,1,1}
        \frBlock{372}{65}{4}{0,0,0,0}
        \draw[wire] (284,73)--(284,82);
        \foreach \frX in {196,372}
          \draw[vote 0] (\frX,73)--(\frX,77)--(284,82);
        \draw[vote 0,->] (284,82)--(284,87.5);
        \frBlock{284}{96}{4}{0,0,0,0}
        \node[note,text=frRed] at (318,96) {Two calls agree on $0$};
        \frBlock{284}{124}{8}{0,0,0,0,0,0,0,0}
        \node[note,text=frRed] at (342,124) {Encodes $0$};
      \fi
      \draw[wire,->] (284,104)--(284,115);
    \end{scope}
  }
\end{tikzpicture}%
}%
\ifdim\wd0>\linewidth
  \resizebox{\linewidth}{!}{\usebox0}%
\else
  \usebox0%
\fi
\caption{\textbf{The recursive construction of friendly correction.} In each of two rounds, we apply ordinary error correction (EC) to the full block, discard the second half, and recursively correct three copies of the first half in parallel (dashed arrows). We then take their bitwise majority and double the block length. See Figure~\ref{fig:friendly-repetition-circuit} for a formal specification.
For a valid correctable input, ordinary EC leaves so few errors that the first half still encodes the same bit. For an invalid input, the three recursive calls may return different encoded bits, but as long as all three succeed, at least two must agree. Crucially, the two-round construction tolerates a single failed recursive call. In round~1 of this example, the two successful calls disagree, so the bitwise majority reproduces the failed call's output, \texttt{1010}. In round~2, all three calls succeed and two agree on $0$. The output consistently encodes the wrong bit, an error the qLTC test can tolerate. Had the failure occurred in round~2, the two successful calls would have preserved the bit established in round~1. The two rounds run sequentially at each level, giving the depth recurrence $D(n)=2D(n/2)+O(1)$ and hence
linear depth $D(n_L)=O(n_L)$.}
\label{fig:friendly-recursion}
\end{figure}

\paragraph{Friendly injection gadget.} Recall that during state preparation, we reject a candidate if the number of violated qLTC checks exceeds a certain threshold. To perform this test fault-tolerantly, we first need to encode each raw syndrome bit into a length-$n_L$ repetition code block.

There are two ways this encoding procedure can fail, with very different consequences. First, a block could encode the \emph{wrong} syndrome bit. Such an error changes the estimated number of violated checks by only one, and the qLTC test has enough slack to tolerate a small fraction of these errors. Second, a block could be far from both $0^{n_L}$ and $1^{n_L}$. Even a single such failure can have catastrophic consequences. To see why, suppose the number of violated checks is near the cutoff, so that the outcome of the test hinges on a single syndrome bit. If we naively copy this bit via ordinary injection by merely interleaving copying with error correction, an early copying fault can cause the test to return ``accept'' on some coordinates and ``reject'' on others. The routing circuit may then swap only part of the candidate block with a spare block.

To address this issue, we construct a \emph{friendly injection} gadget by post-processing the output of ordinary injection using a \emph{friendly error correction} procedure. At a physical error rate $\epsilon$ below threshold, the overall gadget encodes the wrong bit with probability at most $O(\epsilon)$, while the probability of producing a block far from both repetition codewords is exponentially small in $n_L$. The key ingredient, the friendly error correction, preserves the encoded bit of an already valid correctable block and, crucially, brings an \emph{arbitrary}, possibly invalid, input string close to some repetition codeword.

We emphasize that insisting that a failed gadget still output \emph{some} codeword is not new, going back at least to the fault-tolerant scheme of~\cite{aharonov2008fault}. In particular, see Section 4.8 therein, where they turn a failed gadget at one level of concatenation into a single logical error at the next. At a very high level, we are pursuing a similar strategy, but extra care must be taken to avoid the $\polylog S$ depth paid by~\cite{aharonov2008fault}. Importantly, we eschew recursive concatenation of the quantum code and instead focus on achieving friendliness solely over the classical repetition code registers. For this, we still require a recursively constructed gadget, using majority votes on smaller repetition code blocks, in a manner reminiscent of concatenated codes. One difference is that for the classical repetition code, the recursive construction we give has depth $O(n_L)$ instead of $\poly(n_L)$ \--- see~\zcref{fig:friendly-recursion} for an illustration of this procedure.
Furthermore, we only require this at full block length $n_L$ when testing candidate resource states, which is done ahead of time independently of the circuit computation and thus enters only \emph{additively} into the depth overhead.

\paragraph{Low-depth logical readout.} In gate teleportation, we need to determine the appropriate correction based on logical measurement outcomes. To perform a logical $X$ or $Z$ measurement, we first coherently record the $n_L$ physical readout bits in the corresponding basis in constant depth. A classical decoder then corrects the resulting word and computes the logical measurement outcome. We need the outcome encoded in a length-$n_L$ repetition block, with one control bit for each target qubit.

\begin{figure}[t]
\centering
\definecolor{roInk}{HTML}{1A1A1A}
\definecolor{roBlue}{HTML}{2166AC}
\definecolor{roRed}{HTML}{B2182B}
\definecolor{roGrey}{HTML}{555555}
\definecolor{roWire}{HTML}{777777}
\definecolor{roRule}{HTML}{CCCCCC}

\newcommand{\roFork}[4]{%
  \foreach \roX in {#1}{%
    \draw[ro wire] ({\roX-#4},#3) -- ({\roX-#4},#2)
                -- ({\roX+#4},#2) -- ({\roX+#4},#3);
    \fill[roInk!85] (\roX,#2) circle[radius=1.45pt];
  }%
}

\newcommand{\roPanel}[5]{%
  \begin{scope}[xshift=#1pt]
    \node[ro title] at (0,5) {#2};
    \node at (0,21) {$v_i=1$};
    \node[ro #4,minimum width=27pt,font=\small\ttfamily]
      (roRoot) at (0,44) {#3};
    \draw[ro arrow] (0,27) -- (roRoot.north);
    \draw[ro wire] (roRoot.south) -- (0,58);

    \roFork{0}{58}{71}{28}
    \roFork{-28,28}{71}{84}{14}
    \roFork{-42,-14,14,42}{84}{94}{7}

    \foreach \roBit [count=\roJ from 1] in {#5}{%
      \begin{scope}[shift={({14*\roJ-63},0)}]
        \node[ro #4] at (0,100) {\ifx?#4$?$\else$#4^b$\fi};
        \draw[ro arrow] (0,108) -- (0,128);
        \node[ro \roBit] at (0,136) {$\roBit^b$};
        \node at (0,151) {$D_{\roJ}$};
      \end{scope}
    }%
  \end{scope}%
}

\sbox0{%
\begin{tikzpicture}[
  x=1pt,y=-1pt,>=latex,
  every node/.style={font=\footnotesize\figfont,inner sep=0pt,
                     outer sep=0pt,text=roInk},
  ro title/.style={font=\small\figfont\figbf},
  ro stage/.style={anchor=west,font=\footnotesize\figfont\figbf},
  ro wire/.style={draw=roWire,line width=.58pt,line join=round,line cap=round},
  ro arrow/.style={ro wire,->},
  ro block/.style={minimum width=11.7pt,minimum height=12pt,
                   rounded corners=1.5pt,line width=.45pt,font=\footnotesize},
  ro 1/.style={ro block,draw=roBlue!50,fill=roBlue!10,text=roInk},
  ro 0/.style={ro block,draw=roRed!57,fill=roRed!10,text=roRed},
  ro ?/.style={ro block,draw=roGrey!90,fill=roGrey!4,text=roGrey,
               dash pattern=on 1.4pt off 1.05pt}
]
  \foreach \roY/\roStage/\roDepth in {
    31/Ordinary injection/{\log b},
    73/Protected fanout/{\log n_L},
    113/Friendly correction/b}{
    \node[ro stage] at (0,\roY) {\roStage};
    \node[anchor=west,text=roGrey] at (0,{\roY+10}) {$O(\roDepth)$};
  }
  \node[ro stage] at (0,151) {Decoder};
  \foreach \roSep in {77,195,313}
    \draw[roRule,line width=.4pt] (\roSep,0) -- (\roSep,157);

  \roPanel{136}{(a) Correct bit}{1111}{1}{1,1,1,1,1,1,1,1}
  \roPanel{254}{(b) Wrong bit}{0000}{0}{0,0,0,0,0,0,0,0}
  \roPanel{372}{(c) Invalid block}
    {\textcolor{roInk}{11}\textcolor{roRed}{00}}{?}{1,0,0,0,1,1,0,1}
\end{tikzpicture}%
}%
\ifdim\wd0>\linewidth
  \resizebox{\linewidth}{!}{\usebox0}%
\else
  \usebox0%
\fi
\caption{\textbf{Distributing one physical readout bit to $n_L$ decoders.} We take $b=4$ and $n_L=8$ for illustration and omit correctable errors; see Figure~\ref{fig:replicated-repetition} for a formal specification. At a physical error rate $\epsilon$ below threshold, the combined probability of (b) and (c) for any given readout bit is bounded by a small constant $O(\epsilon)$. In (a) and (b), the CNOT tree and friendly correction preserve the injected bit, even when it is wrong. In (c), each copy may be an arbitrary block ($?$). Correcting the copies separately can give different decoders different values at position $i$, as shown. Even then, each decoder sees at most one additional input error.}
\label{fig:readout-fanout}
\end{figure}
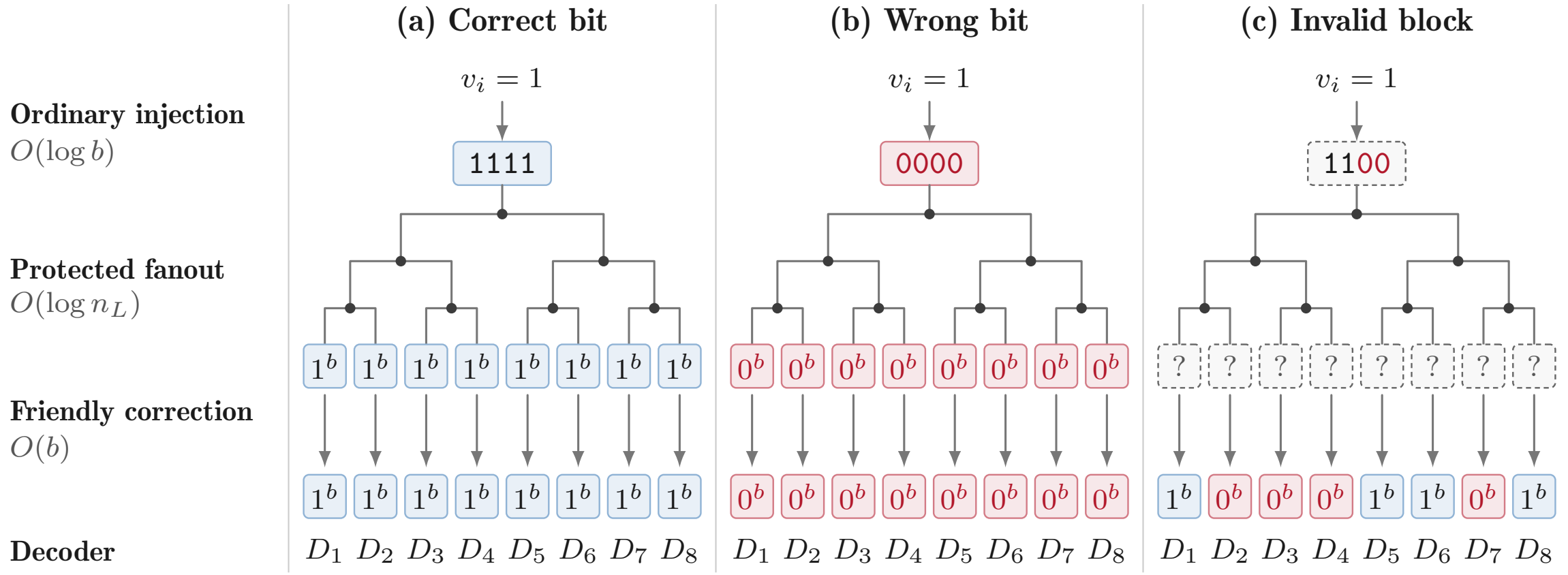

To run the decoder fault-tolerantly, we again need to inject each physical readout bit into a repetition block. Using the friendly injection gadget above would cost $O(n_L)$ depth at every teleportation. Here we give a more efficient construction that performs the entire readout procedure in only $O(\log n_L)$ depth (\zcref{fig:readout-fanout}).

The key observation is that the qLTC block has already undergone error correction, so the physical readout word lies well within the decoding radius. This allows us to tolerate precisely the kind of copying failure described above. Suppose we run $n_L$ copies of the classical decoder in parallel, one for each target qubit. An early copying fault could cause half the decoders to receive $0$ for the $i$-th readout bit and the other half to receive $1$, as illustrated in~\zcref{fig:readout-fanout}(c). This introduces at most one additional error in each decoder's input. Thus, even if injection or copying fails for a small constant fraction of the readout bits, all the resulting words decode to the correct logical bit.

We exploit this observation by using \emph{short} repetition blocks of length $b=\Theta(\log n_L)$ within each decoder. We first inject each physical readout bit into a short block by alternating copying and correction in depth $O(\log b)$. \zcref{fig:readout-fanout} illustrates three possible outcomes of this injection. A binary tree of fault-tolerant CNOTs then creates $n_L$ copies of each short block and distributes a copy to every decoder in $O(\log n_L)$ depth. Each decoder then applies friendly error correction to all its input blocks in parallel, which takes only $O(b)=O(\log n_L)$ depth. Even if injection or copying fails, friendly correction brings each affected block close to \emph{some} repetition codeword, which may differ across decoders. Crucially, by applying friendly correction \emph{after} copying, we ensure that a failure of friendly correction itself can affect only a single decoder.

Finally, each decoder computes the logical outcome fault-tolerantly in $O(\log n_L)$ depth. We \emph{eject} one bit from each decoder's output by repeatedly correcting and halving its short repetition block. These $n_L$ bits together form the desired repetition encoding. A failure within a single decoder, including its final ejection, can corrupt only one coordinate of this encoding. Below a constant noise threshold, the entire procedure therefore produces a correctable repetition encoding of the logical outcome in $O(\log n_L)=O(\log\log S)$ depth except with probability $2^{-\Omega(n_L)}$.

\paragraph{Total depth overhead.} We use the depth $O(n_L)$ friendly injection gadget only in the state-preparation factories. Since the resource states for each gate layer are known in advance, we can start each factory early enough for its resources to be ready when needed. Preparing the initial logical zeros and the first resource states takes $O(n_L)$ depth, after which each logical layer takes $\polylog n_L$ depth. With $n_L=O(\log S)$, the total depth is $O(\log S)+D\cdot\polyloglog S$.

\subsection*{Acknowledgements}

AA acknowledges
support through NSF Award Nos 2238836, 2430375 and a QCIS-FF: Quantum Computing \&
Information Science Faculty Fellow at Harvard University (NSF 2013303). SC was supported in part by NSF Award CCF-2430375. Most of this work was done while QTN was a PhD student at Harvard University, with support from NSF Award No 2238836.
CAP is formerly a Simons-CIQC postdoctoral fellow at the Simons Institute for the Theory of Computing, supported by NSF Grant CCF-231173, NSF QLCI Grant 2016245, and DOE grant DE-SC0024124.

\paragraph{Competing Interests.} CAP is an employee of Atom Computing.

\paragraph{AI disclosure.} All main ideas and main proofs are by the human authors. AI helped with generating figures and filling in some proof details.

\section{Preliminaries}\label{sec:prelim}
In this section we define basic notions of quantum codes and fault tolerance, the noise model and the weight-enumerator
framework~\cite{nguyen2024quantum} to analyze fault tolerance. We then define the gadget
interfaces used in \zcref{sec:classical-gadgets,sec:fully-quantum} and
explain how classical circuits are implemented without measurements.

\subsection{Notation}
Write $[n]=\{1,\ldots,n\}$ and $P(\Omega)$ for the power set
of a set $\Omega$. We work over the binary field $\F$.
For binary strings, $|x|$ is Hamming
weight, $d_H(x,y)=|x+y|$, and $d_H(x,C)=\min_{c\in C}|x+c|$.
The qubit Hilbert space is $\mathcal H_2$, and $\mathcal D(\mathcal H)$
denotes the density operators on $\mathcal H$. A quantum channel is
a completely positive, trace-preserving (CPTP) linear map on operators;
a \emph{superoperator} need not be CPTP. A superoperator is supported
on system $B$ if it acts trivially outside $B$. We write $\mathcal I_m$
for the identity channel on an $m$-qubit reference system.

\paragraph{Pauli matrices}
We use $\IDENT, \PAULIX, \PAULIY, \PAULIZ$ for the single-qubit Pauli matrices. The $n$-qubit Pauli group $\mathsf{PAULI}_n$ consists of operators $\alpha \, P_1 \otimes \dots \otimes P_n$ with $P_i \in \{\IDENT, \PAULIX, \PAULIY, \PAULIZ\}$ and $\alpha \in \{\pm 1, \pm i\}$. The \emph{support} $\supp(P)$ of a Pauli operator is the set of qubits on which it acts non-trivially, and its weight is $|P| = |\supp(P)|$. For $e \in \F^n$ we write $\PAULIX^e = \prod_{i : e_i = 1} \PAULIX_i$, and analogously $\PAULIZ^e$.

\subsection{Quantum codes}
We start with basic definitions of classical codes, locally testable codes, and quantum codes.
\begin{definition}[Classical linear codes]
An \emph{$[n,k,d]$ binary linear code} is a $k$-dimensional subspace
$C\subseteq\F^n$ whose minimum nonzero weight is $d$.
A \emph{parity-check matrix} $H\in\F^{r\times n}$ specifies $C=\ker H$.

A code $C$ is said to be \emph{$\Delta$-LDPC} if every row and column of $H$ has
weight at most $\Delta$. It is further said to be \emph{locally testable with soundness $\rho$}
if
\(
 \frac{|Hx|}{r}\ge \rho\,\frac{d_H(x,C)}{n}
 \) for all \(x\in\F^n\).
\end{definition}

Given $x\in\F^n$, the \emph{syndrome} of $x$ is the vector $Hx\in\F^r$, whose entries record which parity checks $x$ violates. Local testability ensures that the number of violated checks is at least proportional to the distance of $x$ from the code. In other words, a word violating few checks is close to the code, a property that general LDPC codes need not satisfy.

\begin{definition}[Quantum stabilizer and CSS codes]
    An $n$-qubit \emph{stabilizer code} is specified by an abelian subgroup $S \le \mathsf{PAULI}_n$ (the \emph{stabilizer group}) with $-\IDENT^{\otimes n} \notin S$. If $S$ has $n-k$ independent generators, the code encodes $k$ logical qubits.

    A \emph{CSS code} $\qcode = CSS(H_X, H_Z)$ is a stabilizer code specified by two binary matrices $H_X \in \F^{r_X \times n}$, $H_Z \in \F^{r_Z \times n}$ with $H_X H_Z^\top = 0$, whose stabilizer group is generated by the operators $\{\PAULIX^{h} \mid h \text{ row of } H_X\} \cup \{\PAULIZ^{h} \mid h \text{ row of } H_Z\}$. Its parameters are denoted $[[n, k, d]]$ where $k = n - \operatorname{rank} H_X - \operatorname{rank} H_Z$ and $d$ is the minimum weight of a nontrivial logical operator, i.e., $d = \min\{|v| \mid v \in \ker H_X \setminus \rowspan(H_Z) \text{ or } v \in \ker H_Z \setminus \rowspan(H_X)\}$.

    Each code $\mathcal Q$ is equipped with an encoding isometry
    $\mathrm{Enc}_{\mathcal Q}:\mathcal H_2^{\otimes k}\to\mathcal Q$, which we will often use to denote the encoding channel as a slight abuse of notation.
\end{definition}

\begin{definition}[Quantum LTC~\cite{aharonov2015quantum, eldar2017local}]
  A CSS code \(\mathcal{Q} =CSS(H_X,H_Z)\) is said to be \emph{\(\Delta\)-qLDPC} if \(H_X\) and \(H_Z\) have row and column weight at most \(\Delta\). It is further said to be \emph{\((\rho,\Delta)\)-qLTC} if the classical codes associated to parity-check matrices \(H_X\) and \(H_Z\) respectively are both locally testable with soundness \(\rho\).

  A family of quantum LTC codes is said to be \emph{good} if $k,d=\Theta(n)$ and $\rho, \Delta = \Theta(1)$.
\end{definition}

\begin{definition}[Stabilizer-reduced weight]
For a stabilizer code with stabilizer group $S$, set
$|P|_R=\min_{s\in S}|sP|$. An error $P$ is \emph{stabilizer-reduced} if
$|P|=|P|_R$. For a CSS code and binary errors $e_X,e_Z$, we use
\[
 |e_X|_R=\min_{h\in\rowspan(H_X)}|e_X+h|,
 \qquad
 |e_Z|_R=\min_{h\in\rowspan(H_Z)}|e_Z+h|.
\]
Their \emph{syndromes} are $H_Ze_X$ and $H_Xe_Z$, respectively.
\end{definition}

\subsection{Models of quantum computation}
We define the circuit models and the local stochastic noise model used in this work.
\begin{definition}[Static quantum circuit]
A \emph{static quantum circuit} has a fixed sequence of bounded-arity
gates from a discrete gate set $\mathsf G$, together with $\INIT$
(preparation of $\ket0$).
We may take $\mathsf G$ to be one- and two-qubit Clifford gates and
$\CCZ$. A depth-$D$, width-$W$ circuit is $C=C_D\cdots C_1$, where
each layer consists of operations on disjoint qubits and at most $W$
qubits are live at any time. The circuit has no auxiliary classical control and permits measurements only at the end of the computation. The connectivity of the circuit is unrestricted, and idle live
qubits undergo identity gates.
Initialization after the first layer is \emph{mid-circuit
initialization}.
\end{definition}

\begin{definition}[Dynamic quantum circuit]
A \emph{dynamic quantum circuit} may measure qubits during the computation and use a noiseless auxiliary classical circuit to choose subsequent quantum operations from the outcomes.
\end{definition}

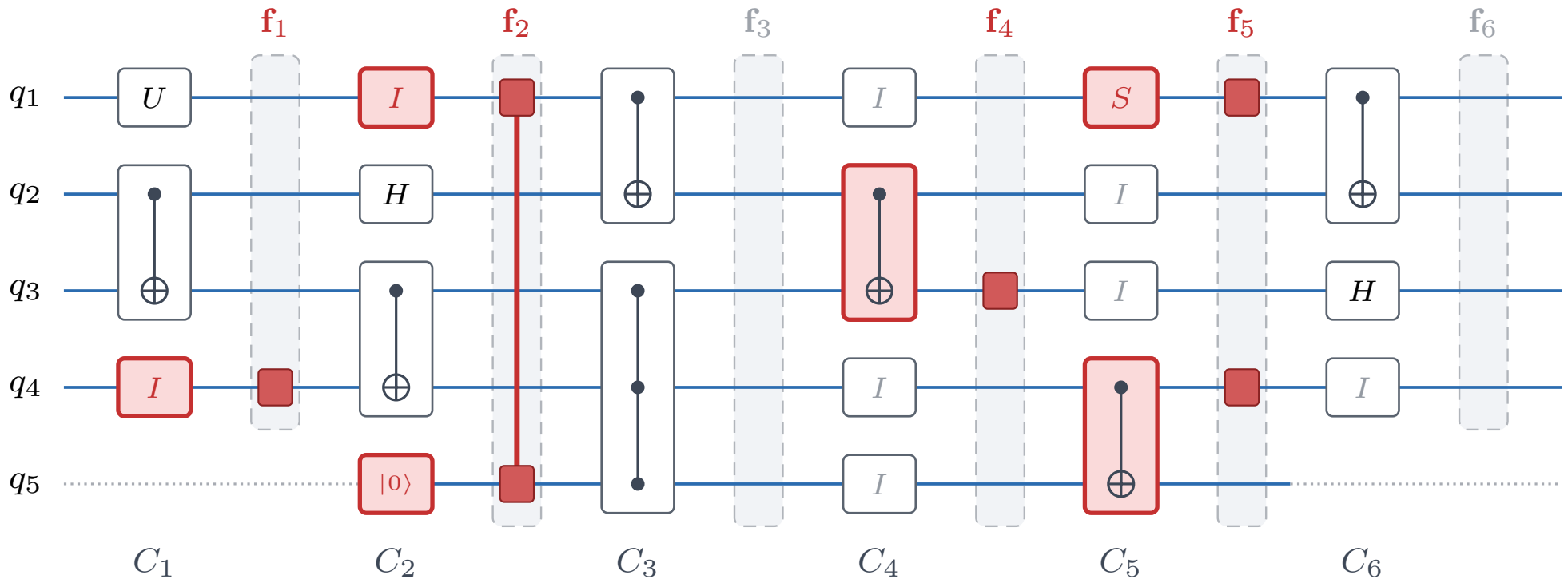
\providecolor{pfQ}{HTML}{2B6CB0}
\providecolor{pfR}{HTML}{C53030}
\providecolor{pfRl}{HTML}{FADADA}
\providecolor{pfK}{HTML}{3D4756}
\providecolor{pfKl}{HTML}{F1F3F6}
\begin{figure}[t]
\centering
\begin{tikzpicture}[x=1cm,y=1cm,font=\footnotesize,
  wire/.style={draw=pfQ,line width=0.7pt},
  loc/.style={draw=pfK!85,fill=white,line width=0.5pt,rounded corners=1.5pt},
  locbad/.style={draw=pfR,fill=pfRl,line width=1pt,rounded corners=1.5pt},
  slot/.style={draw=pfK!40,densely dashed,line width=0.45pt,rounded corners=2pt,fill=pfKl},
  flt/.style={draw=pfR!70!black,fill=pfR!80,line width=0.4pt,rounded corners=1pt},
  gl/.style={font=\scriptsize},
]
\newcommand{\sq}[4]{\draw[#4] (#1-0.3,#2-0.24) rectangle (#1+0.3,#2+0.24); \node[gl] at (#1,#2) {#3};}
\newcommand{\mq}[4]{\draw[#4] (#1-0.3,#3-0.24) rectangle (#1+0.3,#2+0.24);}
\newcommand{\cnot}[3]{\draw[pfK,line width=0.6pt] (#1,#2)--(#1,#3); \fill[pfK] (#1,#2) circle (1.6pt);
  \draw[pfK,line width=0.6pt] (#1,#3) circle (3pt); \draw[pfK,line width=0.6pt] (#1-0.105,#3)--(#1+0.105,#3) (#1,#3-0.105)--(#1,#3+0.105);}
\foreach \s/\yb in {2.5/1.25,4.5/0.45,6.5/0.45,8.5/0.45,10.5/0.45,12.5/1.25}
  \draw[slot] (\s-0.2,\yb) rectangle (\s+0.2,4.35);
\foreach \q/\y in {1/4.0,2/3.2,3/2.4,4/1.6} {\draw[wire] (0.75,\y) -- (13.15,\y); \node[anchor=east] at (0.7,\y) {$q_{\q}$};}
\draw[pfK!45,line width=0.6pt,densely dotted] (0.75,0.8) -- (3.2,0.8);
\draw[wire] (3.2,0.8) -- (10.9,0.8);
\draw[pfK!45,line width=0.6pt,densely dotted] (10.9,0.8) -- (13.15,0.8);
\node[anchor=east] at (0.7,0.8) {$q_5$};
\sq{1.5}{4.0}{$U$}{loc}
\mq{1.5}{3.2}{2.4}{loc} \cnot{1.5}{3.2}{2.4}
\sq{1.5}{1.6}{\textcolor{pfR}{$I$}}{locbad}
\sq{3.5}{4.0}{\textcolor{pfR}{$I$}}{locbad}
\sq{3.5}{3.2}{$H$}{loc}
\mq{3.5}{2.4}{1.6}{loc} \cnot{3.5}{2.4}{1.6}
\sq{3.5}{0.8}{\textcolor{pfR}{\tiny$\ket{0}$}}{locbad}
\mq{5.5}{4.0}{3.2}{loc} \cnot{5.5}{4.0}{3.2}
\mq{5.5}{2.4}{0.8}{loc}
\draw[pfK,line width=0.6pt] (5.5,2.4)--(5.5,0.8); \foreach \y in {2.4,1.6,0.8} \fill[pfK] (5.5,\y) circle (1.6pt);
\sq{7.5}{4.0}{\textcolor{pfK!55}{$I$}}{loc}
\mq{7.5}{3.2}{2.4}{locbad} \cnot{7.5}{3.2}{2.4}
\sq{7.5}{1.6}{\textcolor{pfK!55}{$I$}}{loc}
\sq{7.5}{0.8}{\textcolor{pfK!55}{$I$}}{loc}
\sq{9.5}{4.0}{\textcolor{pfR}{$S$}}{locbad}
\sq{9.5}{3.2}{\textcolor{pfK!55}{$I$}}{loc}
\sq{9.5}{2.4}{\textcolor{pfK!55}{$I$}}{loc}
\mq{9.5}{1.6}{0.8}{locbad} \cnot{9.5}{1.6}{0.8}
\mq{11.5}{4.0}{3.2}{loc} \cnot{11.5}{4.0}{3.2}
\sq{11.5}{2.4}{$H$}{loc}
\sq{11.5}{1.6}{\textcolor{pfK!55}{$I$}}{loc}
\draw[flt] (2.36,1.45) rectangle (2.64,1.75);                       
\draw[pfR,line width=1.3pt] (4.5,4.0)--(4.5,0.8);                   
\draw[flt] (4.36,3.85) rectangle (4.64,4.15);
\draw[flt] (4.36,0.65) rectangle (4.64,0.95);
\draw[flt] (8.36,2.25) rectangle (8.64,2.55);                       
\draw[flt] (10.36,3.85) rectangle (10.64,4.15);                     
\draw[flt] (10.36,1.45) rectangle (10.64,1.75);
\foreach \t/\x in {1/1.5,2/3.5,3/5.5,4/7.5,5/9.5,6/11.5} \node[text=pfK] at (\x,0.15) {$C_{\t}$};
\foreach \t/\s/\c in {1/2.5/pfR,2/4.5/pfR,3/6.5/pfK!50,4/8.5/pfR,5/10.5/pfR,6/12.5/pfK!50} \node[text=\c] at (\s,4.62) {$\mathbf{f}_{\t}$};
\node at (6.95,-0.4) {$C[\mathbf f]=\mathbf f_6C_6\,\mathbf f_5C_5\,\mathbf f_4C_4\,\mathbf f_3C_3\,\mathbf f_2C_2\,\mathbf f_1C_1$};
\node[text=pfR] at (6.95,-0.95) {$\operatorname{supp}\mathbf f=\bigl\{(1,\{4\}),\,(2,\{1\}),\,(2,\{5\}),\,(4,\{2,3\}),\,(5,\{1\}),\,(5,\{4,5\})\bigr\}$};
\end{tikzpicture}
\caption{Illustration of Definition~\ref{def:location}. Boxes denote locations, and a location is faulty (red) if $\fault_t$ touches any of its wires. 
}
\label{fig:prelim-fault-path}
\end{figure}

\begin{definition}[Circuit locations and faults~\cite{nguyen2024quantum}]\label{def:location}
A \emph{location} $(t,q)$ is an operation at a specified time, identified by that
time, $t$, and the wires $q$ on which it acts. Each live qubit belongs to exactly
one location in every layer. For circuit $C=C_D\cdots C_1$, a \emph{fault} is a sequence of
superoperators $\fault=(\fault_1,\ldots,\fault_D)$ on the corresponding
live registers, with faulty execution
\[
 C[\fault]=\fault_D C_D\cdots\fault_1 C_1.
\]
It is \emph{physical} if every $\fault_t$ is CPTP. A location $(t,q)$
is \emph{faulty} when $q\cap\supp\fault_t\ne\varnothing$. The set of such
locations is the \emph{fault path}, denoted $\supp\fault$.
A fault \emph{factorizes} if each $\fault_t$ is a tensor product of
single-qubit superoperators.
\end{definition}

\begin{definition}[Pauli superoperators and faults~\cite{nguyen2024quantum}]
A \emph{Pauli superoperator} has the form $\rho\mapsto\alpha A\rho B$,
where $A,B$ are Pauli operators and $\alpha\in\mathbb C$.
A fault is a Pauli fault
if each of its superoperators has this form.
\end{definition}

\begin{definition}[Local stochastic noise model]
\label{def:local-stochastic-noise}
For a circuit with location set $L$, a random physical fault
$\fault$ is \emph{$\epsilon$-locally stochastic} if
\[
 \Pr(S\subseteq\supp\fault)\le\epsilon^{|S|}
 \qquad(S\subseteq L),
 \qquad 0\le\epsilon\le1.
\]
Conditional on the fault support, the
CPTP errors can be arbitrary, including correlations between faulty
locations in a layer.
\end{definition}

\providecolor{pfQ}{HTML}{2B6CB0}
\providecolor{pfQl}{HTML}{DCE8F6}
\providecolor{pfR}{HTML}{C53030}
\providecolor{pfRl}{HTML}{FADADA}
\providecolor{pfK}{HTML}{3D4756}
\providecolor{pfKl}{HTML}{F1F3F6}
\begin{figure}[t]
\centering
\begin{tikzpicture}[x=1cm,y=1cm,font=\footnotesize,
  bad/.style={draw=pfQ,densely dashed,line width=0.7pt,rounded corners=0.2cm,inner sep=0pt},
  badhit/.style={draw=pfR,solid,line width=1.3pt,fill=pfRl,rounded corners=0.2cm,inner sep=0pt},
  pt/.style={circle,draw=pfK!60,fill=white,line width=0.5pt,inner sep=0pt,minimum size=5pt},
  ptx/.style={circle,draw=pfR!70!black,fill=pfR,line width=0.5pt,inner sep=0pt,minimum size=5.4pt},
  ttl/.style={anchor=west},
  abs/.style={draw=pfK!80,fill=white,line width=0.7pt,rounded corners=2pt,minimum width=0.56cm,minimum height=0.42cm,inner sep=0pt},
  absw/.style={abs,draw=pfQ,fill=pfQl,line width=1.1pt},
  absbad/.style={abs,draw=pfR,fill=pfRl,line width=1.1pt},
  gad/.style={draw=pfK!45,fill=pfKl,line width=0.6pt,rounded corners=4pt},
  gadbad/.style={draw=pfR,fill=pfRl!60,line width=1pt,rounded corners=4pt},
  edge/.style={draw=pfQ,densely dashed,line width=0.7pt},
  edgew/.style={draw=pfQ,line width=1.6pt},
  loc/.style={draw=pfK!65,fill=white,line width=0.45pt},
  locw/.style={draw=pfQ!80!black,fill=pfQ,line width=0.45pt},
  locx/.style={draw=pfR!70!black,fill=pfR,line width=0.45pt},
  locg/.style={draw=pfQ,fill=white,line width=0.9pt},
  expand/.style={draw=pfK!35,line width=0.45pt},
]
\def\s{0.55}
\newcommand{\stad}[3][bad]{\path let \p1=($(#2)$), \p2=($(#3)$), \n1={atan2(\y2-\y1,\x2-\x1)}, \n2={veclen(\x2-\x1,\y2-\y1)} in
  node[#1,minimum width=\n2+0.4cm,minimum height=0.4cm,rotate=\n1] at ($(#2)!0.5!(#3)$) {};}
\newcommand{\bpanel}[2]{%
  \begin{scope}[x=\s cm,y=\s cm]
    \stad{0,2}{1,2}
    \stad{0,0}{0,2}
    \stad{2,0}{2,2}
    \node[bad,minimum width=\s cm+0.48cm,minimum height=\s cm+0.48cm,rounded corners=0.22cm] at (3.5,0.5) {};
    \stad[#1]{4,0}{5,0}
    \stad{4,2}{6,0}
    \foreach \c in {0,...,6} \foreach \r in {0,1,2} \node[pt] at (\c,\r) {};
    \foreach \c/\r in {#2} \node[ptx] at (\c,\r) {};
  \end{scope}}
\begin{scope}[xshift=0.25cm,yshift=2.3cm]
  \node[ttl] at (-0.3,1.68) {(a) $X$ is $\mathcal F$-avoiding, $|X|=9$};
  \bpanel{bad}{1/2,0/1,2/0,2/2,3/0,4/0,3/1,1/0,6/2}
\end{scope}
\begin{scope}[xshift=0.25cm,yshift=0cm,local bounding box=pb]
  \node[ttl] at (-0.3,1.68) {(b) $X'$ is not, $|X'|=3$};
  \bpanel{badhit}{4/0,5/0,1/1}
\end{scope}
\newcommand{\gloc}[3]{({#1-0.36+0.36*#2},{0.85+0.38*#3})}
\newcommand{\glocc}[3]{({#1-0.435+0.36*#2},{0.775+0.38*#3})}
\newcommand{\mloc}[4]{\draw[#4] \glocc{#1}{#2}{#3} rectangle ++(0.15,0.15);}
\newcommand{\cpanel}[7]{%
  \foreach \x/\st in {0.7/#4,2.2/#5,3.7/#6} {
    \draw[expand] (\x-0.28,2.24) -- (\x-0.62,1.47);
    \draw[expand] (\x+0.28,2.24) -- (\x+0.62,1.47);
    \draw[\st] (\x-0.62,0.63) rectangle (\x+0.62,1.47);
    \foreach \c in {0,1,2} \foreach \r in {0,1} \draw[loc] \glocc{\x}{\c}{\r} rectangle ++(0.15,0.15);
  }
  \foreach \x/\i in {0.7/1,2.2/2,3.7/3} \node[font=\scriptsize,text=pfK!80] at (\x,0.42) {$L_{\i}$};
  \draw[edge] (0.98,2.45) -- (1.92,2.45);
  \draw[edge] (2.48,2.45) -- (3.42,2.45);
  \draw[edge] (0.7,2.66) to[out=40,in=140] (3.7,2.66);
  #7
  \node[#1] at (0.7,2.45) {$1$};
  \node[#2] at (2.2,2.45) {$2$};
  \node[#3] at (3.7,2.45) {$3$};
}
\begin{scope}[xshift=4.75cm]
  \node[ttl] at (-0.2,3.98) {(c) A member of $\mathcal H$};
  \cpanel{absw}{abs}{absw}{gad}{gad}{gad}{%
    \draw[edgew] (0.7,2.66) to[out=40,in=140] (3.7,2.66);
    \foreach \x in {0.7,3.7} {\draw[pfQ,line width=0.8pt] (\x-0.28,2.24) -- (\x-0.62,1.47); \draw[pfQ,line width=0.8pt] (\x+0.28,2.24) -- (\x+0.62,1.47);}
    \draw[pfQ,line width=1.4pt] \gloc{0.7}{0}{1} -- \gloc{0.7}{1}{0};
    \draw[pfQ,line width=1.4pt] \gloc{3.7}{1}{1} -- \gloc{3.7}{2}{1};}
  \mloc{0.7}{0}{1}{locw}\mloc{0.7}{1}{0}{locw}
  \mloc{3.7}{1}{1}{locw}\mloc{3.7}{2}{1}{locw}
  \node[font=\scriptsize,text=pfQ] at (2.2,3.37) {$F=\{1,3\}$};
  \node[font=\scriptsize,text=pfQ,anchor=east] at (0.05,1.05) {$G_1$};
  \node[font=\scriptsize,text=pfQ,anchor=west] at (4.35,1.05) {$G_3$};
\end{scope}
\begin{scope}[xshift=10.5cm]
  \node[ttl] at (-0.2,3.98) {(d) An $\mathcal H$-avoiding fault path};
  \cpanel{absbad}{abs}{abs}{gadbad}{gad}{gad}{%
    \draw[pfR,line width=0.8pt] (0.42,2.24) -- (0.08,1.47); \draw[pfR,line width=0.8pt] (0.98,2.24) -- (1.32,1.47);
    \draw[pfR,line width=1.4pt] \gloc{0.7}{0}{1} -- \gloc{0.7}{1}{0};
    \draw[pfQ,line width=1.1pt,densely dashed] \gloc{3.7}{1}{1} -- \gloc{3.7}{2}{1};}
  \mloc{0.7}{0}{1}{locx}\mloc{0.7}{1}{0}{locx}\mloc{0.7}{2}{1}{locx}
  \mloc{2.2}{1}{1}{locx}
  \mloc{3.7}{1}{1}{locx}\mloc{3.7}{2}{1}{locg}
  \node[font=\scriptsize,text=pfR,anchor=east] at (0.05,1.05) {$G_1$};
  \node[font=\scriptsize,text=pfQ,anchor=west] at (4.35,1.05) {$G_3$};
\end{scope}
\node[anchor=south,inner sep=0pt,yshift=0.2mm] at (9.35,0 |- pb.south) {$\mathcal W(\mathcal H;x)=\sum_{F\in\mathcal F}\prod_{i\in F}\mathcal W(\mathcal G_i;x)=\mathcal W\bigl(\mathcal F;g(x)\bigr)=3\,g(x)^2,\quad g(x)=15x^2$};
\end{tikzpicture}
\caption{Illustration of Definition~\ref{def:weight-enumerator} and concatenated version (Claim~\ref{lem:witness-substitution}). (a,b)~Subsets in $\mathcal F$ depicted in blue, elements of $X,X'$ depicted with red dots. (c,d)~$\mathcal F$ consists of three pairs among $\{1,2,3\}$, and each $\mathcal G_i$ consists of all pairs of locations in $L_i$. An element of \(\mathcal{H}\) is illustrated in (c). In (d), faults (red) need only cover $G_1$ to make gadget~$1$ bad; the fault path is $\mathcal H$-avoiding because only gadget~$1$ is bad.} 
\label{fig:prelim-badsets-concat}
\end{figure}
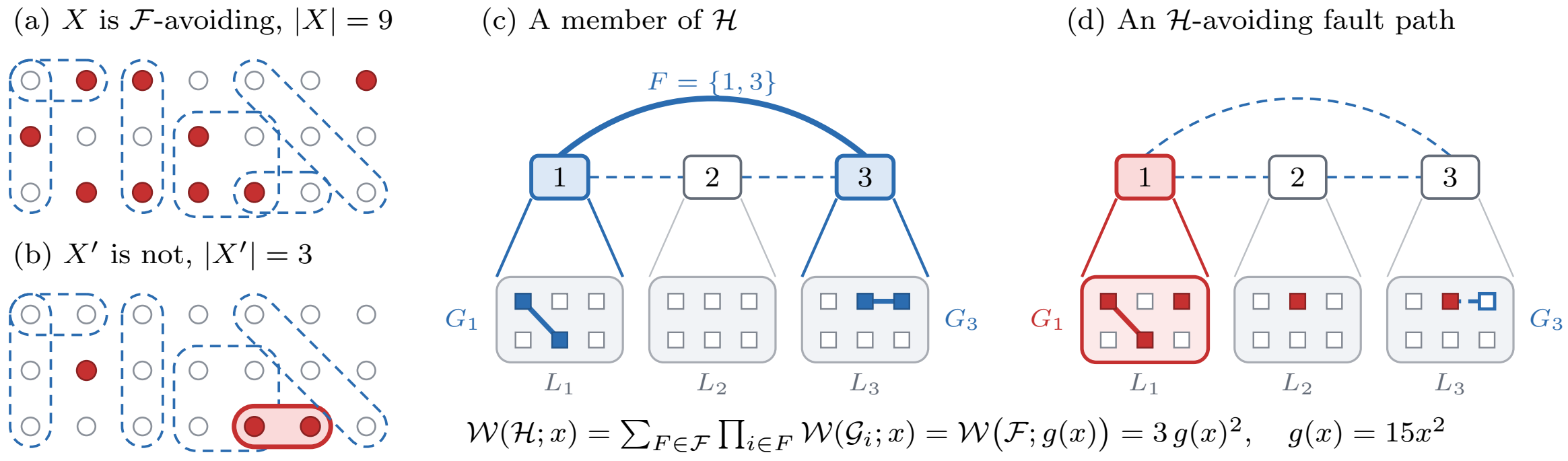

\subsection{Fault tolerance proof framework}
To analyze fault tolerance, we use the weight enumerator formalism
of~\cite[Section~2]{nguyen2024quantum} (see also~\cite{he2025composable}).

\begin{definition}[$\mathcal F$-avoiding sets and weight enumerators]
\label{def:weight-enumerator}
Let $\Omega$ be finite and $\mathcal F\subseteq P(\Omega)$ a family
of \emph{bad sets}. A set $X\subseteq\Omega$ is
\emph{$\mathcal F$-avoiding} if no $F\in\mathcal F$ is contained in $X$.
The weight enumerator is
\[
 \weightenum{\mathcal F}{x}=\sum_{F\in\mathcal F}x^{|F|}.
\]
\end{definition}
The simplest example is $\mathcal F$ being the set of all $t$-element subsets of $\Omega$. Then a set $X$ is $\mathcal F$-avoiding if $|X|<t$. But the more general choice allows for a more flexible definition of what constitutes a ``bad" configuration in the context of fault tolerance.

The weight enumerator $\weightenum{\mathcal F}{x}$ encodes the combinatorial structure of the bad sets and bounds the probability of encountering a bad configuration under stochastic noise models. In particular, if one thinks of $\Omega$ as the set of locations of a circuit, then for locally stochastic
faults, the union bound gives
\begin{equation}
 \Pr(\supp\fault\text{ is not }\mathcal F\text{-avoiding})
 \le\sum_{F\in\mathcal F}\Pr(F\subseteq\supp\fault)
 \le\weightenum{\mathcal F}{\epsilon}.
 \label{eq:enumerator-noise-bound}
\end{equation}

Next, we describe how we can construct a bad family for a circuit composed of smaller circuits by combining the bad families for its constituents appropriately.

\begin{definition}[Operations on bad set families~\cite{nguyen2024quantum}]
\label{def:ring_of_bad_sets}
View $\mathcal F_i\subseteq P(\Omega_i)$ as families on
$\Omega_1\cup\Omega_2$. Define
\[
 \mathcal F_1\boxplus\mathcal F_2=\mathcal F_1\cup\mathcal F_2.
\]
If $\Omega_1$ and $\Omega_2$ are disjoint, also define
\[
 \mathcal F_1\circledast\mathcal F_2
 =\{F_1\cup F_2:F_i\in\mathcal F_i\}.
\]
\end{definition}

These operations nicely correspond to operations on the weight enumerators.
\begin{claim}[Sum and product rule]\label{claim:ring_of_bad_sets}
For $x\ge0$,
\[
 \weightenum{\mathcal F_1\boxplus\mathcal F_2}{x}
 \le\weightenum{\mathcal F_1}{x}+\weightenum{\mathcal F_2}{x},
 \qquad
 \weightenum{\mathcal F_1\circledast\mathcal F_2}{x}
 =\weightenum{\mathcal F_1}{x}\weightenum{\mathcal F_2}{x}.
\]
\end{claim}

If $\Omega_1$ and $\Omega_2$ correspond to two parts of a circuit and $\mathcal{F}_1$ and $\mathcal{F}_2$ to conditions for failure, then a fault path avoids $\mathcal{F}_1\boxplus \mathcal{F}_2$ (resp. $\mathcal{F}_1\circledast\mathcal{F}_2$) only if both (resp. either) parts of the circuit work. The first inequality above is thus a generalization of the union bound, while the second captures independence.

The next claim captures concatenated fault-tolerant gadgets and is illustrated in \zcref{fig:prelim-badsets-concat}.

\begin{claim}[Concatenation of bad set families~{\cite[Proposition~2.21]{nguyen2024quantum}}]
\label{lem:witness-substitution}
Suppose abstract locations $i\in[N]$ are replaced by gadgets with disjoint location sets $L_i$ and bad families
$\mathcal G_i\subseteq P(L_i)$. For an abstract bad family
$\mathcal F\subseteq P([N])$, define its concatenated family by
\[
 \mathcal H=
 \mathop{\boxplus}_{F\in\mathcal F}
 \left(\mathop{\circledast}_{i\in F}\mathcal G_i\right).
\]
If $\weightenum{\mathcal G_i}{x}\le g(x)$ for all $i$, then
\[
 \weightenum{\mathcal H}{x}
 \le\sum_{F\in\mathcal F}\prod_{i\in F}\weightenum{\mathcal G_i}{x}
 \le\weightenum{\mathcal F}{g(x)}
 \qquad(x\ge0).
\]
\end{claim}

\begin{definition}[Code block~\cite{nguyen2024quantum}]
A $(\mathcal Q,\mathcal F)$-block consists of $n$ specified qubits
with code $\mathcal Q$ and bad error supports
$\mathcal F\subseteq P([n])$. For several disjoint code blocks, code types
are combined by tensor products of codes and $\boxplus$ of bad
families. For unencoded registers, we implicitly use the trivial code, which is the identity encoding map.
\end{definition}

We use a slight extension of the notion of deviation from \cite{nguyen2024quantum}.
We include a sum over superoperators where the support of each superoperator is permitted to be different.

\begin{definition}[Deviation]\label{def:deviation}
For qubits $A$ and $\mathcal F\subseteq P(A)$, an operator $\rho$ is
$\mathcal F$-deviated from $\sigma$ if
$\rho=\sum_i\mathcal E_i(\sigma)$, where each $\mathcal E_i$ is
supported on an $\mathcal F$-avoiding subset of $A$.
It is \emph{Pauli $\mathcal F$-deviated} if it equals $\mathcal E(\sigma)$ for
one such Pauli superoperator.
An operator $\rho$ is $\mathcal F$-deviated from a code $\mathcal Q$ if
\[
 \rho=\sum_i P_i A_i Q_i^\dagger,\qquad
 A_i=\Pi_{\mathcal Q} A_i\Pi_{\mathcal Q},\qquad
 \supp(P_i)\cup\supp(Q_i)\ \text{is }\mathcal F\text{-avoiding for each }i,
\]
where $\Pi_{\mathcal Q}$ projects onto the codespace and $P_i,Q_i$ are Paulis.
The definition extends naturally in the case there is a reference system $R$, in which case we require error maps act only on the data register.
\end{definition}

Above, the maps $\mathcal E_i$ need not be CPTP and the support condition on each two-sided term concerns
the union of its left and right Pauli supports, not each support
separately.

For a physical bad family $\mathcal G$, the fault-tolerance guarantee holds for every allowed fault with $\mathcal G$-avoiding support. The local stochastic noise assumption bounds the probability that the support contains a member of $\mathcal G$.

\begin{definition}[Fault-tolerant gadget~\cite{nguyen2024quantum}]
\label{def:ft-gadget}
Fix codes $\mathcal Q,\mathcal Q'$ encoding $k,k'$ qubits into
$n,n'$ qubits, respectively, and error families
$\mathcal F\subseteq P([n])$, $\mathcal F'\subseteq P([n'])$. Let $\qOp$ be a map from $k$ to $k'$ qubits.
Let $\gadget$ have location set $L$ and bad fault family
$\mathcal G\subseteq P(L)$.
We say $\gadget$ is a \emph{$(\qOp,\mathcal G)$-FT gadget of code type
$(\mathcal Q,\mathcal F)\to(\mathcal Q',\mathcal F')$} if the following
holds for every fault $\fault$ with $\mathcal G$-avoiding support.
For every $m\ge0$, an operator $\rho$ on $k+m$ qubits (joint between logical $k$ qubits and $m$-qubit reference),
and input operator $\sigma$ that is $\mathcal F$-deviated from
$(\mathrm{Enc}_{\mathcal Q}\otimes\mathcal I_m)(\rho)$, the output
\(
 (\gadget[\fault]\otimes\mathcal I_m)(\sigma)
\)
is $\mathcal F'$-deviated from
$((\mathrm{Enc}_{\mathcal Q'}\circ\qOp)\otimes\mathcal I_m)(\rho)$.
\end{definition}

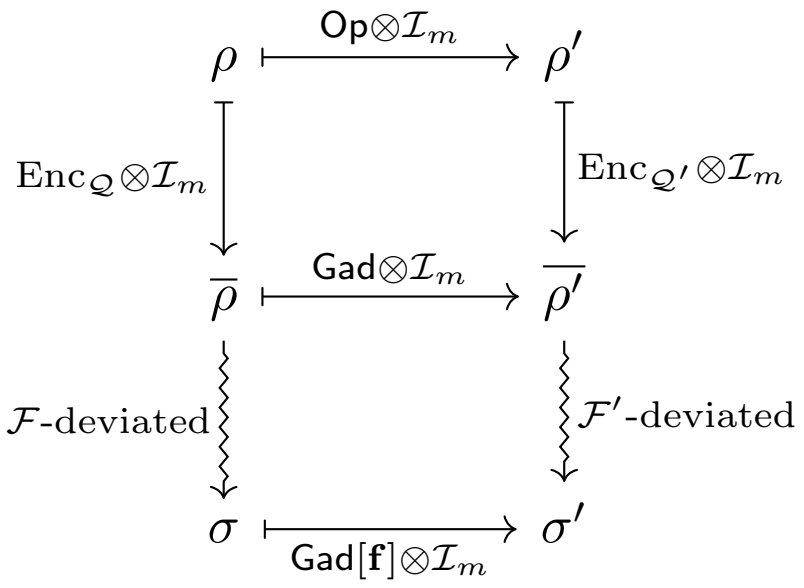
\begin{figure}[h!]
\centering
\begingroup\color{black}
\begin{tikzcd}[row sep=large, column sep=huge, ampersand replacement=\&,
  every arrow/.append style={draw=black},
  every node/.append style={text=black}]
  \rho
    \arrow[r,mapsto,"\qOp\otimes\mathcal I_m"]
    \arrow[d,mapsto,"\mathrm{Enc}_{\mathcal Q}\otimes\mathcal I_m"']
  \& \rho'
    \arrow[d,mapsto,"\mathrm{Enc}_{\mathcal Q'}\otimes\mathcal I_m"] \\
  \overline\rho
    \arrow[r,mapsto,"\gadget\otimes\mathcal I_m"]
    \arrow[d,rightsquigarrow,"\mathcal F\text{-deviated}"']
  \& \overline{\rho'}
    \arrow[d,rightsquigarrow,"\mathcal F'\text{-deviated}"] \\
  \sigma
    \arrow[r,mapsto,"{\gadget[\fault]\otimes\mathcal I_m}"']
  \& \sigma'
\end{tikzcd}
\endgroup
\caption{Fault tolerance in \zcref{def:ft-gadget},
adapted from~\cite[Definition~2.25]{nguyen2024quantum}.
The top arrow is the desired logical operation, and
$\overline\rho,\overline{\rho'}$ are the corresponding encoded states.
Whenever $\supp\fault$ is $\mathcal G$-avoiding, the noisy gadget
maps every allowed input deviation to an allowed output deviation,
as indicated by the wavy arrows. The reference system is unchanged.}
\label{fig:ft-gadget-definition}
\end{figure}

In other words, if the input state has tolerable errors, and the fault path in the implementation of the gadget is tolerable, then the output state has tolerable errors, see \zcref{fig:ft-gadget-definition}.

The reference permits the gadget to act on part of a larger,
possibly entangled computation. Two adjacent gadgets are \emph{compatible} when the output code type satisfies the next gadget's
input condition.

By default, \zcref{def:ft-gadget} does not provide control over output states when the input does not have tolerable errors. The next definition provides this additional control.

\begin{definition}[Friendly gadget~\cite{nguyen2024quantum}]
\label{def:friendly-gadget}
A $(\qOp,\mathcal G)$-FT gadget as in \zcref{def:ft-gadget}
is \emph{friendly} if in addition, for every $m\ge0$, \emph{every input state} $\sigma$
on $n+m$ qubits, and every physical fault $\fault$ with
$\mathcal G$-avoiding support, there exists a state $\rho$ on
$k+m$ qubits such that $(\gadget[\fault]\otimes\mathcal I_m)(\sigma)$
is $\mathcal F'$-deviated from
$((\mathrm{Enc}_{\mathcal Q'}\circ\qOp)\otimes\mathcal I_m)(\rho)$.
\end{definition}

\zcref{def:ft-gadget} is quantified over arbitrary channels at the faulty locations and arbitrary deviations at the input state, but the next lemma allows us to restrict our attention to Pauli faults and deviations.

\begin{lemma}[Reduction to Pauli faults]\label{lem:pauli-fault-reduction}
In \zcref{def:ft-gadget}, it suffices to check the output deviation
for every $\mathcal G$-avoiding Pauli fault and every Pauli
$\mathcal F$-deviation of the encoded input, jointly with any reference.
For each such term the output may be a sum of two-sided Pauli terms on
the prescribed ideal output, provided the union of the left and right
supports in each summand is $\mathcal F'$-avoiding.
\end{lemma}
\begin{proof}
Fix the logical input and reference. Expand each input error map and
each layer's fault map on its support in the basis
$\omega\mapsto P\omega Q^\dagger$ for Pauli operators $P,Q$.
By linearity, the faulty output is a linear combination of the
outputs in the hypothesis. Each input support and fault path is contained
in the corresponding original support and fault path.
The $\mathcal F'$-deviations of the fixed ideal output form a linear
space by \zcref{def:deviation}, so their sum is again such a deviation.
\end{proof}

Finally, the following summarizes the behavior resulting from composing compatible gadgets.

\begin{claim}[Sequential composition of FT gadgets~{\cite[Proposition~2.29]{nguyen2024quantum}}]\label{lemma:gadget-composition}
  For a \((\qOp_1, \mathcal{G}_1)\)-FT gadget \(\gadget_1\) mapping a \((\mathcal{Q}_1, \mathcal{F}_1)\)-block to a  \((\mathcal{Q}_2, \mathcal{F}_2)\)-block and a \((\qOp_2, \mathcal{G}_2)\)-FT gadget \(\gadget_2\) mapping a \((\mathcal{Q}_2, \mathcal{F}_2)\)-block to a  \((\mathcal{Q}_3, \mathcal{F}_3)\)-block, the composition is a \((\qOp_2 \circ \qOp_1, \mathcal{G}_1 \boxplus \mathcal{G}_2)\)-FT gadget that maps a \((\mathcal{Q}_1, \mathcal{F}_1)\)-block to a \((\mathcal{Q}_3, \mathcal{F}_3)\)-block.
\end{claim}

\begin{claim}[Parallel composition of FT gadgets~{\cite[Proposition~2.30]{nguyen2024quantum}}]
\label{lemma:gadget-side-by-side}
Suppose $\gadget$ and $\gadget'$ are respectively
$(\qOp,\mathcal G)$- and $(\qOp',\mathcal G')$-FT gadgets,
with code types
$(\mathcal Q_1,\mathcal F_1)\to(\mathcal Q_2,\mathcal F_2)$ and
$(\mathcal Q'_1,\mathcal F'_1)\to(\mathcal Q'_2,\mathcal F'_2)$.
Then $\gadget\otimes\gadget'$ is
$(\qOp\otimes\qOp',\mathcal G\boxplus\mathcal G')$-FT, with types
\[
 (\mathcal Q_1\otimes\mathcal Q'_1,\mathcal F_1\boxplus\mathcal F'_1)
 \longrightarrow
 (\mathcal Q_2\otimes\mathcal Q'_2,\mathcal F_2\boxplus\mathcal F'_2).
\]
\end{claim}

\section{Classical repetition code fault tolerance}
\label{sec:classical-gadgets}
\label{sec:classical-ft}
In this section, we construct the repetition-code fault-tolerant gadgets that will later be used
for protecting classical processing alongside quantum computation in~\zcref{sec:fully-quantum}. In \zcref{sec:ordinary-repetition}, we construct standard gadgets, mostly following~\cite{von1956probabilistic, pippenger1985networks}, including constant-depth error-correction, transversal Toffoli gates, and logarithmic-depth injection and ejection of a bit. Then in \zcref{sec:friendly-repetition}, we construct a friendly\footnote{Recall that a friendly gadget accepts an arbitrary input state and outputs an output state that is close to \emph{some} code state.} version of the repetition code error correction and injection gadgets, which will be used in \zcref{sec:fully-quantum} to coherently inject quantum syndrome registers into repetition codes and performing classical computation.
Finally, \zcref{sec:replicated-decoding} uses these gadgets
to compute robust functions directly from noisy input bits in depth logarithmic depth in the repetition code size.

\paragraph{Classical circuit and fault model.}
We use Boolean circuits with unrestricted wiring.
The elementary operations are
$\mathsf{Id}$, $\mathsf{Toffoli}$, $\INIT$. Each live bit belongs to one gate
in every layer, and each idle bit undergoes an identity gate $\mathsf{Id}$. The circuit is fixed in advance (i.e. it is static) and has no noiseless classical processing.

In this section, we will use the fault tolerance definitions and noise model as in \zcref{sec:prelim}, with the following simplifications. The code blocks are classical repetition codes, and the faults are restricted to classical bit-flip errors.
At a faulty location the output bits can be flipped arbitrarily. To emphasize this, we will use the term \emph{classically-fault-tolerant} throughout this section.

\begin{definition}[Bad sets for repetition code]
\label{def:classical-repetition-bad-sets}
For every $n\ge1$, let $\ccode_n=\{0^n,1^n\}$ be the repetition code.
For $0\le t<1$, define the family of bad sets
\[
 \baderrors_t^\ccode
 =\{S\subseteq[n]:|S|=\lfloor tn\rfloor+1\}.
\]
We keep the block length implicit in this notation as it will be clear from context.
\end{definition}
In the rest of this section, we will assume a constant $0< t < 1/100$, and all thresholds and constants may depend on $t$.

\subsection{Standard repetition code gadgets}
\label{sec:ordinary-repetition}

\subsubsection{Constant-depth error correction}
We first construct a constant-depth error correction gadget~\cite{pippenger1985networks}.

\begin{lemma}[Repetition code error-correction gadget]
\label{lem:classical-ec-gadget}
For every $n\ge1$, there is a gadget
$\mathsf{EC}^\ccode$ of depth $O(1)$ and width $O(n)$ with
the following properties
\begin{itemize}
 \item It has input code type $(\ccode_n,\baderrors_t^\ccode)$ and
 output code type $(\ccode_n,\baderrors_{t/10}^\ccode)$.
 \item It is $(\mathsf{Id},\mathcal F_{\mathsf{EC}}^\ccode)$-classically-fault-tolerant
 for a bad set family $\mathcal F_{\mathsf{EC}}^\ccode$ such that there exists constant $\epsilon_{*,\mathsf{EC}}^\ccode>0$ for which,
 \[
  \weightenum{\mathcal F_{\mathsf{EC}}^\ccode}{x}\le 2^{-10n}
  \qquad(0\le x\le\epsilon_{*,\mathsf{EC}}^\ccode).
 \]
\end{itemize}
\end{lemma}
\begin{proof}
\textbf{Construction.}\enspace
We use expander majority correction as in~\cite{pippenger1985networks}.
Squaring the graphs of~\cite[Proposition~9.2]{hoory2006expander} gives
explicit $D$-regular graphs on $n\le N\le Kn$ vertices with nontrivial
adjacency eigenvalues of absolute value at most $D/4$, for constants $D,K$.
Copy the $n$ input bits as evenly as possible to the $N$ vertices.
Perform $r$ rounds of neighbor majority, counting edges with multiplicity
and breaking ties to zero, then retain any fixed $n$ outputs.

\paragraph{Resources.}
Since $D,K$ and $r$ are constant, copying and majority take constant
depth and $O(n)$ width.

\paragraph{Correctness.}
Let $c$ bound the number of output bits one fault can change within
a single copying, majority, or output stage. Choose constants $r$ and $\delta>0$
so that $2^{1-r}K\le1/20$ and $c\delta\le t/20$. Define
\[
 \mathcal F_{\mathsf{EC}}^\ccode=\{S\subseteq[A]:|S|=k\},
 \qquad k=\lfloor\delta n\rfloor+1.
\]
If a round starts with error set $T$, each vertex in the set $B$ of
incorrect noiseless majorities has at least $D/2$ neighbors in $T$,
counted with multiplicity.
In the $D$-regular graph on $N$ vertices used for neighbor majority, let $e(B,T)$ count ordered adjacent pairs in $B\times T$ with multiplicity.
By the above observation and the expander mixing lemma~\cite[Lemma~2.5]{hoory2006expander},
\[
 \frac{D}{2}|B|\le e(B,T)\le \frac{D|B||T|}{N}+\frac{D}{4}\sqrt{|B||T|}.
\]
Dividing by $D$ and rearranging gives $(1/2-|T|/N)|B|\le\sqrt{|T||B|}/4$. Thus for $|T|\le N/20$
the next error set $E'$ satisfies
\begin{equation}
 |E'|\le |B|+cf\le |T|/2+cf,
 \label{eq:classical-contraction}
\end{equation}
where $f$ counts faults in that round.

Fix an $\mathcal F_{\mathsf{EC}}^\ccode$-avoiding support $X$, so
$|X|\le\delta n$. An input within $tn$ of a repetition code codeword $u^n$ has at most
$\lceil N/n\rceil tn\le 2tN$ errors after noiseless copying.
Since $2tN+c|X|<N/20$ for $t<1/100$, induction using
\zcref{eq:classical-contraction} keeps each round below $N/20$ input errors,
counting each fault in its own stage.
After $r$ rounds and the final selection, at most
$2^{1-r}tN+c|X|\le tn/10$ output bits differ from $u$.

\paragraph{Weight enumerator.}
Since the number of locations is \(O(n)\), we can write \(A \le C n\) for some constant \(C\).
 For $0\le x\le\epsilon_{*,\mathsf{EC}}^\ccode=\frac{\delta}{eC} 2^{(-10/\delta)}$,
\begin{equation}
 \weightenum{\mathcal F_{\mathsf{EC}}^\ccode}{x}
 =\binom Ak x^k\le(eCx/\delta)^k\le 2^{-10n}.
 \label{eq:classical-local-bound}
\end{equation}
\end{proof}

\subsubsection{Transversal initialization and Toffoli}
\label{app:classical-initialization}
Initialization and Toffoli are transversal on repetition code, and we construct gadgets for implementing these operations in the following lemmas.\footnote{There is also an idle gadget that we do not explicitly put here. The analysis and construction is essentially that of the Toffoli gadget.}

\begin{lemma}[Repetition code initialization gadget]
\label{lem:classical-init}
For every $n\ge1$, there is a gadget $\INIT^\ccode$ of depth
$1$ and width $n$ with the following properties.
\begin{itemize}
 \item It has trivial input code and output code type
 $(\ccode_n,\baderrors_{t/10}^\ccode)$.
 \item It is $(\INIT,\mathcal F_\INIT^\ccode)$-classically-fault-tolerant
 for a bad set family $\mathcal F_\INIT^\ccode$ on its $n$ initialization
 locations. For some constant $\epsilon_{*,\INIT}^\ccode>0$,
 \[
  \weightenum{\mathcal F_\INIT^\ccode}{x}\le 2^{-\Omega(n)}
  \qquad(0\le x\le\epsilon_{*,\INIT}^\ccode).
 \]
\end{itemize}
\end{lemma}
\begin{proof}
\textbf{Construction.}\enspace
Prepare the prescribed bit at each of the $n$ coordinates.

\paragraph{Resources.}
The $n$ initializations run in parallel in depth $1$ and width $n$.

\paragraph{Correctness.}
Only a faulty initialization can give a wrong output bit. With at most
$tn/10$ faults, the output therefore differs from the intended codeword
in at most $tn/10$ coordinates.

\paragraph{Weight enumerator.}
Take $\mathcal F_\INIT^\ccode$ to consist of all
$(\lfloor tn/10\rfloor+1)$-subsets of the initialization locations. Its enumerator is
\[
 \binom n{\lfloor tn/10\rfloor+1}x^{\lfloor tn/10\rfloor+1} \leq 2^{-\Omega(n)}
\]
provided $x$ is below a sufficiently
small constant threshold.
\end{proof}

\begin{lemma}[Repetition code Toffoli gadget]
\label{lem:classical-comp-gadget}
\label{lemma:classical:computation-gadget}
For every $n\ge1$, there is a depth-$O(1)$, width-$O(n)$ gadget
$\mathsf{Toffoli}^\ccode$ with the following properties.
\begin{itemize}
 \item Each of the three input and three output blocks has code type
 $(\ccode_n,\baderrors_{t/10}^\ccode)$.
 \item It is $(\mathsf{Toffoli},\mathcal F_{\mathsf{Toffoli}}^\ccode)$-classically-fault-tolerant
 for a bad set family $\mathcal F_{\mathsf{Toffoli}}^\ccode$ on its $O(n)$
 gadget locations. For some constant $\epsilon_{*,\mathsf{Toffoli}}^\ccode>0$,
 \[
 \weightenum{\mathcal F_{\mathsf{Toffoli}}^\ccode}{x}
 \le 2^{-\Omega(n)}
 \qquad(0\le x\le\epsilon_{*,\mathsf{Toffoli}}^\ccode).
 \]
\end{itemize}
\end{lemma}
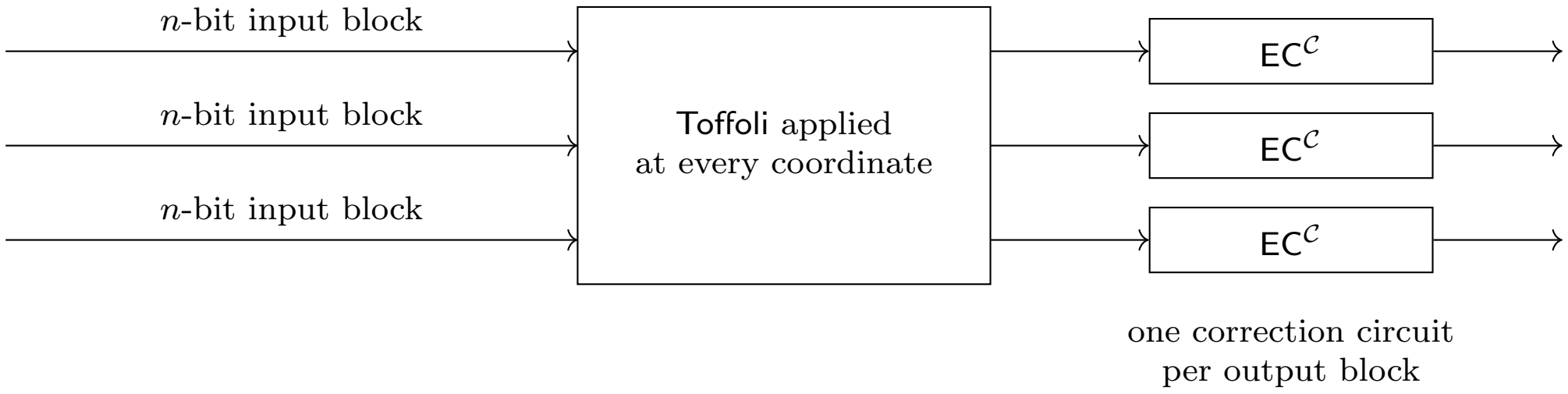
\begin{figure}[!htbp]
 \centering
 \begin{tikzpicture}[x=1cm,y=1cm,draw=black,text=black,
   every node/.style={font=\footnotesize},
   stage/.style={draw=black,minimum height=.8cm,align=center},
   wire/.style={->,draw=black}]
  \node[stage,minimum width=3.5cm,minimum height=2.35cm]
    (operation) at (6.6,-2.9) {$\mathsf{Toffoli}$ applied\\at every coordinate};
  \foreach \row/\idx in {-2.1/1,-2.9/2,-3.7/3} {
   \node[stage,minimum width=2.4cm,minimum height=.55cm]
     (ec\idx) at (10.9,\row) {$\mathsf{EC}^\ccode$};
   \draw[wire] (0,\row) -- node[above] {$n$-bit input block} (4.85,\row);
   \draw[wire] (8.35,\row) -- (ec\idx.west);
   \draw[wire] (ec\idx.east) -- (13.2,\row);
  }
  \node[anchor=north,align=center] at (10.9,-4.25)
    {one correction circuit\\per output block};
 \end{tikzpicture}
 \caption{
Toffoli is applied coordinatewise to three input blocks,
 then each output block is corrected.
 Arrows denote bundles of physical wires (code blocks).}
 \label{fig:classical-correction-computation}
\end{figure}

\begin{proof}
\textbf{Construction.}\enspace
Implement Toffoli transversally, then apply \zcref{lem:classical-ec-gadget} to every
output block (\zcref{fig:classical-correction-computation}).

\paragraph{Resources.}
The transversal layer has depth $1$ and the three correction gadgets
run in parallel, giving depth $O(1)$ and width $O(n)$.

\paragraph{Correctness.}
We define $\mathcal F_{\mathsf{Toffoli}}^\ccode = \mathcal{F}_{\mathsf{gates}} \boxplus \mathcal{F}_{\mathsf{EC}}$  where \(\mathcal{F}_{\mathsf{gates}}\) is all $(\lfloor\delta n\rfloor+1)$-subsets of the Toffoli gate layer for some \(\delta\) that we will pick later and \(\mathcal{F}_{\mathsf{EC}}\) is the sum \(\boxplus\) of the bad fault families of all three error correction gadgets.
Before gate faults, each output error support is contained in the
union of the three input error supports, hence has size at most
$3tn/10$. A fault in the coordinatewise computation affects at most
a constant number $c_2$ of output positions. If $F$ is the total
number of faults, each block entering the error correction therefore has at most $3tn/10+c_2F$ errors.
Choose $\delta>0$ small enough such that the total number of errors entering the error correction is at most $3t/10+c_2\delta\le t$.
All output error supports are then $\baderrors_{t/10}^\ccode$-avoiding by the properties of the error correction gadget.

\paragraph{Weight enumerator.}
There are $O(n)$ locations in constant depth, so for some \(\epsilon_{*,\mathsf{Toffoli}}^\ccode \in (0,  \epsilon_{*,\mathsf{EC}}^\ccode]\)
\zcref{eq:classical-local-bound} gives the claimed weight enumerator bound on \(\mathcal{F}_{\mathsf{gates}}\).
The full weight enumerator bound follows from \zcref{lem:classical-ec-gadget} and the weight enumerator operations (\zcref{claim:ring_of_bad_sets}).
\end{proof}

Together with initialization to $0$ or $1$ and discard, Toffoli
implements any fixed bounded-arity Boolean operation with constant
overhead. Thus all elementary Boolean operations used below
have the same asymptotic resource and logical error suppression bounds.
\FloatBarrier

\subsubsection{Injection and ejection}
\label{app:classical-injection}
Injection ($\inject^\ccode$) takes a single bit to a length-$n$ repetition block. Ejection ($\EJECT^\ccode$) returns the bit represented by such a block. We next construct these two gadgets in depth $O(\log n)$.

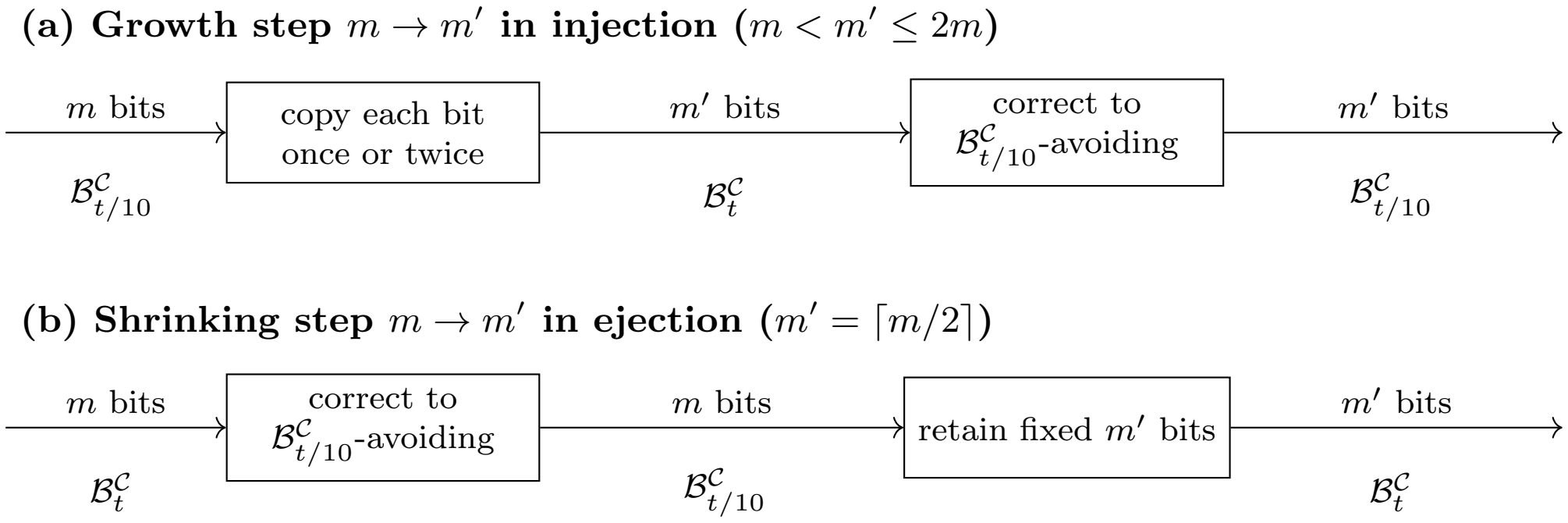
\begin{figure}[!htbp]
 \centering
 \begin{tikzpicture}[x=1cm,y=1cm,draw=black,text=black,
   every node/.style={font=\footnotesize},
   stage/.style={draw=black,minimum width=2.65cm,minimum height=.85cm,align=center},
   wire/.style={->,draw=black}]
  \node[anchor=west,font=\small\bfseries] at (0,.9)
    {(a) Growth step $m \rightarrow m'$ in injection ($m<m'\le2m$)};
  \node[stage] (grow) at (3.2,0) {copy each bit\\once or twice};
  \node[stage] (growec) at (9,0)
    {correct to\\$\baderrors_{t/10}^\ccode$-avoiding};
  \draw[wire] (0,0) -- node[above] {$m$ bits} (grow.west);
  \draw[wire] (grow.east) -- node[above] {$m'$ bits} (growec.west);
  \draw[wire] (growec.east) -- node[above] {$m'$ bits} (13.2,0);
  \node at (.9,-.55) {$\baderrors_{t/10}^\ccode$};
  \node at (6.1,-.55) {$\baderrors_t^\ccode$};
  \node at (11.75,-.55) {$\baderrors_{t/10}^\ccode$};

  \node[anchor=west,font=\small\bfseries] at (0,-1.6)
    {(b) Shrinking step $m \rightarrow m'$ in ejection ($m'=\lceil m/2\rceil$)};
  \node[stage] (shrinkec) at (3.2,-2.5)
    {correct to\\$\baderrors_{t/10}^\ccode$-avoiding};
  \node[stage] (shrink) at (9,-2.5)
    {retain fixed $m'$ bits};
  \draw[wire] (0,-2.5) -- node[above] {$m$ bits} (shrinkec.west);
  \draw[wire] (shrinkec.east) -- node[above] {$m$ bits} (shrink.west);
  \draw[wire] (shrink.east) -- node[above] {$m'$ bits} (13.2,-2.5);
  \node at (.9,-3.05) {$\baderrors_t^\ccode$};
  \node at (6.1,-3.05) {$\baderrors_{t/10}^\ccode$};
  \node at (11.75,-3.05) {$\baderrors_t^\ccode$};
 \end{tikzpicture}
 \caption{Growing and shrinking the repetition code block length.
A wire labeled $\mathcal F$ has $\mathcal F$-avoiding error support when the step does not exceed its fault budget. Injection repeats the steps in (a) until the length is $n$; ejection repeats the steps in (b) until the length is $1$. Both use $O(\log n)$ constant-depth steps.}
 \label{fig:classical-changing-length}
\end{figure}

The injection gadget alternates copying and correction to grow one bit
into a repetition block. \zcref{fig:classical-changing-length}(a) shows one step of the growth process. The lemma below shows that except with small constant probability proportional to the physical noise rate, the output of the injection gadget is a repetition block encoding the original bit with at most $t/10$ fraction of physical errors. As it turns out, we will also need a version with an extra guarantee --- it outputs \emph{some} string near a valid repetition codeword, except with probability decaying exponentially with $n$ --- which we later construct in~\zcref{cor:classical-friendly-injection-gadget} at the cost of a larger depth $O(n)$.

\begin{lemma}[Repetition code injection gadget]
\label{lem:classical-injection-gadget}
There are constants $\epsilon_{*,\inject}^\ccode,c_{\inject}^\ccode>0$
and a gadget $\inject^\ccode$ of depth $O(\log n)$ and width $O(n)$
such that:
\begin{itemize}
 \item Its input code type is $(\ccode_1,\baderrors_0^\ccode)$ and
 its output code type is $(\ccode_n,\baderrors_{t/10}^\ccode)$.
 \item It is $(\mathsf{Id},\mathcal F_{\inject}^\ccode)$-classically-fault-tolerant,
 with
 \[
 \weightenum{\mathcal F_{\inject}^\ccode}{x}
 \le c_{\inject}^\ccode x
 \qquad(0\le x\le\epsilon_{*,\inject}^\ccode).
 \]
\end{itemize}
\end{lemma}

\begin{proof}
\textbf{Construction.}\enspace
Starting with one bit, grow each block of length $m<n$ to
$r=\min\{2m,n\}$ as in \zcref{fig:classical-changing-length}(a).
Copy $r-m$ bits twice and pass each remaining bit through an identity
gate. Apply $\mathsf{EC}^\ccode$ of \zcref{lem:classical-ec-gadget}
to the $r$ output bits. For $n=1$, use one identity gate.

\paragraph{Resources.}
Each step has constant depth and $O(r)$ locations. The block length
doubles except possibly in the last step, so the depth is $O(\log n)$
and the width is $O(n)$.

\paragraph{Correctness.}
Choose $\delta = t/20$.
For a step ending at block length \(r\), let \(\mathcal F_{\mathsf{EC},r}^\ccode\) be the bad fault families of the corresponding error correction gadget and let \(L_r\) be the locations of the growth part of the step.
We define the bad fault families of the growth as all subsets of size \(\lfloor\delta r\rfloor+1\)
\[
 \mathcal F_{\mathsf{grow}}^\ccode
 =\mathop{\boxplus}_r\{S\subseteq L_r:|S|=\lfloor\delta r\rfloor+1\}~.
\]
The overall bad fault families are the sum of these families and the bad fault families of the error correction gadgets \(\mathcal F_{\inject}^\ccode = \mathcal{F_{\mathsf{grow}}} \boxplus \mathop{\boxplus}_r \mathcal F_{\mathsf{EC},r}^\ccode\).
Consider the gadget executed on the input bit \(u\) under an $\mathcal F_{\inject}^\ccode$-avoiding fault.
In a growth step, suppose the $m$-bit block differs from the repetition code codeword $u^m$ in at most $tm/10$ positions.
Each wrong bit and each copying fault affect at most two output bits.
The post-growth $r$-bit string therefore differs from $u^r$ in at most
$2tm/10+2\delta r\le tr$ positions.
Thus, error correction gadget returns a block within $tr/10$ of $u^r$.
Induction from the input bit $u$ gives the claimed output type.

\paragraph{Weight enumerator.}
Let $C$ be an integer with $|L_r|\le Cr$ and put $k_r=\lfloor\delta r\rfloor+1$.
Choose $\epsilon_0>0$ with $eC\epsilon_0/\delta\le e^{-1/\delta}$.
Since $k_r\ge1$ and $\binom{Cr}{k_r}\le(eC/\delta)^{k_r}$, using the sum rule of \zcref{claim:ring_of_bad_sets}, for $0\le x\le\epsilon_0$ we have
\begin{align}
    \weightenum{\mathcal{F}_{\mathsf{grow}}^\ccode}{x} &\le \sum_{r} \binom{Cr}{k_r} x^{k_r}
    \le \sum_{r} \frac{x}{\epsilon_0}\binom{Cr}{k_r}\epsilon_0^{k_r} \le \sum_{r} \frac{x}{\epsilon_0}e^{-r} = O(x).
\end{align}
Set \(\epsilon_{*,\inject}^\ccode = \min(\epsilon_{*,\mathsf{EC}}^\ccode,\epsilon_0)\).
Since every set in \(\mathcal F_{\mathsf{EC},r}^\ccode\) is nonempty, we can apply the same argument to the bound in \zcref{lem:classical-ec-gadget}. Thus, for \(x \in (0,\epsilon_{*,\inject}^\ccode]\) we have
\begin{align}
    \weightenum{\mathcal F_{\inject}^\ccode}{x} \le O(x) + \frac{x}{\epsilon_{*,\mathsf{EC}}^\ccode}\sum_r 2^{-10r} = O(x).
\end{align}
\end{proof}
\FloatBarrier

We construct the ejection gadget by reversing the sequence
of block sizes
\zcref{fig:classical-changing-length}(b).

\begin{lemma}[Repetition code ejection gadget]
\label{lem:classical-ejection-gadget}
There are constants $\epsilon_{*,\EJECT}^\ccode,c_{\EJECT}^\ccode>0$
and a gadget $\EJECT^\ccode$ of depth $O(\log n)$ and width $O(n)$
such that:
\begin{itemize}
 \item Its input code type is $(\ccode_n,\baderrors_{t/10}^\ccode)$
 and its output code type is $(\ccode_1,\baderrors_0^\ccode)$.
 \item It is $(\mathsf{Id},\mathcal F_{\EJECT}^\ccode)$-classically-fault-tolerant,
 with
 \[
 \weightenum{\mathcal F_{\EJECT}^\ccode}{x}
 \le c_{\EJECT}^\ccode x
 \qquad(0\le x\le\epsilon_{*,\EJECT}^\ccode).
 \]
\end{itemize}
\end{lemma}
\begin{proof}
\textbf{Construction.}\enspace
For a block of length $m\ge2$, apply $\mathsf{EC}^\ccode$ of
\zcref{lem:classical-ec-gadget}, then retain a fixed
set of $m'=\lceil m/2\rceil$ bits as in \zcref{fig:classical-changing-length}(b).
In the last layer of the step, apply identity gates to the retained
bits and discard the others. Repeat until one bit remains. For $n=1$,
use one identity gate.

\paragraph{Resources.}
Each step has constant depth and $O(m)$ locations. Halving the block
length, rounded up, gives depth $O(\log n)$ and width $O(n)$.

\paragraph{Weight enumerator and Correctness.}
The argument is essentially identical to that of \zcref{lem:classical-injection-gadget}, so we only sketch it here.
Consider the gadget acting on an input \(u\) under a fault that avoids a family \(\mathcal F_{\EJECT}^\ccode\) chosen similarly to \(\mathcal F_{\inject}^\ccode\) in \zcref{lem:classical-injection-gadget}.
Whenever a step begins with at most $tm$ errors, EC reduces the number errors to at most $tm/10$.
Even if all these errors occur on retained bits, the last layer leaves at most $tm/10+\delta m\le tm/5<tm'$ errors where \(\delta\) is the fraction of faulty gates between error correction gadgets.
Thus the error fraction stays at most $t$.
For length one the error count is zero since $t<1$.
The analysis of the weight enumerator is as in \zcref{lem:classical-injection-gadget}.
\end{proof}

\subsection{Friendly injection gadget}
\label{sec:friendly-repetition}
Here, we obtain a strengthened version of the repetition code injection gadget~\zcref{lem:classical-injection-gadget}. The strengthened gadget, \zcref{cor:classical-friendly-injection-gadget}, further guarantees that, except with probability exponentially small in $n$, every input string produces an output that is close to some codeword. It is obtained by composing~\zcref{lem:classical-injection-gadget} with a friendly repetition code error-correction gadget, which we construct below. The cost however is that the depth of the gadget increases from $O(\log n)$ to $O(n)$.

At its core, the construction of our friendly error correction gadget is fairly similar to that of concatenated codes.
Instead of running the usual constant-depth EC gadget in isolation, we are recursively applying a majority vote.

\begin{lemma}[Friendly error correction gadget]
\label{lem:classical-friendly-ec-gadget}
\label{thm:rep-friendly-gadgets}
 For every $n\ge1$, there is a gadget
 $\mathsf{FEC}^\ccode$ of depth $O(n)$ and width $\poly(n)$
 with the following properties.
 \begin{itemize}
  \item It has input code type $(\ccode_n,\baderrors_t^\ccode)$
  and output code type $(\ccode_n,\baderrors_{t/10}^\ccode)$.
  \item It is a $(\mathsf{Id},\mathcal F_{\mathsf{FEC}}^\ccode)$-classically-fault-tolerant
  gadget for a bad set family $\mathcal F_{\mathsf{FEC}}^\ccode$ on its
  locations. For some constant $\epsilon_*>0$,
  \[
   \weightenum{\mathcal F_{\mathsf{FEC}}^\ccode}{x}
        \le 2^{-\Omega(n)}\qquad(0\le x\le\epsilon_*).
  \]
  \item
  It is friendly: subject to a $\mathcal F_{\mathsf{FEC}}^\ccode$-avoiding fault,
  \emph{every} input string produces an output differing from some
  repetition codeword on a $\baderrors_{t/10}^\ccode$-avoiding set. I.e., the output is close to some codeword.
 \end{itemize}
\end{lemma}

\begin{figure}[!htbp]
 \centering
 \begin{tikzpicture}[x=1cm,y=1cm,draw=black,text=black,
   every node/.style={font=\footnotesize,align=center},
   gate/.style={draw=black,minimum height=.6cm,inner sep=3pt},
   recursive/.style={gate,fill=black!5,minimum width=.8cm},
   bits/.style={draw=black,minimum width=1.4cm,minimum height=.45cm,inner sep=2pt},
   wire/.style={->,draw=black}]
  \node[anchor=west,font=\small\bfseries] at (0,.85)
    {(a) $\mathsf{FEC}^\ccode_n$ applies two identical rounds of \(R_n\)};
  \node[bits] (input) at (1.2,0) {$w_1\;w_2\;\cdots\;w_n$};
  \node[recursive,minimum width=2cm] (first) at (5,0) {$R_n$};
  \node[recursive,minimum width=2cm] (second) at (9,0) {$R_n$};
  \node[bits] (output) at (12.8,0) {$y_1\;y_2\;\cdots\;y_n$};
  \draw[wire] (input)--node[above] {$n$ bits}(first);
  \draw[wire] (first)--node[above] {$n$ bits}(second);
  \draw[wire] (second)--node[above] {$n$ bits}(output);

  \node[anchor=west,font=\small\bfseries] at (0,-1.05)
    {(b) One round $R_n$ makes 3 parallel calls to $\mathsf{FEC}^\ccode_b$, with $b=\lceil n/2\rceil$};
  \node (w) at (.05,-3) {$w$};
  \node[gate] (ecin) at (.85,-3) {$\mathsf{EC}^\ccode_n$};
  \node[gate,minimum height=2.8cm,minimum width=1.55cm] (copy) at (2.45,-3)
    {make three \\copies \\of first \\$b$ bits $z$};
  \draw[wire] (w)--(ecin);
  \draw[wire] (ecin)--(copy);
  \foreach \yy/\ii in {-2/1,-3/2,-4/3} {
   \node[bits] (z\ii) at (4.2,\yy) {$z_1\;\cdots\;z_b$};
   \node[recursive] (small\ii) at (5.7,\yy) {$\mathsf{FEC}^\ccode_b$};
   \node[bits,minimum width=1.6cm] (v\ii) at (7.3,\yy)
     {$v_{\ii1}\;\cdots\;v_{\ii b}$};
   \draw[wire] (copy.east |- z\ii.west)--(z\ii);
   \draw[wire] (z\ii)--(small\ii);
   \draw[wire] (small\ii)--(v\ii);
  }
  \node[gate,minimum height=2.8cm,minimum width=1.1cm] (maj) at (9,-3)
    {bitwise\\$\MAJ_3$};
  \foreach \ii in {1,2,3}
    \draw[wire] (v\ii.east)--(maj.west |- v\ii.east);
  \node[gate] (ecmid) at (10.35,-3) {$\mathsf{EC}^\ccode_b$};
  \node[gate] (grow) at (11.65,-3) {grow\\$b\to n$};
  \node[gate] (ecout) at (13,-3) {$\mathsf{EC}^\ccode_n$};
  \node (next) at (14,-3) {$w'$};
  \draw[wire] (maj)--(ecmid);
  \draw[wire] (ecmid)--(grow);
  \draw[wire] (grow)--(ecout);
  \draw[wire] (ecout)--(next);
  \node at (4.2,-1.5) {$b$-bit copies};
  \node at (7.3,-1.5) {$b$-bit outputs};
  \node at (14,-3.5) {$n$ bits};
 \end{tikzpicture}
 \caption{Recursive construction of friendly repetition correction. $\mathsf{FEC}^\ccode_n$ makes three calls to $\mathsf{FEC}^\ccode_b$ in each of its two rounds, with $b=\lceil n/2\rceil$. $\mathsf{EC}^\ccode_m$ is ordinary correction on
 $m$ bits. Within a round, the retained string $z$ is
 copied into three separate registers, and $v_{ij}$ is output bit $j$
 of call $i$. Bitwise majority produces $b$ bits which are then copied either
 once or twice to reach exactly $n$ bits.}
 \label{fig:friendly-repetition-circuit}
\end{figure}
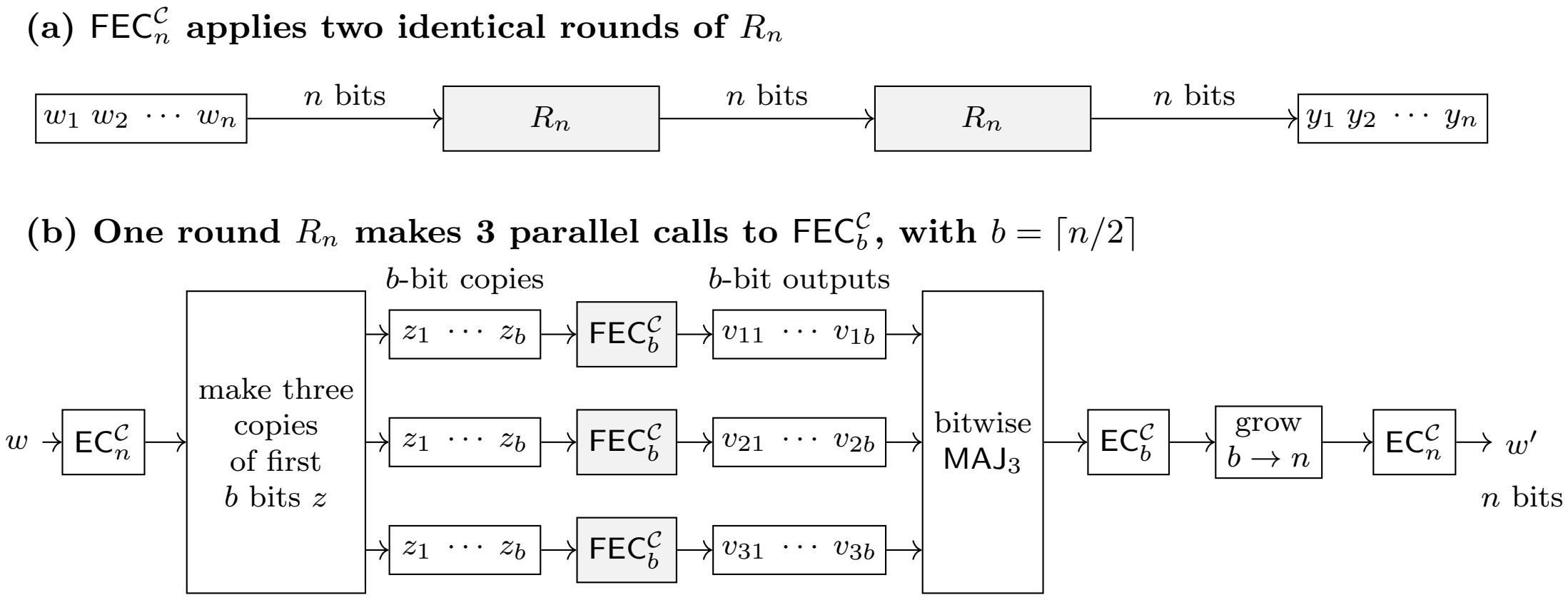

We give some intuition before providing the formal proof. To implement $\mathsf{FEC}^\ccode_n$, over the two rounds we perform six recursive calls to $\mathsf{FEC}^\ccode_b$ for $b = \lceil n/2\rceil$, and the claim is that we can tolerate up to one failure among these six calls.

Observe that if there are no failed recursive calls in a given round, then regardless of what input was provided at the start of that round, it will output a valid codeword with probability $1 - 2^{-\Omega(n)}$. In particular, if a failure happens in the \emph{first} round and none happens in the second round, then $\mathsf{FEC}^\ccode_n$ results in a valid codeword regardless of the input, provided the copying, majority, and error correction do not incur an exponentially unlikely number of faults.

The remaining case to consider is that a failure happens only in the \emph{second} round. Because none happened in the first round, the input to the second round is a valid codeword. In this case, the two successful recursive calls will dictate the majority, so $\mathsf{FEC}^\ccode_n$ still results in a valid codeword, again provided the other operations do not incur an exponentially unlikely number of faults.

\begin{proof}
\textbf{Construction.}\enspace
Write $\mathsf{EC}^\ccode_m$ for the length-$m$ gadget of
\zcref{lem:classical-ec-gadget}. For $n=1$,
$\mathsf{FEC}^\ccode_1$ is an identity gate. For $n\ge2$, set
$b=\lceil n/2\rceil$ and $\mathsf{FEC}^\ccode_n$ is the composition of two rounds $R_n\circ R_n$ as in
\zcref{fig:friendly-repetition-circuit}. In each round $R_n$, apply
$\mathsf{EC}^\ccode_n$ and make three copies of the first $b$ bits.
Apply $\mathsf{FEC}^\ccode_b$ to the three copies in parallel and take
their coordinatewise majority. Apply $\mathsf{EC}^\ccode_b$, copy each
bit once or twice to reach length $n$, and apply $\mathsf{EC}^\ccode_n$.

\paragraph{Resources.}
The two rounds run in sequence, with three parallel calls in each.
All other operations in a round have constant depth and $O(n)$ locations.
Thus the depth $D(n)$ and width $W(n)$ satisfy
\[
 D(n)\le2D(b)+O(1),\qquad W(n)\le3W(b)+O(n).
\]
Iterating for $\lceil\log_2 n\rceil$ levels gives $D(n)=O(n)$ and
$W(n)=O(n^{\log_2 3})$.

\paragraph{Correctness.}
Put $\eta=t/10$. By \zcref{lem:classical-ec-gadget}, when subject to a \(\mathcal{F}^{\ccode}_{\mathsf{EC}}\)-avoiding fault, $\mathsf{EC}^\ccode_m$ takes a block with at most $tm$ errors
to one with at most $\eta m$ errors whenever it has at most $\delta m$
faults. Let $a\ge1$ bound the number of output bits affected by one
fault in a copying or majority circuit. Fix
$\lambda=t/(4a)$.
Define \(\mathcal{F}^{(3)}_n\) to be the \(\boxplus\)-sum of the bad fault supports \(\mathcal{F}^{\ccode}_{\mathsf{EC}}\) of the four $\mathsf{EC}^\ccode_n$ and two $\mathsf{EC}^\ccode_b$ gadgets.

Write $\mathcal F_n$ for $\mathcal F_{\mathsf{FEC}}^\ccode$ with length $n$.
Set $\mathcal F_1=\{\{\ell\}\}$ for the identity gate location $\ell$.
For $n\ge2$, let $L_{\rm out}$ be the locations of the copy, majority, and growth steps.
For $i\in[6]$, let
$\mathcal F_b^{(i)}$ be $\mathcal F_b$ on the locations of application $i$ of $\mathcal F_{\mathsf{FEC}}^\ccode$.
Define the following family of bad fault supports which does not permit a weight \(\lambda n\) fault on \(L_{\mathrm{out}}\), two faulty $\mathsf{FEC}^\ccode_b$ applications, or any faulty $\mathsf{EC}^\ccode$ applications.\footnote{Note that due to the recursive structure, there are faulty $\mathsf{EC}^\ccode$ applications permitted inside of $\mathsf{FEC}^\ccode_b$. It may seem rather strange why we permit $\mathsf{FEC}^\ccode_b$ to fail but not $\mathsf{EC}^\ccode_b$ despite the same input size. $\mathsf{FEC}^\ccode_b$ invokes even smaller instances of $\mathsf{EC}^\ccode$ which have an even larger chance of failure. However, this is protected by the majority vote.}
\begin{align}
 \mathcal{F}_n &= \mathcal{F}_n^{(1)} \boxplus \mathcal{F}_n^{(2)} \boxplus \mathcal{F}_n^{(3)}
 \label{eq:friendly-three-copy-family}\\
 \mathcal{F}_n^{(1)} &:=\{S\subseteq L_{\rm out}: |S|=\lfloor\lambda n\rfloor+1\} \\
 \mathcal{F}_n^{(2)} &:= \mathop{\boxplus}_{1\le i<j\le6}
   \bigl(\mathcal{F}_b^{(i)}\circledast\mathcal{F}_b^{(j)}\bigr)
\end{align}
For $n\ge2$, consider the gadget subject to an $\mathcal F_n$-avoiding fault with support $X$. Then
$|X\cap L_{\rm out}|\le\lambda n$, and $X$ is
$\mathcal F_b^{(i)}$-avoiding for at least five of the six $\mathsf{FEC}^\ccode_b$ gadgets.

We will prove correctness and friendliness by induction.
For \(n=1\), an $\mathcal F_1$-avoiding fault must be trivial.
Now, consider \(n\ge 2\), and suppose a round starts within $tn$ errors of a codeword $u^n$. After the first EC and copying, each $\mathsf{FEC}^\ccode_b$ receives a word with at most
$(\eta+a\lambda)n\le(\eta+a\lambda)2b<tb$ errors relative to $u^b$.
In this round, $X$ is $\mathcal F_b^{(i)}$-avoiding for at least two $\mathsf{FEC}^\ccode_b$ gadgets.
By induction, there are two outputs which each differ from $u^b$ in at most $\eta b$
positions. Thus, the majority is $u$ regardless of
the third output. Including faults in majority, there are at most
$2\eta b+a\lambda n<tb$ errors after the majority.
The next EC reduces this to $\eta b$, copying produces at most $2\eta b+a\lambda n<tn$ errors, and the final EC reduces this to $\eta n$. Since $\eta\le t$, both rounds return
blocks encoding the same bit $u$.

\paragraph{Friendliness.}
For an arbitrary input, consider the round in which $X$ is
$\mathcal F_b^{(i)}$-avoiding for all three $\mathsf{FEC}^\ccode_b$ gadgets.
By induction, their outputs are within $\eta b$ of $u_1^b,u_2^b,u_3^b$ for some bits
$u_1,u_2,u_3$. Put $u=\MAJ_3(u_1,u_2,u_3)$. Their coordinate-wise
majority differs from $u^b$ in at most
$3\eta b+a\lambda n\le(3\eta+2a\lambda)b<tb$ positions, including gate
faults. Applying $\mathsf{EC}^\ccode_b$, copying to length $n$, and applying
$\mathsf{EC}^\ccode_n$ therefore gives a word within $\eta n$ of $u^n$.
By construction of \(\mathcal{F}_n\), at least one round is $\mathcal F_b^{(i)}$-avoiding for all three $\mathsf{FEC}^\ccode_b$ gadgets.
If it is the first round, then the correctness argument applies to the second and the overall gadget is still friendly.
We illustrate the two cases below.
Labels above the arrows are the number of $\mathsf{FEC}^\ccode_b$ gadgets for which the fault is $\mathsf{FEC}^\ccode_b$-avoiding in each round.
\[
 \begin{array}{ccccc}
 \text{arbitrary input} &\xrightarrow{\ 3\ }&
 \text{within }\eta n\text{ of }u^n &\xrightarrow{\ \ge2\ }&
 \text{within }\eta n\text{ of }u^n\\[2pt]
 \text{arbitrary input} &\xrightarrow{\ \ge2\ }&
 \text{arbitrary word} &\xrightarrow{\ 3\ }&
 \text{within }\eta n\text{ of }u^n
 \end{array}
\]

\paragraph{Weight enumerator.}
Take an integer $C$ with $|L_{\rm out}|\le Cn$. By the sum rule of
\zcref{claim:ring_of_bad_sets}, \(\mathcal{F}^{(1)}_n\) in
\zcref{eq:friendly-three-copy-family} contributes at most
$\binom{Cn}{\lfloor\lambda n\rfloor+1}x^{\lfloor\lambda n\rfloor+1}$.
For \(\mathcal{F}^{(2)}_n\), the two families in the product are supported on disjoint
locations, so the product rule gives\footnote{One can also use \zcref{lem:witness-substitution}.}
\begin{equation}
 \weightenum{\mathcal F_n}{x}
 \le \binom{Cn}{\lfloor\lambda n\rfloor+1}x^{\lfloor\lambda n\rfloor+1}
      +\binom{6}{2}\bigl(\weightenum{\mathcal F_b}{x}\bigr)^2 + \weightenum{\mathcal{F}^{(3)}_n}{x}.
 \label{eq:friendly-three-copy-recursion}
\end{equation}

Choose $\epsilon_* \in (0, 2^{-10}]$ such that \(\epsilon_* \le \epsilon_{*,\mathsf{EC}}^\ccode\), \(eC\epsilon_*/\lambda \le 1\), and $(eC\epsilon_*/\lambda)^\lambda\le 2^{-10}$. Now restrict $0\le x\le\epsilon_*$.
We have that
\begin{align*}
 \binom{Cn}{\lfloor\lambda n\rfloor+1}x^{\lfloor\lambda n\rfloor+1}&\le(eCx/\lambda)^{\lfloor\lambda n\rfloor+1}\le 2^{-10n}\\
 \weightenum{\mathcal{F}^{(3)}_n}{x} &\le 4\cdot2^{-10n} + 2\cdot2^{-5n}~.
\end{align*}
For $n=1$, $\weightenum{\mathcal F_1}{x}=x\le 2^{-10}$.
For $n\ge2$, inducting using $2b\ge n$ and the previous bounds, gives
\[
 \weightenum{\mathcal F_n}{x}
 \le 15(\weightenum{\mathcal F_b}{x})^2 + 5\cdot2^{-10n} + 2\cdot2^{-5n} \le 2^{-2n}/30 = 2^{-\Omega(n)}.
\]
\end{proof}

\FloatBarrier

We now combine ordinary injection and friendly correction to obtain a linear-depth friendly injection gadget.
\begin{lemma}[Friendly repetition code injection gadget]
\label{cor:classical-friendly-injection-gadget}
 There are
 constants $\epsilon_{*,\mathsf{FINJECT}}^\ccode,C_{\mathsf{FINJECT}}^\ccode>0$ and an injection gadget
 $\mathsf{FINJECT}^\ccode$ of depth $O(n)$ and width $\poly(n)$ such that:
 \begin{itemize}
  \item It has input code type $(\ccode_1,\baderrors_0^\ccode)$ and output
 code type $(\ccode_n,\baderrors_{t/10}^\ccode)$.
  \item The gadget is $(\mathsf{Id},\mathcal G_{\mathsf{FINJECT}}^\ccode)$-classically-fault-tolerant, with
   \[
  \weightenum{\mathcal G_{\mathsf{FINJECT}}^\ccode}{x}\le C_{\mathsf{FINJECT}}^\ccode x
       \qquad(0\le x\le\epsilon_{*,\mathsf{FINJECT}}^\ccode).
 \]
  \item It is friendly: There exists a bad family $\mathcal M_{\mathsf{FINJECT}}^\ccode$ such that on a $\mathcal M_{\mathsf{FINJECT}}^\ccode$-avoiding fault support, its output differs
  from some repetition codeword on a $\baderrors_{t/10}^\ccode$-avoiding
  set, even when the fault support is not $\mathcal G_{\mathsf{FINJECT}}^\ccode$-avoiding.
  Although this codeword may encode the wrong bit.
   \[
  \weightenum{\mathcal M_{\mathsf{FINJECT}}^\ccode}{x}\le 2^{-\Omega(n)}
       \qquad(0\le x\le\epsilon_{*,\mathsf{FINJECT}}^\ccode).
 \]
  In other words, except with exponentially small probability given by the weight enumerator bound, the gadget outputs a well-defined codeword.
 \end{itemize}
\end{lemma}
\begin{proof}
\textbf{Construction.}\enspace
Inject the input bit into a length-$n$ repetition block using
\zcref{lem:classical-injection-gadget}, then apply friendly EC from
\zcref{lem:classical-friendly-ec-gadget}. Thus
$\mathsf{FINJECT}^\ccode=\mathsf{FEC}^\ccode\circ\inject^\ccode$.

\paragraph{Resources.}
Injection takes depth $O(\log n)$ and friendly EC takes depth $O(n)$.
The total depth is $O(n)$ and the width is polynomial in $n$.

\paragraph{Correctness.}
On the locations of the composed gadget, define
\[
 \mathcal G_{\mathsf{FINJECT}}^\ccode
 =\mathcal F_{\inject}^\ccode\boxplus\mathcal F_{\mathsf{FEC}}^\ccode,
 \qquad
 \mathcal M_{\mathsf{FINJECT}}^\ccode=\mathcal F_{\mathsf{FEC}}^\ccode.
\]
For a $\mathcal G_{\mathsf{FINJECT}}^\ccode$-avoiding fault, ordinary
injection returns a block within $tn/10$ of $u^n$ for the input bit $u$.
This is less than the $tn$ input error requirement of \zcref{lem:classical-friendly-ec-gadget},
so friendly EC returns a block within $tn/10$ of $u^n$.

\paragraph{Friendliness.}
For a $\mathcal M_{\mathsf{FINJECT}}^\ccode$-avoiding fault, the
friendliness guarantee of \zcref{lem:classical-friendly-ec-gadget} applies
to any word supplied by injection. The output is within $tn/10$ of
some repetition codeword, whose value may differ from $u$.

\paragraph{Weight enumerator.}
Choose $\epsilon_{*,\mathsf{FINJECT}}^\ccode>0$ below both gadget
thresholds. By \zcref{lem:classical-friendly-ec-gadget},
$\weightenum{\mathcal M_{\mathsf{FINJECT}}^\ccode}{x}\le 2^{-\Omega(n)}$
on this interval.
Every element in this family is nonempty, so \zcref{claim:ring_of_bad_sets} and \zcref{lem:classical-injection-gadget}
give, for $0\le x\le\epsilon_{*,\mathsf{FINJECT}}^\ccode$,
\[
 \weightenum{\mathcal G_{\mathsf{FINJECT}}^\ccode}{x}
 \le c_{\inject}^\ccode x+
 \frac{x}{\epsilon_{*,\mathsf{FINJECT}}^\ccode}
 \weightenum{\mathcal M_{\mathsf{FINJECT}}^\ccode}{\epsilon_{*,\mathsf{FINJECT}}^\ccode}
 \le C_{\mathsf{FINJECT}}^\ccode x
\]
for a constant $C_{\mathsf{FINJECT}}^\ccode$ independent of $n$.
\end{proof}

\FloatBarrier

\subsection{Computing a function from noisy input bits}
\label{sec:replicated-decoding}

This subsection combines the gadgets of
\zcref{sec:ordinary-repetition,sec:friendly-repetition} to fault-tolerantly compute a classical function on
bare input bits. First, friendly injection (\zcref{cor:classical-friendly-injection-gadget}) lets us compute an arbitrary
Boolean function of a slightly changed input, with $O(n)$ additional
depth overhead for length-$n$ repetition outputs. For functions satisfying certain robustness conditions, we reduce
this additional depth to $O(\log n)$.

\subsubsection{Arbitrary functions on arbitrary inputs}
The following proposition shows that, for a function $f$ and a `bare' input $v$, we can fault-tolerantly compute $f(w)$, where $w$ is \emph{some} string close to $v$.

\begin{prop}[Computing from arbitrary input bits]
\label{lem:classical-unpromised-computation}
Let $f:\{0,1\}^m\to\{0,1\}$ have a Boolean circuit of depth $d$
and $L$ locations. For every $n\ge1$,
there is a Boolean circuit of depth $O(n+d)$ and
width $\mathrm{poly}(m,n,L)$ satisfying:
\begin{itemize}
  \item it has $m$ bare input bits (i.e. blocks of type
$(\ccode_1,\baderrors_0^\ccode)$) and one output block of type
$(\ccode_n,\baderrors_{t/10}^\ccode)$,
  \item there are constants
$\epsilon_*,C>0$ and, for every integer $1 \leq k \le m$, a bad set family
$\mathcal F_{\mathrm{arb},k}^\ccode$ on the circuit locations such that
\begin{equation*}
 \weightenum{\mathcal F_{\mathrm{arb},k}^\ccode}{x}
 \le \mathrm{poly}(m,n,L)\,2^{-\Omega(n)}+\binom{m}{k}(Cx)^k
 \qquad(0\le x\le\epsilon_*),
\end{equation*}
\item for every input $v\in\{0,1\}^m$ and every fault on an
$\mathcal F_{\mathrm{arb},k}^\ccode$-avoiding support, the output differs from $f(w)^n$
on a $\baderrors_{t/10}^\ccode$-avoiding set for some
$w\in\{0,1\}^m$ with Hamming distance $d_H(w,v)<k$.
\end{itemize}
\end{prop}
\begin{proof}
\textbf{Construction.}\enspace
For each $i\in[m]$, inject $v_i$ into a length-$n$ repetition block
using $\mathsf{FINJECT}^\ccode$ of \zcref{cor:classical-friendly-injection-gadget}. We compute $f$ on the $m$
blocks using the fault-tolerant gate gadgets of \zcref{sec:ordinary-repetition},
with ordinary EC on idle blocks.

\paragraph{Resources.}
The $m$ injections run in parallel in depth $O(n)$. Each of the $d$
layers of $f$ takes constant depth, so the total depth is $O(n+d)$.
The $m$ injections and $O(L)$ subsequent gadgets each have polynomial
width in $n$, giving width $\mathrm{poly}(m,n,L)$.

\paragraph{Correctness.}
For each $i\in[m]$, let $\mathcal G_i,\mathcal M_i$ be the families
$\mathcal G_{\mathsf{FINJECT}}^\ccode,\mathcal M_{\mathsf{FINJECT}}^\ccode$
on the locations of the $i$th injection. Let $\mathcal H$ be the
$\boxplus$-sum of all $\mathcal M_i$ and the bad families of the gate gadgets
used to evaluate $f$, including initialization and EC. On the locations of the full circuit, define
\[
 \mathcal F_{\mathrm{arb},k}^\ccode
 =\mathcal H\boxplus
 \left(\mathop{\boxplus}_{\substack{I\subseteq[m]\\ |I|=k}}
       \mathop{\circledast}_{i\in I}\mathcal G_i\right).
\]
For an $\mathcal F_{\mathrm{arb},k}^\ccode$-avoiding fault with support $X$,
$X$ is $\mathcal M_i$-avoiding for each injection gadget. By
\zcref{cor:classical-friendly-injection-gadget}, for some bit $w_i$, block $i$ differs from
$w_i^n$ in at most $tn/10$ positions.
This bit is equal to the input $w_i=v_i$ whenever $X$ is $\mathcal G_i$-avoiding.
$X$ is $\mathcal G_i$-avoiding for all but at most \(k-1\) injection gadgets, so $d_H(w,v)<k$.
Since $X$ is $\mathcal H$-avoiding, the protected gates
return an encoding of $f(w)$ with at most $tn/10$ erroneous positions.

\paragraph{Weight enumerator.}
Below a common constant threshold \(\epsilon_*\), \zcref{cor:classical-friendly-injection-gadget}
gives $\weightenum{\mathcal G_i}{x}\le Cx$ and
$\weightenum{\mathcal M_i}{x}\le 2^{-\Omega(n)}$. Each subsequent
gate gadget has bad set weight enumerator $2^{-\Omega(n)}$ by \zcref{sec:ordinary-repetition},
so $\weightenum{\mathcal H}{x}\le\mathrm{poly}(m,n,L)\,2^{-\Omega(n)}$.
Distinct injections have disjoint locations, so the sum and product rules of
\zcref{claim:ring_of_bad_sets} give the result for \(x \in [0,\epsilon_*]\)
\begin{align*}
 \weightenum{\mathcal F_{\mathrm{arb},k}^\ccode}{x}
 \le \weightenum{\mathcal H}{x}
 +\sum_{\substack{I\subseteq[m]\\|I|=k}}
    \prod_{i\in I}\weightenum{\mathcal G_i}{x}
 \le \weightenum{\mathcal H}{x}+\binom{m}{k}(Cx)^k.
\end{align*}
\end{proof}

\subsubsection{Robust functions on promised inputs}
\label{sec:replicated-classical}
We now reduce the $O(n)$ injection overhead of
\zcref{lem:classical-unpromised-computation} to $O(\log n)$ when the
input is promised to be close to an ideal set and the function
tolerates a constant fraction of input errors.

\begin{definition}[Robust function]
\label{def:robust-function}
Let $\mathcal S_u\subseteq\{0,1\}^n$ be sets
representing value $u\in\mathcal U$. For $\delta>0$, a function
$f:\{0,1\}^n\to\mathcal U$ is $\delta$-robust with respect to
these sets if
\begin{equation}
 f(w)=u\quad\text{if }s\in\mathcal S_u
                  \text{ and }d_H(w,s)\le\delta n.
 \label{eq:replicated-robustness}
\end{equation}
\end{definition}

For example, majority is robust for every $\delta<1/2$ with
$\mathcal S_0=\{0^n\}$ and $\mathcal S_1=\{1^n\}$. Further use cases include decoding logical values from a CSS codeword string in~\zcref{sec:fully-quantum}.
This robustness lets us tolerate input positions whose injections
fail. We can therefore use ordinary injection and only need to apply friendly correction to repetition
blocks of $O(\log n)$ length, which  costs $O(\log n)$ depth rather than $O(n)$ in the general case of~\zcref{lem:classical-unpromised-computation}.

\begin{prop}[Computing a robust function from promised inputs]
\label{prop:replicated-classical}
Let $f:\{0,1\}^n\to\{0,1\}$ be $\delta$-robust with respect to
$\mathcal S_0,\mathcal S_1$, where $\delta>0$ is constant, and have
a Boolean circuit of polynomial size and depth at most $d$.
For all sufficiently large $n$, there is a Boolean circuit of depth
$O(d+\log n)$, width $\poly(n,d)$, satisfying:
\begin{itemize}
\item it has $n$ bare input bits $v$, promised to
satisfy $d_H(v,s)\le\delta n/2$ for some $u\in\{0,1\}$ and $s\in\mathcal S_u$, and one output block of type $(\ccode_n,\baderrors_{t/10}^\ccode)$,
intended to encode $u=f(s)$.
\item there is a bad set family
$\mathcal F_{\mathrm{rob}}^\ccode $ and some constant $\epsilon_*>0$ for which
\[
 \weightenum{\mathcal F_{\mathrm{rob}}^\ccode}{x}\le \textcolor{black}{2^{-\Omega(n)}}
 \qquad(0\le x\le\epsilon_*),
\]
\item  Subject to an
$\mathcal F_{\mathrm{rob}}^\ccode$-avoiding fault, the output differs
from $f(s)^n$ on at most $tn/10$ coordinates.
\end{itemize}
\end{prop}

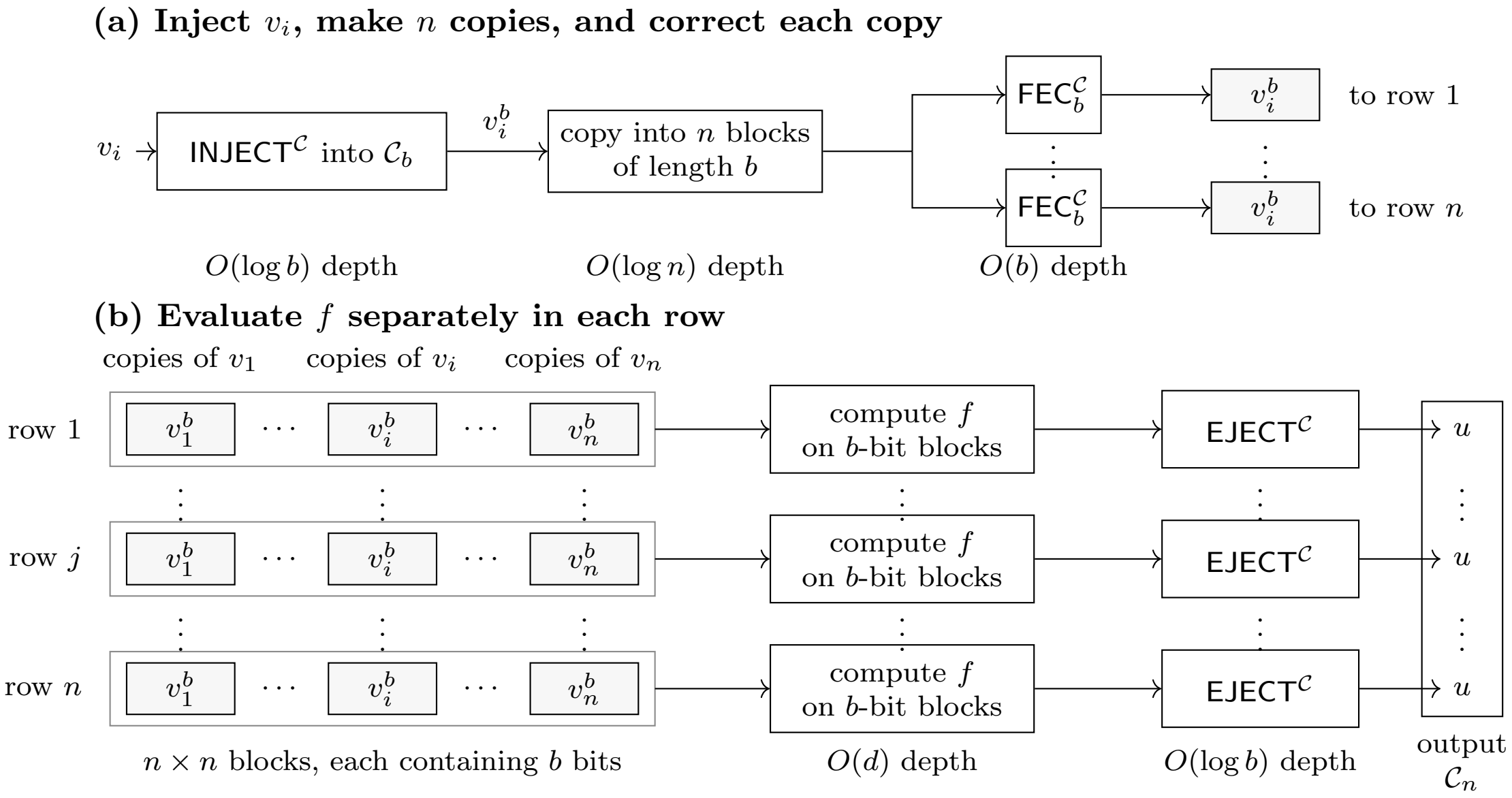
\begin{figure}[!htbp]
 \centering
 \begin{tikzpicture}[x=.98cm,y=.9cm,draw=black,
   every node/.style={font=\footnotesize,align=center,text=black},
   box/.style={draw=black,minimum height=.75cm,inner sep=3pt},
   cell/.style={draw=black,fill=gray!6,minimum width=1.05cm,
     minimum height=.5cm,inner sep=2pt},
   wire/.style={->,draw=black}]
  \node[anchor=west,font=\small\bfseries,text=black] at (0,1.38)
    {(a) Inject $v_i$, make $n$ copies, and correct each copy};
  \node (raw) at (.3,0) {$v_i$};
  \node[box,text width=2.6cm] (inj) at (2.2,0)
    {$\inject^{\mathcal C}$ into $\ccode_b$};
  \node[box,text width=2.45cm] (copy) at (6,0)
    {copy into $n$ blocks\\of length $b$};
  \foreach \yy/\jj in {.61/1,-.61/n} {
    \node[box,text=black] (correct\jj) at (9.65,\yy) {$\mathsf{FEC}^\ccode_b$};
    \node[cell] (bit\jj) at (11.75,\yy) {$v_i^b$};
    \draw[wire] (correct\jj) -- (bit\jj);
    \node[anchor=west,text=black] at (12.45,\yy) {to row $\jj$};
  }
  \node at (9.65,0) {$\vdots$};
  \node at (11.75,0) {$\vdots$};
  \draw[wire] (raw) -- (inj);
  \draw[wire] (inj) -- node[above] {$v_i^b$} (copy);
  \draw (copy.east) -- (8.25,0);
  \draw[wire] (8.25,0) |- (correct1.west);
  \draw[wire] (8.25,0) |- (correctn.west);
  \node at (2.2,-1.26) {$O(\log b)$ depth};
  \node at (6,-1.26) {$O(\log n)$ depth};
  \node at (9.65,-1.26) {$O(b)$ depth};

  \node[anchor=west,font=\small\bfseries,text=black] at (0,-1.8)
    {(b) Evaluate $f$ separately in each row};
  \foreach \xx/\ii in {1/1,3/i,5/n}
    \node at (\xx,-2.25) {copies of $v_{\ii}$};
  \foreach \yy/\jj in {-3/1,-4.4/j,-5.8/n} {
   \node[anchor=east] at (.15,\yy) {row $\jj$};
   \draw[draw=black!45] (.3,\yy-.4) rectangle (5.7,\yy+.4);
   \node[cell] at (1,\yy) {$v_1^b$};
   \node at (2,\yy) {$\cdots$};
   \node[cell] at (3,\yy) {$v_i^b$};
   \node at (4,\yy) {$\cdots$};
   \node[cell] at (5,\yy) {$v_n^b$};
   \node[box,text width=2.35cm,minimum height=.85cm] (fun\jj) at (8.15,\yy)
     {compute $f$\\on $b$-bit blocks};
   \node[box,text width=1.7cm,text=black] (out\jj) at (11.7,\yy)
     {$\EJECT^\ccode$};
   \node (ans\jj) at (13.7,\yy) {$u$};
   \draw[wire] (5.7,\yy) -- (fun\jj);
   \draw[wire] (fun\jj) -- (out\jj);
   \draw[wire] (out\jj) -- (ans\jj);
  }
  \foreach \yy in {-3.7,-5.1}
    \foreach \xx in {1,3,5,8.15,11.7,13.7}
      \node at (\xx,\yy) {$\vdots$};
  \node at (3,-6.6) {$n\times n$ blocks, each containing $b$ bits};
  \node at (8.15,-6.6) {$O(d)$ depth};
  \node at (11.7,-6.6) {$O(\log b)$ depth};
  \draw[draw=black] (13.3,-6.1) rectangle (14.1,-2.7);
  \node at (13.7,-6.6) {output\\$\ccode_n$};
 \end{tikzpicture}
 \caption{Construction for \zcref{prop:replicated-classical},
 with $b=\Theta(\log n)$. Panel (a) is run in parallel for all $n$
 input bits. Its outputs form the columns of the array in panel (b).
 Each small box contains one $b$-bit repetition block. All subsequent operations stay within
 their row, with ordinary EC on idle blocks. The labels show ideal
 values. On an $\mathcal F_{\mathrm{rob}}^\ccode$-avoiding support, the $n$ final bits form one repetition
 block encoding $u=f(s)$ with at most $tn/10$ errors.}
 \label{fig:replicated-repetition}
\end{figure}

\begin{proof}
\textbf{Construction.}\enspace
Take $b=\Theta(\log n)$. For each $i \in [n]$ we use the procedure in panel (a) \zcref{fig:replicated-repetition}: we inject $v_i$ into a length-$b$ repetition block using~\zcref{lem:classical-injection-gadget}, then fanout using the standard classical fault-tolerant gadgets in \zcref{sec:ordinary-repetition} into $n$ blocks, apply \(\mathsf{FEC}^{\mathcal C}\) of~\zcref{lem:classical-friendly-ec-gadget} and give one block to each row. Each bit $v_i$ in the input string $v$ is associated to column $i$ in the grid in panel (b) of \zcref{fig:replicated-repetition}. This column contains ideally $n$ length-$b$ repetition code blocks all encoding $v_i$.
Now, in each row, we
compute $f$ with using fault-tolerant gates on the length-$b$ repetition code blocks from \zcref{sec:ordinary-repetition}. Finally we eject \zcref{lem:classical-ejection-gadget} the computed outputs from the length-$b$ repetition code blocks.

\paragraph{Resources.}
Ordinary injection and ejection each take $O(\log b)$ depth.
Copying takes $O(\log n)$, friendly EC takes $O(b)$, and evaluating $f$
takes $O(d)$. Thus the depth is $O(d+\log n)$. There are polynomially
many length-$b$ gadgets, each of polynomial width.

\paragraph{Correctness.}
Let $\mathcal S_i$ be the $\boxplus$-sum of the bad families for injecting and
copying $v_i$. We associate each $\mathsf{FEC}^\ccode_b$ in panel (a) to the
row receiving its output. Let $\mathcal R_j$ be the $\boxplus$-sum of the bad
families for the $n$ friendly corrections feeding row $j$, its protected
computation of $f$, and its ejection. Each family includes the
initialization and ordinary EC used by its gadgets.
Set $k=\lfloor\delta n/2\rfloor+1$ and $\ell=\lfloor tn/10\rfloor+1$.
On the locations of the full circuit, define
\[
 \mathcal F_{\mathrm{rob}}^\ccode =
 \left(\mathop{\boxplus}_{\substack{I\subseteq[n]\\ |I|=k}}
       \mathop{\circledast}_{i\in I}\mathcal S_i\right)
 \boxplus
 \left(\mathop{\boxplus}_{\substack{J\subseteq[n]\\ |J|=\ell}}
       \mathop{\circledast}_{j\in J}\mathcal R_j\right).
\]

Consider the gadget subject to an $\mathcal F_{\mathrm{rob}}^\ccode$-avoiding fault.
By construction of $\mathcal F_{\mathrm{rob}}^\ccode$, at most $k-1$ columns ($\ell-1$ rows) fail to be $\mathcal S_i$-avoiding ($\mathcal R_j$-avoiding).
Consider a row $j$ for which the fault is $\mathcal R_j$-avoiding.
By \zcref{lem:classical-friendly-ec-gadget}, its $i$th corrected block in the input is
within $tb/10$ of $w_i^b$ for some bit $w_i$, even on arbitrary input
to the correction. If the fault is also $\mathcal S_i$-avoiding, injection,
copying, and correction give $w_i=v_i$.
Hence the word $w$ in this row
satisfies $d_H(w,s)\le d_H(w,v)+d_H(v,s)\le k-1+\delta n/2\le\delta n$.
Robustness gives $f(w)=u$, so the row ejects $u$.
All but \(\ell-1\) rows have a $\mathcal R_j$-avoiding fault, so at most
$\ell-1\le tn/10$ output bits can therefore be wrong.

\paragraph{Weight enumerator.}
$\mathcal S_i$ ($\mathcal R_j$) includes one injection (ejection), and the weight enumerator is $O(x)$ by
\zcref{lem:classical-injection-gadget,lem:classical-ejection-gadget}.
All other gadgets, including the $n$ friendly corrections
in each row, have weight enumerator $2^{-\Omega(b)}$ below a common constant
threshold by \zcref{sec:ordinary-repetition,lem:classical-friendly-ec-gadget}.
There are polynomially many per row or column, so the sum rule gives
\begin{equation}
 \max\bigl\{\weightenum{\mathcal S_i}{x},\weightenum{\mathcal R_j}{x}\bigr\}
 \le O(x)+\poly(n,b)\,2^{-\Omega(b)} \qquad (i,j\in[n]).
 \label{eq:replicated-region-bounds}
\end{equation}
For $q=\min\{\delta/2,t/10\}/(2e)$, choose the constant in
$b=\Theta(\log n)$ large enough and $\epsilon_*>0$ small enough that
this bound is at most $q$ for $x\in[0,\epsilon_*]$ and all sufficiently
large $n$. Distinct columns use disjoint locations, as do distinct rows.
Applying the sum and product rules of \zcref{claim:ring_of_bad_sets} gives
\begin{equation}
 \weightenum{\mathcal F_{\mathrm{rob}}^\ccode}{x}
 \le \binom nk q^k+\binom n\ell q^\ell
 \le 2^{-k}+2^{-\ell}=2^{-\Omega(n)},
 \label{eq:replicated-tail}
\end{equation}
where $\binom nr\le(en/r)^r$.
\end{proof}

\FloatBarrier

\section{Low-depth static quantum fault tolerance}\label{sec:fully-quantum}
This section combines the repetition-code gadgets of
\zcref{sec:classical-gadgets} to obtain
a static quantum fault tolerance scheme. In~\zcref{sec:threshold-classical}, we first summarize the \emph{dynamic} fault-tolerance scheme of~\cite{nguyen2024quantum} with
auxiliary classical computation and modify it to obtain low quantum depth overhead. Then in~\zcref{sec:remove-classical} we remove measurements and auxiliary classical computation to prove obtain the low-depth \emph{static} fault tolerance scheme in \zcref{thm:main}.

\Needspace{6\baselineskip}
\subsection{Low-depth scheme using auxiliary classical computation}\label{sec:threshold-classical}

We describe how to run a logical circuit using the scheme of
Nguyen and Pattison (NP25)~\cite{nguyen2024quantum}, which assumes noiseless
classical processing. In particular, we will make two changes and simplifications to the original scheme.

First,~\cite[Theorem~3.20]{nguyen2024quantum} uses the almost-good qLTC of~\cite{dinur2024expansion} as the computational code and constructs a fault tolerance scheme with slightly sub-constant threshold. This is because the almost-good qLTC has a sub-constant relative distance and soundness, and~\cite[Theorem~3.3]{nguyen2024quantum} uses a decoding algorithm for adversarial errors rather than stochastic errors\footnote{This is likely not a fundamental limitation, as we know sub-linear distance codes, such as quantum expander codes~\cite{fawzi2020constant}, with single-shot decoder against constant rate stochastic errors. In this work, we take a simpler approach of substituting with good qLTCs.}. Thus, they require an additional layer of fault tolerant concatenation to achieve a constant noise threshold. In contrast, we will use the recent good qLTC of~\cite{bafna2026good,chen2026cubical} as the computational code, which has constant soundness and a linear decoding radius, giving a constant threshold directly. We verify that the good qLTC of~\cite{bafna2026good,chen2026cubical} also admits a parallel decoder below in~\zcref{lem:good-qltc}.

Second, the primary goal of~\cite{nguyen2024quantum} is to achieve constant-space overhead. Thus they use all logical qubits in each code block for computation, which leads to a serialization time overhead.
Here, we instead use one logical qubit per block, so gates on disjoint logical qubits can
act on disjoint blocks in parallel. This removes the serialization overhead of~\cite[Lemmas~3.18 and~3.19]{nguyen2024quantum}.

\begin{figure}[!htbp]
 \centering
\begin{tikzpicture}[
  x=1cm,y=1cm,>=latex,
  every node/.style={font=\small,align=center,text=black},
  frame/.style={draw=black,line width=.55pt},
  module/.style={frame,ellipse,fill=white,inner xsep=3pt,inner ysep=2pt,
                 minimum width=3.48cm,minimum height=.79cm},
  link/.style={draw=black,->,line width=.65pt,shorten >=1pt},
  heading/.style={font=\small\bfseries}]

  \node[frame,minimum width=4.1cm,minimum height=1.10cm]
    (code) at (2.05,5.30) {Good qLTC with\\single-shot decoder};
  \draw[frame] (4.78,3.48) rectangle (13.66,6.28);
  \node[heading] at (9.22,5.99) {State injection};
  \node[module] (tester) at (6.83,5.30) {qLTC tester};
  \node[module] (ab) at (11.61,5.30) {Concatenated\\code FT};
  \node[module,minimum width=3.80cm] (inject) at (9.22,4.05)
    {Flagged state injection};
  \draw[link] (code) -- (tester);
  \draw[link] (tester) -- (inject);
  \draw[link] (ab) -- (inject);

  \foreach \leftedge in {0,4.78,9.56}
    \draw[frame] (\leftedge,-.37) rectangle ++(4.10,3.24);
  \node[heading] at (2.05,2.56) {Transversal gates};
  \node[heading] at (6.83,2.56) {Stabilizer states};
  \node[heading] at (11.61,2.56) {Magic states};
  \node[module] (ec) at (2.05,1.76) {Error correction};
  \node[module] (tg) at (2.05,.41) {Pauli and \(\CNOT\)};
  \node[module] (sd) at (6.83,1.76) {Stabilizer state\\distillation};
  \node[module] (cliff) at (6.83,.41) {Clifford gates via\\teleportation};
  \node[module] (md) at (11.61,1.76) {Magic state\\distillation};
  \node[module] (ccz) at (11.61,.41) {$\mathsf{CCZ}$ gate via\\teleportation};

  \draw[link] (code.south) -- (2.05,2.87);
  \draw[link] (inject.216) -- (6.83,2.87);
  \draw[link] (inject.324) -- (11.61,2.87);
  \draw[link] (ec) -- (tg);
  \draw[link] (sd) -- (cliff);
  \draw[link] (md) -- (ccz);
  \draw[link] (tg.8) -- (sd.189);
  \draw[link] (cliff.8) -- (md.189);
  \draw[link] (tg.east) -- (cliff.west);
  \draw[link] (cliff.east) -- (ccz.west);

  \node[frame,fill=white,minimum width=4.35cm,minimum height=.78cm]
    (universal) at (9.22,-1.48) {Universal computation};
  \draw[link] (cliff.277) -- (universal.155);
  \draw[link] (ccz.263) -- (universal.25);
\end{tikzpicture}
 \caption{Dependencies in the NP25 quantum fault tolerance scheme,
 adapted from~\cite{nguyen2024quantum}. The qLTC test checks proximity to the
 codespace. Accepted states are then fed into distillation factories. Stabilizer states are used for Clifford operations ($\INIT$ of $\ket{0},\ket{+}$, and Clifford gates),
 which in turn enable magic state distillation.}
 \label{fig:np25-resource-flow}
\end{figure}
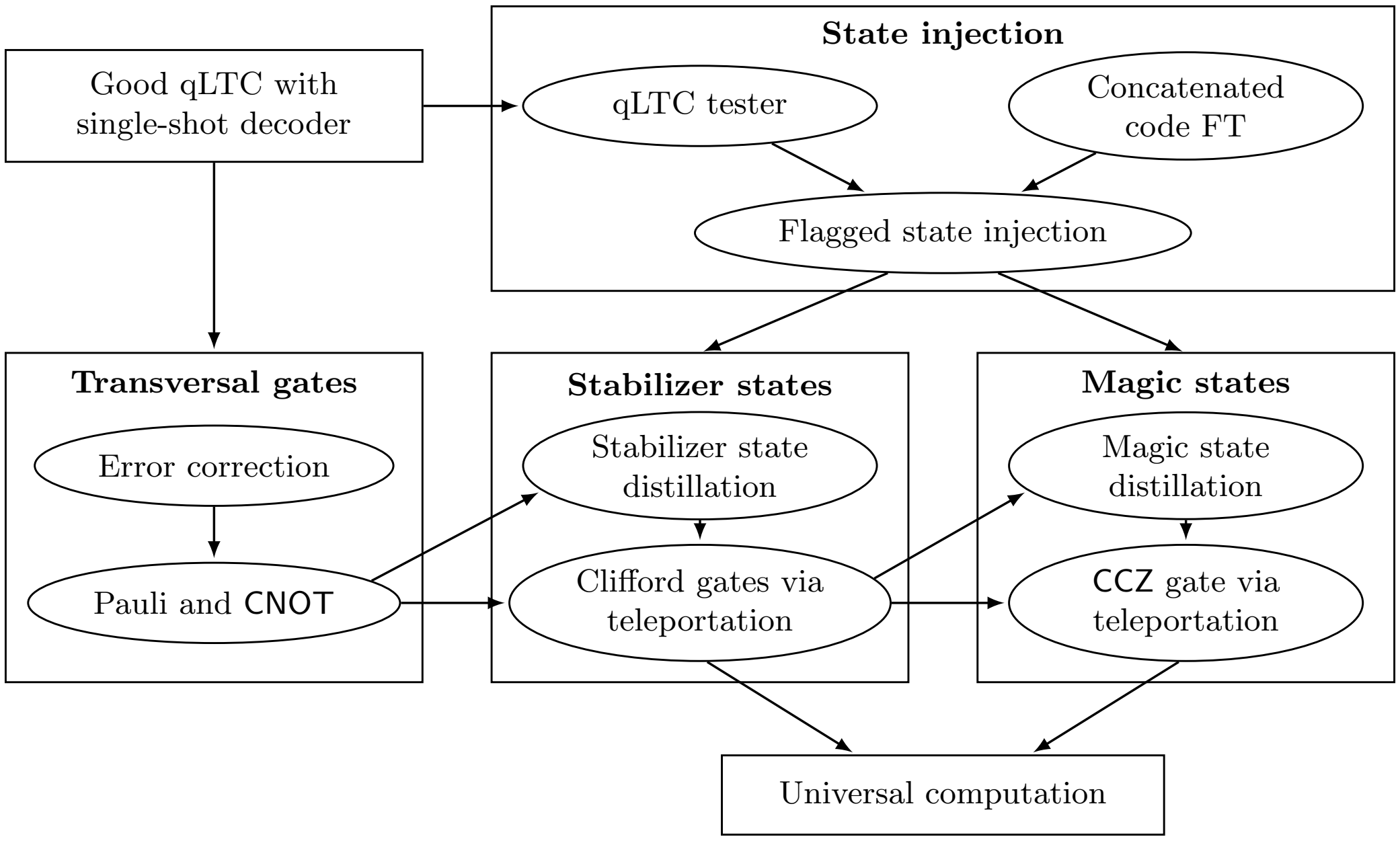

\zcref{fig:np25-resource-flow} shows how the components of the modified scheme depend on one another. In the rest of this section, we will distinguish between fault-tolerant gadgets that use classical computation and those that do not. As defined in~\zcref{sec:prelim}, we will use the term \emph{dynamic} to refer to the former, and \emph{static} to refer to the latter. Below, the superscript $\mathcal Q$ identifies a gadget acting on the computational quantum code. When we give both dynamic and static gadgets for an operation, we add `$\mathrm{dyn}$' to the superscript of dynamic one, such as in $\inject^{\mathcal Q,\mathrm{dyn}}$. We use the same convention for their bad families and thresholds.

\subsubsection{Computational code}

We start by specifying the quantum code~\cite{bafna2026good,chen2026cubical} we will use.
\begin{lemma}[Good qLTC with decoder]\label{lem:good-qltc} There exists an explicit family $[[n,k,d]]$ quantum CSS LTC with $k=\Theta(n)$, $d=\Theta(n)$ that has a set of checks with constant soundness $\delta >0$, where each qubit is involved in $O(1)$ checks and each check acts on $O(1)$ qubits.
For $P\in\{X,Z\}$, let $e_P\in\mathbb F_2^n$ be a $P$-error with $|e_P|_R\le\delta n$.
Given its noiseless syndrome ($H_Ze_X$ for $P=X$ and $H_Xe_Z$ for $P=Z$), the following hold.
    \begin{enumerate}
    \item (\textbf{Log-depth decoder}) An $O(\log n)$-depth algorithm computes a correction $f_P$ such that $|e_P+f_P|_R=0$.
    \item (\textbf{Error suppressor}) An $O(1)$-depth circuit computes a Pauli correction $f_P$ such that $|e_P+f_P|_R\le |e_P|_R/100$.
  \end{enumerate}
The family can be chosen with bounded ratios of consecutive
block lengths: for every sufficiently large $N$, an instance has
$N\le n\le C N$ for a fixed constant $C$.
\end{lemma}
\begin{proof}
The qLTCs of~\cite{bafna2026good,chen2026cubical} are constructed in the sheaf cubical complex framework of~\cite{dinur2024expansion}.
We use the four-dimensional complex of~\cite[Theorem~6.2]{chen2026cubical} with $O(1)$ qubits on each $2$-face. The bound on the ratios of consecutive block lengths follows from~\cite[Eq.~(14)]{chen2026cubical}.

For the almost-good qLTC of~\cite{dinur2024expansion}, Nguyen and Pattison~\cite[Theorem~3.3]{nguyen2024quantum} give small-set flip decoders with relative decoding radius $1/\polylog(n)$.
Here, we adapt their analysis to obtain a constant relative decoding radius for the good qLTC, similarly to how~\cite{bafna2026good,chen2026cubical} adapt the distance and soundness arguments of~\cite{dinur2024expansion}.
By~\cite[Proposition~4.3 and Corollary~5.9]{chen2026cubical}, we can make the spectral parameter $\lambda$ of the parallel-face graphs arbitrarily small while keeping the local coboundary expansion of both the sheaf and its dual at least a fixed $\kappa>0$.

For $Z$-syndrome decoding, we first verify the existence of a local flip as in~\cite[Lemma~6.21]{nguyen2024quantum}.
Fix a sufficiently small constant $\varepsilon>0$ as in~\cite[Lemma~6.25]{nguyen2024quantum}.
If no such flip exists, the argument of~\cite[Eq.~(140)]{nguyen2024quantum} applied to a minimum block-weight representative of the error gives the first inequality in the proof of~\cite[Lemma~3.9]{chen2026cubical} with $\kappa$ replaced by $\varepsilon\kappa/2$.
The rest of that proof uses the mixing estimate of~\cite[Lemma~3.7]{chen2026cubical}, which allows the edge labels to change in a parallel step (which is an extra subtlety arising in the non-Abelian complexe used by~\cite{bafna2026good,chen2026cubical}; whereas~\cite{dinur2024expansion} use an Abelian complex which is the source of the polylog losses in the code parameters). Thus, for sufficiently small $\lambda$, the reduced error is either zero or of linear weight.

If the reduced error weight is below half the distance, it is the minimum weight among errors with the same syndrome.
Thus constant soundness~\cite[Corollary~3.10]{chen2026cubical} bounds it by a constant times the syndrome weight, as required in~\cite[Lemma~6.22]{nguyen2024quantum}.
The rest of the proof of~\cite[Proposition~6.29]{nguyen2024quantum} applies unchanged.

For $X$-syndrome decoding, we invoke Poincar\'e duality~\cite[Theorem~3.17]{li2025poincare} to reduce to the $Z$-syndrome decoding problem on the dual sheaf complex.
As in~\cite[Proposition~6.42]{nguyen2024quantum}, the local pre- and post-processing have constant depth circuits, so the decoding radius and residual error bound change by at most constant factors.
Thus, for sufficiently small $\delta$, $O(\log n)$ rounds suffice for exact correction and $O(1)$ rounds suffice for the suppression factor $1/100$.
\end{proof}

Fix a computational code $\mathcal Q$ from \zcref{lem:good-qltc} with
parameters $[[n_L,k_L,d_L]]$ and soundness $\delta_L$. For each logical qubit in the desired quantum circuit, we will encode it in a code block $\mathcal Q$ in our fault tolerance scheme (the remaining \(k_L-1\) logical qubits are left unspecified, and all logical correctness guarantees concern only the first logical qubit of each block). As the code has linear distance, we simply define the bad set family for this code as follows.

\begin{definition}[Bad sets for $\mathcal Q$]
For $c>0$, let
$\mathcal B_c^{\mathcal Q}=\{S\subseteq[n_L]:|S|=\lfloor cn_L\rfloor+1\}$.
We set $c=\delta_L/100$ throughout this section.
\end{definition}
Throughout this section, we will use the repetition code of length $n_L$ and set the parameter $t=c$, which specifies the bad families $\mathcal{B}^\mathcal{C}_c$, $\mathcal{B}^\mathcal{C}_{c/10}$ for all gadgets in \zcref{sec:classical-gadgets} used in this section. We will refer to $\mathcal{C}_{n_L}$ simply as $\mathcal{C}$.

Next, we will explain the \emph{dynamic} fault-tolerant gadgets in~\cite{nguyen2024quantum} that perform universal logical operations on $\mathcal Q$ in (quantum) depth $\polylog n_L$.

\subsubsection{Error correction and transversal gates}

The most basic gadgets in~\cite[Lemmas~3.6 and~3.7]{nguyen2024quantum}, once a single-shot parallel decoder is established, are error correction and transversal gates. In~\cite{nguyen2024quantum}, a classical circuit runs the error-suppression algorithm in~\zcref{lem:good-qltc}, i.e., their gadget is dynamic. Instead, we will use the fact that this algorithm has constant depth to obtain a static gadget. Together with transversal gates, these serve as building blocks for the other static fault-tolerant gadgets in~\zcref{sec:remove-classical}.

\begin{lemma}[Error correction gadget]
    \label{lemma:ec-gadget}
  There is a constant \(\epsilon_{*,\mathsf{EC}}^{\mathcal Q}\in(0,1)\)
  and a static gadget \(\mathsf{EC}^{\mathcal Q}\) with depth $D_{\mathsf{EC}} = O(1)$, width \(O(n_L)\) such that:
  \begin{itemize}
  \item \(\mathsf{EC}^{\mathcal Q}\) has input code type \((\mathcal{Q}, \mathcal B_c^{\mathcal Q})\) and output code type \((\mathcal{Q}, \mathcal B_{c/10}^{\mathcal Q})\).
  \item There is a family \(\mathcal F_{\mathsf{EC}}^{\mathcal Q}\) such that \(\mathsf{EC}^{\mathcal Q}\) is a \((\mathsf{Id}, \mathcal F_{\mathsf{EC}}^{\mathcal Q})\)-fault-tolerant gadget, and \(\mathcal F_{\mathsf{EC}}^{\mathcal Q}\) satisfies \(\weightenum{\mathcal F_{\mathsf{EC}}^{\mathcal Q}}{x} \le e^{-\Omega(n_L)}\) on \(x \in [0,\epsilon_{*,\mathsf{EC}}^{\mathcal Q}]\).
  \end{itemize}
\end{lemma}

\begin{proof}
\textbf{Construction.}\enspace
We first extract the stabilizer syndrome into ancillas with a Clifford circuit. Then we
apply the error suppressor from \zcref{lem:good-qltc}, which computes (reversibly) a Pauli correction from the syndrome bits and uses its these to control the Pauli correction coordinatewise.

\paragraph{Resources.}
Each stage has constant depth and uses $O(n_L)$ qubits.

\paragraph{Correctness.}
By
\zcref{lem:pauli-fault-reduction}, it suffices to consider a Pauli fault superoperator and Pauli input deviation. Write the input state as $P \mathrm{Enc}_\mathcal{Q}(\rho) Q$, where $\operatorname{supp} P \cup \operatorname{supp} Q $ is $\mathcal B_c^{\mathcal Q}$-avoiding. First suppose there were no circuit faults, then the output would be
\begin{align*}
  P' \mathrm{Enc}_\mathcal{Q}(\rho)  Q' \otimes \rho^\mathrm{aux}_{PQ},
\end{align*}
where $P',Q'$ are Pauli of weight $\leq c n_L/50$ by \zcref{lem:good-qltc}. Now introduce Pauli faults to the circuit. Set $k=\lceil\lambda n_L\rceil$ for $\lambda>0$ to be chosen, and define
$\mathcal F_{\mathsf{EC}}^{\mathcal Q}=\{S\subseteq[A]:|S|=k\}$ so that an $\mathcal F_{\mathsf{EC}}^{\mathcal Q}$-avoiding fault has
at most $\lambda n_L$ locations. By a lightcone argument, the circuit faults can only affect the output on a set of coordinates of size at most $c n_L /20$ when sufficiently small $\lambda$ is chosen. In total, the output deviation is at most $c n_L /10$. The same conclusion extends the case where the input code state is entangled with a reference system by linearity.

\paragraph{Weight enumerator.}
Let $A=O(n_L)$ be the number of locations, for a sufficiently
small constant $\epsilon_{*,\mathsf{EC}}^{\mathcal Q}>0$,
\[
 \weightenum{\mathcal F_{\mathsf{EC}}^{\mathcal Q}}{x}
 =\binom Ak x^k\le(eAx/k)^k\le e^{-\Omega(n_L)}
 \qquad(0\le x\le\epsilon_{*,\mathsf{EC}}^{\mathcal Q}).
\]
\end{proof}

\begin{lemma}[Transversal gate gadget]\label{lemma:transversal-gadget}
  For every $U\in \mathsf{PAULI}\cup \{\CNOT\}$, acting on $a=1$ or
  $a=2$ blocks respectively, there are
  a constant $\epsilon_{*,U}^{\mathcal Q}\in(0,1)$ and a static
  gadget $U^{\mathcal Q}$ of depth $D_{U}=O(1)$,
  width $O(n_L)$, and $O(n_L)$ locations such that:
  \begin{itemize}
  \item Each of the $a$ input and $a$ output blocks has code type
  $(\mathcal Q,\mathcal B_{c/10}^{\mathcal Q})$.
  \item There is a family $\mathcal F_{U}^{\mathcal Q}$ such that
  $U^{\mathcal Q}$ is a $(U,\mathcal F_{U}^{\mathcal Q})$-fault-tolerant
  gadget, and
  $\weightenum{\mathcal F_{U}^{\mathcal Q}}{x}\le e^{-\Omega(n_L)}$
  for $0\le x\le\epsilon_{*,U}^{\mathcal Q}$.
  \end{itemize}

\end{lemma}
\begin{proof}
\textbf{Construction.}\enspace
Perform the transversal Pauli or CNOT gate, and correct each output using \zcref{lemma:ec-gadget}.

\paragraph{Resources.}
The EC stage runs in parallel on at most two blocks. Together with
the single transversal layer, this gives constant depth, $O(n_L)$
width.

\paragraph{Correctness.}
Set $k= c n_L /2$.
Let $L=O(n_L)$ be the locations of the transversal layer and let
$\mathcal F_{\mathsf{EC},j}^{\mathcal Q}$ be the bad family of
\zcref{lemma:ec-gadget} on the locations of the $j$th of the $a$ EC gadgets.
On the locations of $U^{\mathcal Q}$ define
\[
 \mathcal F_U^{\mathcal Q}
 =\left(\mathop{\boxplus}_{j=1}^{a}\mathcal F_{\mathsf{EC},j}^{\mathcal Q}\right)
   \boxplus\{S\subseteq L:|S|=k\}.
\]
On an $\mathcal F_U^{\mathcal Q}$-avoiding fault support, each EC gadget
has $\mathcal F_{\mathsf{EC},j}^{\mathcal Q}$-avoiding fault support and
at most $k-1$ transversal locations are faulty.
By \zcref{lem:pauli-fault-reduction}, it suffices to consider Pauli faults
and Pauli input deviations.
The input deviation is at most $cn_L/10$ per block. Transversality confines
each output error to the union of the input coordinate sets and the
faulty gate coordinates. Their union has size at most
$a cn_L/10+k <cn_L$ per output block, so
\zcref{lemma:ec-gadget} applies to the final EC gadget.

\paragraph{Weight enumerator.}
The sum rule of \zcref{claim:ring_of_bad_sets} gives
\[
 \weightenum{\mathcal F_U^{\mathcal Q}}{x}
 \le a\,\weightenum{\mathcal F_{\mathsf{EC}}^{\mathcal Q}}{x}
       +\binom{|L|}{k}x^k .
\]
The first term is exponentially small by \zcref{lemma:ec-gadget}.
Since $|L|=O(n_L)$ and $k=\Theta(n_L)$, the second is at most
$e^{-\Omega(n_L)}$ for sufficiently small constant
$\epsilon_{*,U}^{\mathcal Q}>0$ and $0\le x\le\epsilon_{*,U}^{\mathcal Q}$.
\end{proof}

\subsubsection{Dynamic resource state injection and testing} Next, we describe the state injection and qLTC testing gadget~\zcref{lemma:noisy-resource-injection}. This gadget is used to prepare a desired logical resource state in the computational code $\mathcal Q$ with a small constant \emph{logical} infidelity, conditional on being accepted. Nguyen and Pattison~\cite[proofs of Lemmas~3.4 and~3.5]{nguyen2024quantum} prepare many such states in parallel, and then run a distillation algorithm to suppress the logical error rate to be sufficiently small (inverse polynomial in the quantum circuit size), which in turn enables universal logical gates via teleportation. In fact, even the initializations of logical $\ket{0}$ or $\ket{+}$ are also done in this two-step procedure. Combining with new distillation schemes with low spacetime overhead they constructed, this was the key for~\cite{nguyen2024quantum} to achieve their main result of low-spacetime fault tolerance overhead. Here, we observe that this procedure will also allow us to break the $\polylog n_L$ depth barrier encountered in~\cite{aharonov2008fault}.

We first describe the state injection and qLTC testing step. The distillation and gate teleportation step will be described later in~\zcref{lemma:np25-factory-gates}. We will work with the following set of resource states.
\begin{align}
  \mathsf{RESOURCE} = \{\ket{0},\ket{+}, \ket{+i}, \CZ\ket{++}, \CCZ\ket{+++}\}.
\end{align}

\begin{lemma}[Dynamic flagged state injection~{\cite[Lemma~4.5]{nguyen2024quantum}}]
\label{lemma:noisy-resource-injection}
Consider a known state $\ket{\psi}$ from the set $\mathsf{RESOURCE}$. Let $b \in \{1,2,3\}$ be the number of qubits in $\ket{\psi}$ and let $\ket{\overline{\psi}}$
denote its encoding into $b$ $\mathcal{Q}$ blocks. There exists a constant \(\epsilon_{*,\inject}^{\mathcal Q,\mathrm{dyn}}>0\) such that the following holds. For every
$\epsilon_{\mathrm{logical}}\in(0,1)$, there exists a dynamic gadget $\inject^{\mathcal Q,\mathrm{dyn}}$ of depth
$\polylog (n_L/\epsilon_{\mathrm{logical}})$, width $\poly(n_L)\polylog (n_L/\epsilon_{\mathrm{logical}})$ with the following properties:

\begin{itemize}
\item It takes no input and returns \(\mathsf{FAIL}\) or $b$ code blocks of type $(\mathcal Q,\mathcal B_{c/10}^{\mathcal Q})$.
\item \emph{(Logical error rate)} There is a bad family $\mathcal G_{\inject}^{\mathcal Q,\mathrm{dyn}}$ such that, on every $\mathcal G_{\inject}^{\mathcal Q,\mathrm{dyn}}$-avoiding fault
support, the gadget accepts and the output blocks have type
$(\mathcal Q,\mathcal B_{c/10}^{\mathcal Q})$ encoding $\ket{\psi}$. Its weight enumerator satisfies
\[
 \weightenum{\mathcal G_{\inject}^{\mathcal Q,\mathrm{dyn}}}{x}
 \le\epsilon_{\mathrm{logical}},
 \qquad
  (0\le x\le\epsilon_{*,\inject}^{\mathcal Q,\mathrm{dyn}}).
\]
\item \emph{(Tester)} There is a bad family $\mathcal M_{\inject}^{\mathcal Q,\mathrm{dyn}}$ such that, on every $\mathcal M_{\inject}^{\mathcal Q,\mathrm{dyn}}$-avoiding fault support, every
accepted output has type $(\mathcal Q,\mathcal B_{c/10}^{\mathcal Q})$, but may encode a wrong logical state. Its weight enumerator satisfies
\[
 \weightenum{\mathcal M_{\inject}^{\mathcal Q,\mathrm{dyn}}}{x}\le e^{-\Omega(n_L)},  \qquad
  (0\le x\le\epsilon_{*,\inject}^{\mathcal Q,\mathrm{dyn}}).
\]
\end{itemize}
\end{lemma}
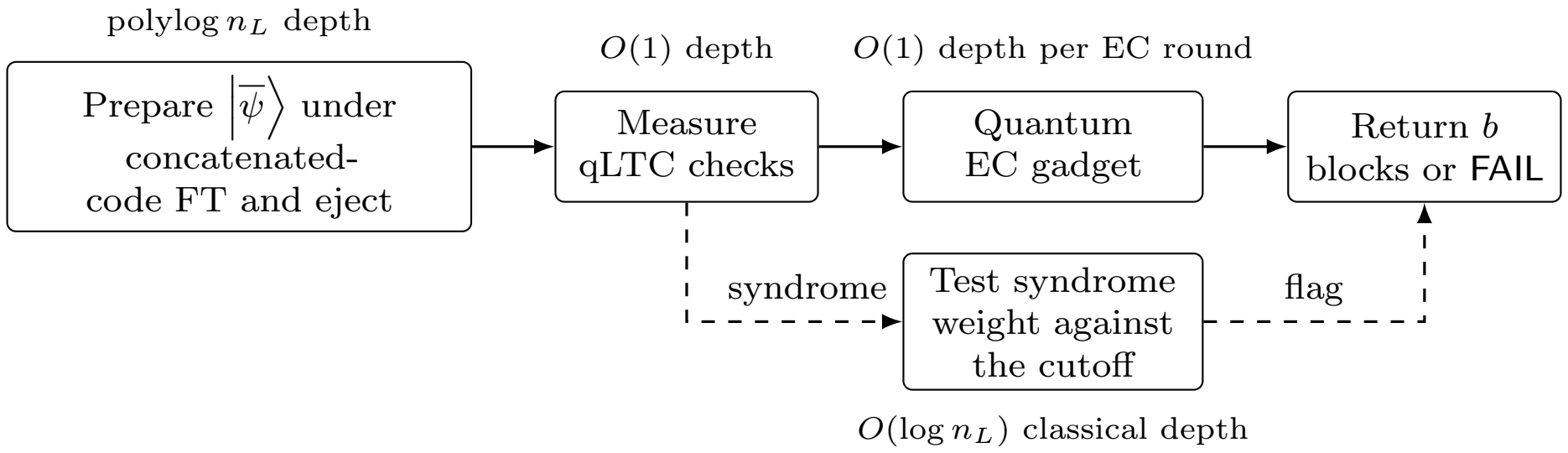
\begin{figure}[H]
 \centering
 \begin{tikzpicture}[x=1cm,y=1cm,>=latex,
   every node/.style={font=\footnotesize,align=center,text=black},
   stage/.style={draw=black,rounded corners=2pt,minimum height=.87cm,inner sep=3pt},
   wire/.style={->,draw=black,semithick},
   record/.style={wire,dashed}]
  \node[stage,text width=3.45cm] (prep) at (2,0)
    {Prepare $\ket{\overline{\psi}}$ under\\concatenated-code FT and eject};
  \node[stage,text width=1.86cm] (checks) at (5.53,0)
    {Measure qLTC checks};
  \node[stage,text width=2.15cm] (ec) at (8.42,0)
    {Quantum EC gadget};
  \node[stage,text width=1.94cm] (out) at (11.35,0)
    {Return $b$ blocks or $\mathsf{FAIL}$};
  \node[stage,text width=2.15cm] (test) at (8.42,-1.38)
    {Test syndrome\\weight against\\the cutoff};
  \node[above=2pt,font=\scriptsize] at (prep.north) {$\polylog n_L$ depth};
  \node[above=2pt,font=\scriptsize] at (checks.north) {$O(1)$ depth};
  \node[above=2pt,font=\scriptsize] at (ec.north) {$O(1)$ depth per EC round};
  \node[below=2pt,font=\scriptsize] at (test.south) {$O(\log n_L)$ classical depth};
  \draw[wire] (prep) -- (checks);
  \draw[wire] (checks) -- (ec);
  \draw[wire] (ec) -- (out);
  \draw[record] (checks.south) |- node[pos=.78,above] {syndrome} (test.west);
  \draw[record] (test.east) -| node[pos=.25,above] {flag} (out.south);
 \end{tikzpicture}
 \caption{Dynamic resource state injection in
 \zcref{lemma:noisy-resource-injection}. The candidate qLTC code state is first prepared using concatenated-code fault tolerance~\cite{aharonov2008fault}. Then we measure qLTC checks on it. While EC runs to preserve the quantum
 blocks, the classical test computes a threshold function on the measured syndrome weight (dashed path).
 The gadget returns the blocks if the syndrome weight is below certain cutoff.}
 \label{fig:adaptive-resource-injection}
\end{figure}

\begin{proof}
This was proved in~\cite[Lemma~4.5]{nguyen2024quantum}. Here we specialize~\cite[Lemma~4.5]{nguyen2024quantum} to one used logical qubit per block. Thus, we only give a brief summary of the construction and correctness argument, and refer the reader to~\cite{nguyen2024quantum} for details.

\textbf{Construction.}\enspace
The starting point is the ideal (non-fault-tolerant) circuit that prepares the state
$\ket{\psi}$ and encodes each of its $b$ qubits in each $\mathcal Q$ block $\ket{\overline{\psi}}$. This can be done in depth $\polylog n_L$ and width $\poly n_L$ as shown in~\cite[Lemma~4.2]{nguyen2024quantum}. Note that~\cite{nguyen2024quantum} uses measurements and classical Gaussian elimination in this ideal circuit, but we can simply defer measurements to obtain an static ideal quantum encoder circuit~\footnote{In fact, we can also avoid their use of Gaussian elimination. They measure all stabilizers and solve
\(
H_X e_Z=\sigma_Z, H_Z e_X=\sigma_X.
\)
They then adjust the corrections by logical Paulis so that applying them leaves the intended logical state unchanged. However, we don't actually need Gaussian elimination at runtime. Since the check matrices are fixed, we can precompute a linear map from syndromes to the desired corrections.}. We run a protected version of this circuit using $O(\log\log (n_L/\epsilon_{\rm logical}))$ levels of concatenated-code fault
tolerance~\cite{aharonov2008fault}. At this point each of the $bn_L$ qubits of $\ket{\overline{\psi}}$ is itself encoded in a concatenated-code block.
Ejecting each such block to one physical qubit, we obtain candidate code state that are supposed to be $(\mathcal Q,\mathcal B_c^{\mathcal Q})$-deviation from the encoding $\ket{\overline{\psi}}$.

Now measure the qLTC checks on the candidate state and count the
violated checks in the measured syndrome (\zcref{fig:adaptive-resource-injection}).
While the classical circuit computes this count, run $\mathsf{EC}^\mathcal{Q}$ on the candidate state.
Output the $\mathsf{FAIL}$ if the fractional count exceeds a constant cutoff of~\cite[Lemma~4.4]{nguyen2024quantum}, and otherwise
output the code state after a final complete EC round. By qLTC soundness,
a sufficiently low cutoff puts each accepted block within the decoding radius (unless the syndrome extraction circuit has too many faults).

\paragraph{Resources.}
The concatenated preparation and parallel
ejections use $\polylog (n_L/\epsilon_{\rm logical})$ depth and $\poly(n_L)\polylog (n_L/\epsilon_{\rm logical})$ width
by~\cite[Lemma~4.5]{nguyen2024quantum}. Syndrome extraction, flag
computation, and quantum EC gadget also fit these bounds.

\paragraph{Correctness (sketch).}
Let $L_{\rm SE}$ be the locations of qLTC syndrome extraction circuit and $\mathcal F_{\mathsf{EC},j}^{\mathcal Q}$
the bad family of the $j$th quantum EC gadget.
Let $\mathcal P_{\rm AB}$ be the preparation's failure family of the concatenated-code fault tolerance~\cite{aharonov2008fault} and $\mathcal E_i$ the
bad family of the $i$th concatenated-code ejection. For a sufficiently small constant
$a>0$, define on the gadget locations
\begin{equation}
 \begin{aligned}
 \mathcal M_{\inject}^{\mathcal Q,\mathrm{dyn}}
 &=\{S\subseteq L_{\rm SE}:|S|=\lceil an_L\rceil\}
   \boxplus\mathop{\boxplus}_{j}\mathcal F_{\mathsf{EC},j}^{\mathcal Q},\\
 \mathcal G_{\inject}^{\mathcal Q,\mathrm{dyn}}
 &=\mathcal M_{\inject}^{\mathcal Q,\mathrm{dyn}}\boxplus\mathcal P_{\rm AB}\boxplus
 \left(\mathop{\boxplus}_{\substack{I\subseteq[bn_L]\\ |I|=\lceil an_L\rceil}}
       \mathop{\circledast}_{i\in I}\mathcal E_i\right).
 \end{aligned}
 \label{eq:injection-ejection-families}
\end{equation}

On a $\mathcal G_{\inject}^{\mathcal Q,\mathrm{dyn}}$-avoiding
support, the concatenated-code prepation and ejection are correct, giving a state close to $\ket{\overline{\psi}}$, thus the measured syndrome weight is below the cutoff threshold even when including measurement errors, so the gadget
accepts.

On an $\mathcal M_{\inject}^{\mathcal Q,\mathrm{dyn}}$-avoiding support, the syndrome extraction circuit doesn't have too many faults. So if the syndrome threshold test passes, the qLTC soundness guarantees the states is close to the code space~\cite[Lemma~4.4]{nguyen2024quantum}.

\paragraph{Weight enumerator (sketch).}
The syndrome extraction's bad sets have size $\Theta(n_L)$. Adding their weight enumerator bound and the EC weight enumerator bounds of
\zcref{lemma:ec-gadget} gives $\weightenum{\mathcal M_{\inject}^{\mathcal Q,\mathrm{dyn}}}{x}
\le e^{-\Omega(n_L)}$. The disjoint ejections each have failure enumerator
$O(x)$ by~\cite[Lemma~4.3]{nguyen2024quantum}, so the ejection term in \zcref{eq:injection-ejection-families}
also has enumerator $e^{-\Omega(n_L)}$ below a constant threshold.
By~\cite[Claim~4.1]{nguyen2024quantum}, we can choose the concatenation level so that $\weightenum{\mathcal P_{\rm AB}}{x}
\le\epsilon_{\mathrm{logical}}/2$. The sum rule then gives
$\weightenum{\mathcal G_{\inject}^{\mathcal Q,\mathrm{dyn}}}{x}
\le\epsilon_{\mathrm{logical}}/2+e^{-\Omega(n_L)}
\le\epsilon_{\mathrm{logical}}$ for all sufficiently large $n_L$.
\end{proof}
\FloatBarrier

\subsubsection{Dynamic state distillation factories and universal gate set}

We now carry out the second
step of resource preparation. After injecting many candidates in parallel, we distill the accepted ones to suppress the logical error rate.
\cite{nguyen2024quantum} first distill stabilizer states using transversal CNOTs, logical
$X/Z$ measurements, and Pauli corrections. This supplies logical
$\ket{0}$ and $\ket{+}$ for initialization and stabilizer resources
for Clifford gates. These Clifford gates in turn suffice to distill
$\CCZ\ket{+}^{\otimes3}$. Each distillation factory produces a batch of resources~\cite[Lemma~4.7 and Theorem~4.8]{nguyen2024quantum}.

\begin{lemma}[Dynamic state distillation and teleported gates~\cite{nguyen2024quantum}]
\label{lemma:np25-factory-gates}
Use the dynamic flagged injection gadget of \zcref{lemma:noisy-resource-injection} with a sufficiently
small constant $\epsilon_{\mathrm{logical}}$ and let $D_{\inject}^{\mathrm{dyn}}$ and
$W_{\inject}^{\mathrm{dyn}}$ be its depth and width. Then we can construct two dynamic gadgets $\mathsf{FACTORY}^{\mathcal Q,\mathrm{dyn}}$ and $U^{\mathcal Q,\mathrm{dyn}}$ as follows:

\begin{enumerate}
\item \emph{(Distillation gadget)} For a chosen $b$-qubit resource state $\ket{\psi}$, where $b=O(1)$, from the set $\mathsf{RESOURCE}$ there exists  a dynamic gadget $\mathsf{FACTORY}^{\mathcal Q,\mathrm{dyn}}$ such that:
\begin{itemize}
  \item It takes no input and returns $Mb$ code blocks of type $(\mathcal Q,\mathcal B_{c/10}^{\mathcal Q})$, where $M=\exp(O(\log n_L\log\log n_L))$. In other words, it prepares a batch of size $M$.
  \item It has depth and width
\begin{align}
 D_{\mathsf{FACTORY}}^{\mathrm{dyn}}&\le D_{\inject}^{\mathrm{dyn}}+\polylog n_L ,\notag\\
 W_{\mathsf{FACTORY}}^{\mathrm{dyn}}&\le M W_{\inject}^{\mathrm{dyn}}\poly(n_L).
 \label{eq:np25-factory-resources}
\end{align}
  \item It is a $(\mathsf{INIT}_{\ket{\psi}^{\otimes M}} , \mathcal F_{\mathsf{FACTORY}}^{\mathcal Q,\mathrm{dyn}})$-fault-tolerant gadget. That is, it prepares a batch of size $M$ of the desired logical state, up to $\mathcal B_{c/10}^{\mathcal Q}$-avoiding deviations per block.
The bad family satisfies, for all $0\le x\le\epsilon_*$, for some constant $\epsilon_*>0$,
\begin{align}
 &\weightenum{\mathcal F_{\mathsf{FACTORY}}^{\mathcal Q,\mathrm{dyn}}}{x} \notag{}\\
 &\qquad \le M\poly(n_L)\left(\weightenum{\mathcal M_{\inject}^{\mathcal Q,\mathrm{dyn}}}{x}
      +(D_{\inject}^{\mathrm{dyn}}+\polylog n_L)e^{-\Omega(n_L)}\right).
 \label{eq:np25-factory-enumerator}
\end{align}
\end{itemize}

\item \emph{(Gate teleportation gadget)} For each $a$-qubit gate $U$ in the Clifford+$\CCZ$ gate set, there is a dynamic gadget $U^{\mathcal Q,\mathrm{dyn}}$ such that
\begin{itemize}
  \item It has depth $O(\log n_L)$ and width $O(n_L)$
  \item It takes required logical resource blocks (obtained from the distillation gadget) and $a$ data input  blocks. It has $a$ data output blocks. All blocks have code type $(\mathcal Q,\mathcal B_{c/10}^{\mathcal Q})$.
  \item It is a
$(U,\mathcal F_U^{\mathcal Q,\mathrm{dyn}})$-fault-tolerant gadget on the data blocks. And its bad set family
$\mathcal F_U^{\mathcal Q,\mathrm{dyn}}$ satisfies
$\weightenum{\mathcal F_U^{\mathcal Q,\mathrm{dyn}}}{x}\le e^{-\Omega(n_L)}$
for $0\le x\le\epsilon_*$.
\end{itemize}
\end{enumerate}
\end{lemma}

\begin{figure}[H]
 \centering
 \begin{tikzpicture}[x=1cm,y=1cm,>=latex,
   every node/.style={font=\footnotesize,align=center,text=black},
   box/.style={draw=black,rounded corners=2pt,inner sep=3pt},
   wire/.style={draw=black,->,semithick}]
  \node at (2.1,1.95) {$M'$ original candidates};
  \node at (5.9,1.95) {$M'$ spares};
  \node[box] (keep) at (.85,1.37) {Candidate $1$\\accept};
  \node at (2.1,1.37) {$\cdots$};
  \node[box] (reject) at (3.35,1.37) {Candidate $i$\\reject};
  \node[box] (spare) at (5.9,1.37) {Spare $j$\\accept};
  \draw[rounded corners=2pt] (0,-.35) rectangle (4.2,.35);
  \node (first) at (.85,0) {Input $1$};
  \node at (2.1,0) {$\cdots$};
  \node (last) at (3.35,0) {Input $i$};
  \draw[wire] (keep.south) -- (.85,.35);
  \draw[wire] (spare.south) -- (5.9,.76) -| (3.35,.35);
  \node[below=2pt,font=\scriptsize] at (2.1,-.35)
    {Selection and bitonic routing\\$\polylog n_L$ depth};

  \node[box] (distill) at (6.4,0) {Logical  \\distillation~\cite{nguyen2024quantum}};
  \node[below=2pt,font=\scriptsize] at (distill.south) {$\polylog n_L$ depth};
  \node[box] (choi) at (9.9,0) {Distilled Choi state\\for a Clifford $U$};
  \draw[wire] (4.2,0) -- (distill);
  \draw[wire] (distill) -- (choi);

  \node (data) at (4.9,-1.7) {Encoded input $\ket{\xi}$};
  \node[box] (bell) at (7.95,-1.7) {Transversal\\measurement};
  \node[box] (pauli) at (11.85,-1.7) {Pauli\\correction};
  \node[anchor=west] (output) at (13.00,-1.7) {$U\ket{\xi}$};
  \draw[wire] (data) -- (bell);
  \draw[wire] (choi.south west) -- (bell.north);
  \draw[wire] (choi.south east) -- (pauli.north);
  \draw[wire,dashed] (bell) -- node[above] {decoded\\outcome} (pauli);
  \draw[wire] (pauli) -- (output);
  \draw[thin] (3.5,-2.18) -- (3.5,-2.29) -- (13.8,-2.29) -- (13.8,-2.18);
  \node[below=2pt,font=\scriptsize] at (8.65,-2.29)
    {Gate teleportation takes $O(\log n_L)$ depth once the resource is ready};
 \end{tikzpicture}
 \caption{Distillation and gate teleportation gadgets from~\zcref{lemma:np25-factory-gates}. The distillation algorithm requires $M'$ input noisy copies, which are prepared by $2M'$ parallel run of flagged injection.
 To implement a gate, the distilled Choi state enters the standard measurement teleportation procedure. For a $\CCZ$
 resource, the required Clifford correction
 can itself be applied by teleportation.}
 \label{fig:adaptive-factory-teleportation}
\end{figure}
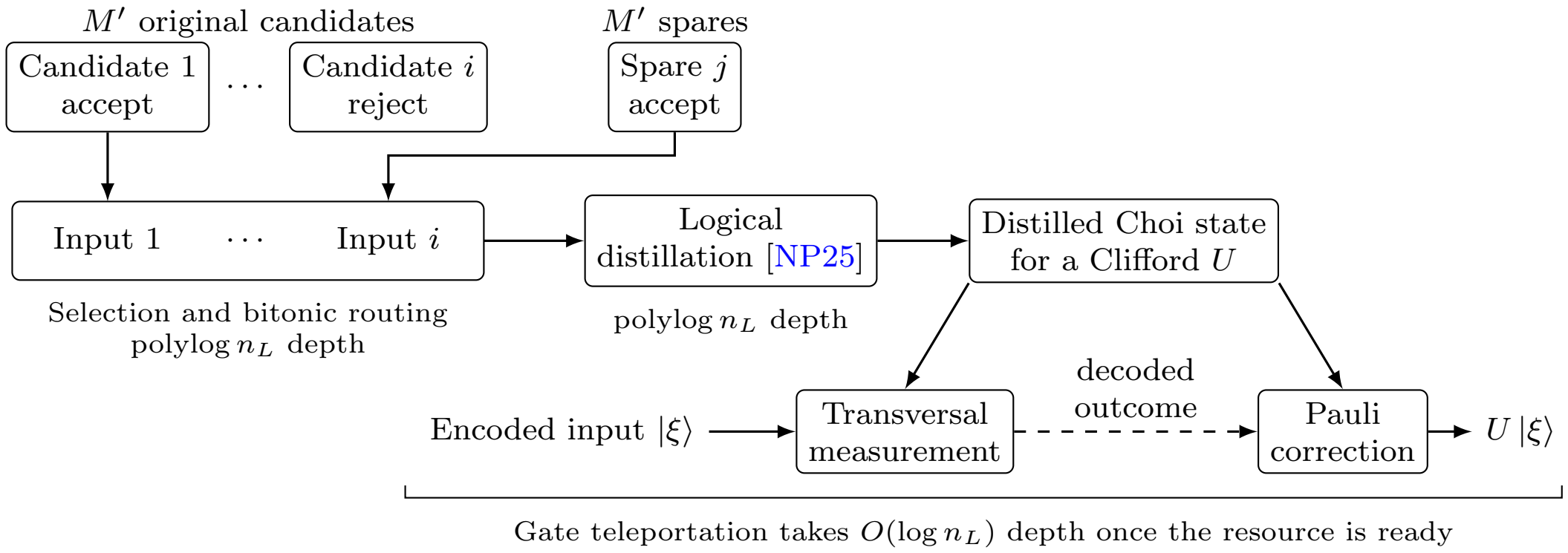

\begin{proof}
  Again, this was proved in~\cite[Lemmas~3.4 and~3.5, Theorem~3.20]{nguyen2024quantum}. Thus, we only briefly overview the construction and correctness argument, and refer the reader to~\cite{nguyen2024quantum} for details.

\noindent \paragraph{Construction.} \par\noindent\textit{Distillation.}\enspace
Let $M'$ be the number of noisy copies required by the NP25 distillation
procedure for the chosen resource $\ket{\psi}$. Run $2M'$ flagged injections of
\zcref{lemma:noisy-resource-injection} in parallel. If at least $M'$
candidates pass, we have enough inputs for distillation. Route the accepted states to the first $M'$ locations (\zcref{fig:adaptive-factory-teleportation}). In particular, we keep each accepted candidate among the first $M'$ in place and replace each rejected one by a distinct accepted spare from the last $M'$. Then we apply the distillation procedure~\cite{nguyen2024quantum} to these $M'$ accepted copies
to obtain $M$ outputs.

For a stabilizer state, the distillation algorithm~\cite[Lemmas~3.4 and 4.7]{nguyen2024quantum} uses only transversal CNOTs,
destructive logical $X$- and $Z$-basis measurements, and adaptive Pauli corrections
determined by the logical measurement outcomes.
For the $\ket{\CCZ}$ state, the CCZ distillation algorithm~\cite[Lemma~3.5 and Theorem~4.8]{nguyen2024quantum} also uses logical $\ket{0}$ and $\ket{+}$
ancillas and adaptively controlled logical $\CZ$ gates, which are in turn supplied by the stabilizer factory and Clifford gate teleportation.

\par\noindent\textit{Gate teleportation.}\enspace
One Clifford gate $U$ consumes one copy of its resource state in teleportation. Logical Bell measurement are performed using transversal logical
CNOTs and destructive $X$- and $Z$-basis measurements
(\zcref{fig:adaptive-factory-teleportation}). The logical measurement outcome then
specifies whether to apply to adaptive Pauli corrections~\cite[Definition~2.6 and Figure~1]{nguyen2024quantum}.

$\CCZ$ gate teleportation consumes one distilled $\CCZ\ket{+++}$. It also uses (adaptive) logical CZ gates, logical Pauli gates, and destructive $Z$ basis measurement~\cite[Figure~2]{nguyen2024quantum}.

In all constructions, we apply a final round of $\mathsf{EC}^{\mathcal Q}$ to the output blocks to ensure that they are of type $(\mathcal Q,\mathcal B_{c/10}^{\mathcal Q})$.

\paragraph{Resources.}
\par\noindent\textit{Distillation.}\enspace
For target distilled error $e^{-\Omega(n_L)}$, the batch sizes of \cite[Lemmas~3.4 and~3.5]{nguyen2024quantum} are $M=\exp(O(\log n_L\log\log n_L))$. Stabilizer distillation uses $M'= \Theta(M)$ input states~\cite[Lemma~4.7]{nguyen2024quantum}, while CCZ distillation uses $M'= M \cdot n_L^{o(1)}$ input states~\cite[Theorem~4.8]{nguyen2024quantum}.
All $2M'$ flagged injections are run in parallel, incurring depth $D_{\inject}^{\mathrm{dyn}}$. The routing of accepted states can be done by a bitonic sorting network in depth
$O(\log^2 M')=\polylog n_L$~\cite{knuth1997art}.
The distillation algorithm has depth $\polylog n_L$ for either resource
by~\cite[Lemmas~3.4 and~3.5]{nguyen2024quantum}. Together these costs give
\zcref{eq:np25-factory-resources}.

\par\noindent\textit{Teleportation.}\enspace
For gate teleportation, provided with the requiredresource states, we use additionally $O(1)$ depth of (adaptive) transversal gates and
$O(1)$ destructive logical readout. Each destructive readout is followed by classically correcting the bit string and decoding the logical parity outcome, using~\zcref{lem:good-qltc} in
$O(\log n_L)$ depth~\cite[Lemma~3.7]{nguyen2024quantum}. Overall, the gate teleportation has width
$O(n_L)$ and depth $O(\log n_L)$.

\paragraph{Correctness (sketch).}
Write $\mathcal G_i,\mathcal M_i$ for the two bad families of injection
$i$ in \zcref{lemma:noisy-resource-injection}. For each batch, let
$\mathcal A$ be the distillation bad family on its $M'$ input indices
in the sense of~\cite[Definition~4.6]{nguyen2024quantum}.
Define the bad family to be
\begin{align}
  \mathcal F_{\mathsf{FACTORY}}^{\mathcal Q,\mathrm{dyn}} =  \underbrace{\left( \mathop{\boxplus}_{\substack{I\subseteq[2M']\\ |I|=M'+1}}
     \mathop{\circledast}_{i\in I}\mathcal G_i \right)}_{\text{too few acceptances}} \boxplus \underbrace{\left(\mathop{\boxplus}_{I\in\mathcal A}\mathop{\circledast}_{i\in I}\mathcal G_i  \right)}_{\text{distillation fails}}  \boxplus \underbrace{\left( \mathop{\boxplus}_{i \in [2M']} \mathcal{M}_i \right)}_{\text{wrong injection flags}} \boxplus \ \mathcal{F}_{\text{operations}},
\end{align}
where $\mathcal F_\text{operations}$ is the $\boxplus$-sum
of the bad families of the encoded operations, including (adaptive) transversal gates and $\mathsf{EC}^\mathcal{Q}$ in routing and gate teleportation circuits.

On an $\mathcal F_{\mathsf{FACTORY}}^{\mathcal Q,\mathrm{dyn}}$-avoiding support, at least $M'$ candidates pass and every accepted block has type
$(\mathcal Q,\mathcal B_{c/10}^{\mathcal Q})$ by \zcref{lemma:noisy-resource-injection} (guaranteed by the first and third terms above). On a $\mathcal G_i$-avoiding support, original candidate $i\le M'$
passes, correctly preparing $\ket{\overline{\psi}}$. In routing, transversal SWAPs
move an accepted block intact up to small faults, so $\mathsf{EC}^{\mathcal Q}$ between routing layers maintain the
blocks at type $(\mathcal Q,\mathcal B_{c/10}^{\mathcal Q})$ by \zcref{lemma:ec-gadget}.
Since each $i\in[M']$ with a $\mathcal G_i$-avoiding fault support retains its correctly prepared original candidate, the second term in $\mathcal F_{\mathsf{FACTORY}}^{\mathcal Q,\mathrm{dyn}}$ guarantees that the set of incorrect distillation inputs is $\mathcal A$-avoiding.
 After distillation, the $M$ outputs are of type
$(\mathcal Q,\mathcal B_{c/10}^{\mathcal Q})$ and deviated from the ideal state
$\ket{\overline{\psi}}^{\otimes M}$.

For the gate teleportation gadget with provided resource states, let the bad family $\mathcal F_U^{\mathcal Q,\mathrm{dyn}}$ be the $\boxplus$-sum of the bad families
of the transversal gates, readouts, and EC rounds in gate teleportation. Correctness is obvious.

\paragraph{Weight enumerator (sketch).}
The $2M'$ injections are disjoint and each satisfies
$\weightenum{\mathcal G_i}{x}\le\epsilon_{\mathrm{logical}}$ by
\zcref{lemma:noisy-resource-injection}. Thus the weight enumerator for too few acceptances
is at most $\binom{2M'}{M'+1}\epsilon_{\mathrm{logical}}^{M'+1}
\le e^{-\Omega(M')}\le e^{-\Omega(n_L)}$ for sufficiently small constant
$\epsilon_{\mathrm{logical}}$. By \zcref{lem:witness-substitution} (concatenation of weight enumerators), the
enumerator for a bad set of distillation inputs is at most
$\weightenum{\mathcal A}{\epsilon_{\mathrm{logical}}}$. For sufficient small $\epsilon_{\mathrm{logical}}$ (below the distillation algorithm's threshold) and the chosen batch size $M$, this weight enumerator is at most $e^{-\Omega(n_L)}$ by~\cite[Lemma~4.7, Eqs.~(61)--(62)]{nguyen2024quantum}
for stabilizer states and by~\cite[Theorem~4.8, Eq.~(67)]{nguyen2024quantum}
for $\CCZ$ states.

Each destructive readout has $O(n_L)$ measurement locations and, after
initial EC, requires $\Omega(n_L)$ faulty coordinates to give a wrong
logical outcome by \zcref{lem:good-qltc}. A simple application of Chernoff's inequality bounds its bad fault family by $e^{-\Omega(n_L)}$ when the error rate is sufficiently small. Transversal gates and $\mathsf{EC}^\mathcal{Q}$ similarly gives
$\weightenum{\mathcal F_U^{\mathcal Q,\mathrm{dyn}}}{x}\le e^{-\Omega(n_L)}$ by \zcref{lemma:transversal-gadget,lemma:ec-gadget}. The factory uses at most $M\poly(n_L)$
candidates and that many blocks per layer. Adding the batch bounds, the
tester bounds $\weightenum{\mathcal M_i}{x}$, and the encoded-operation
bounds over its $D_{\inject}^{\mathrm{dyn}}+\polylog n_L$ layers gives \zcref{eq:np25-factory-enumerator}.
\end{proof}

\Needspace{8\baselineskip}
\subsection{Removing auxiliary classical computation}
\label{sec:remove-classical}
Now, we construct static implementations of the dynamic gadgets in the previous section.
In particular, we use~\zcref{lem:classical-unpromised-computation} to remove the classical computation in the dynamic flagged state injection gadget~\zcref{lemma:noisy-resource-injection}. This gives a static gadget at the cost increased depth $O(n_L)$. On the other hand, we can use a lower-depth classical gadget~\zcref{prop:replicated-classical} for~\zcref{lemma:np25-factory-gates}. This gives a static gadget at the same depth scaling $\polylog n_L$. We explain this distinction below before describing the static gadget constructions.

In the qLTC tester within flagged injection~\zcref{lemma:noisy-resource-injection}, we need to make a decision on whether to accept the quantum state. We will do this by injecting each qLTC syndrome bit into a classical repetition code block and computing the threshold function classically fault-tolerantly. The accept/reject decision is output in a repetition-coded form, and each bit will control a physical qubit in the quantum codeblock. Thus, we need to obtain a globally well-defined decision bitstring to control the quantum code blocks. To achieve this for the threshold function, we need all the input repetition code blocks to be well-defined. Thus we need to use the linear-depth gadget $\mathsf{FINJECT}^\mathcal{C}$. \zcref{lem:classical-unpromised-computation} gives us the overall gadget for computing the threshold function from the bare syndrome bits.

On the other hand, the gadgets~\zcref{lemma:np25-factory-gates} takes as input accepted quantum code blocks. The auxiliary classical computation within them computes the logical value on destructive readout of quantum code states. This is precisely the setting of robust functions on promised input of \zcref{prop:replicated-classical}. Hence, we can use \zcref{prop:replicated-classical} which avoids the depth-expensive $\mathsf{FINJECT}^\mathcal{C}$.

As we will use the classical fault-tolerant gadgets from~\zcref{sec:classical-ft} that only tolerates Pauli X errors, we will call a register $\mathcal B$-\emph{classically-deviated}
for the natural definition. We extend this terminology to `classically-avoiding', and so forth.

\subsubsection{Static resource state injection}
\label{sec:replicated-quantum}

Here, we construct a static version of the flagged injection test from \zcref{lemma:noisy-resource-injection}. The idea is simple: instead of destructively reading out the syndromes, we will coherently compute on it using~\zcref{lem:classical-unpromised-computation}.

\begin{lemma}[Static flagged state injection]
\label{lemma:fully-quantum-injection}
For each $b$-qubit resource $\ket{\psi}\in\mathsf{RESOURCE}$, there exists a
static gadget $\inject^{\mathcal Q}$ that prepares a
candidate $\mathcal{Q}$-encoding of $\ket{\psi}$ and an repetition-encoded accept/reject flag. For every fixed
$\epsilon_{\mathrm{logical}}>0$, there is a constant
$\epsilon_{*,\inject}^{\mathcal Q}>0$ such that the following
hold:
\begin{itemize}
\item The gadget has depth $O(n_L)$, width $\poly(n_L)$.
\item It takes no input and returns $b$ quantum code blocks and one
`flag' block of size $n_L$.
\item \emph{(Logical error rate)} On every
$\mathcal G_{\inject}^{\mathcal Q}$-avoiding fault support, the flag is $\baderrors_{c/10}^{\ccode}$-classically-deviated
from $0^{n_L}$ (acceptance). The $b$ blocks of type $(\mathcal Q,\mathcal B_{c/10}^{\mathcal Q})$
jointly encode $\ket{\psi}$, with the unused logical coordinates in their
prescribed states. The bad family satisfies
\begin{equation}
 \weightenum{\mathcal G_{\inject}^{\mathcal Q}}{x}
 \le \epsilon_{\mathrm{logical}}
 \qquad (0\le x\le\epsilon_{*,\inject}^{\mathcal Q}).
 \label{eq:fq-injection-enumerators}
\end{equation}
\item \emph{(Tester)} On every
$\mathcal M_{\inject}^{\mathcal Q}$-avoiding fault support, the flag is $\baderrors_{c/10}^{\ccode}$-classically-deviated
from $\ccode$. Let $\Pi_{\rm acc}$ project the flag onto the span of the words
$\ket y$ with $d_H(y,0^{n_L})\le cn_L/10$. For the joint output $\rho$,
the subnormalized operator $\Pi_{\rm acc}\rho\Pi_{\rm acc}$ is
$\mathcal B_{c/10}^{\mathcal Q}$-deviated per block from $\mathcal Q^{\otimes b}$
in the sense of \zcref{def:deviation}.
The bad family satisfies
\[
 \weightenum{\mathcal M_{\inject}^{\mathcal Q}}{x}
 \le e^{-\Omega(n_L)}
 \qquad (0\le x\le\epsilon_{*,\inject}^{\mathcal Q}).
\]
\end{itemize}
\end{lemma}

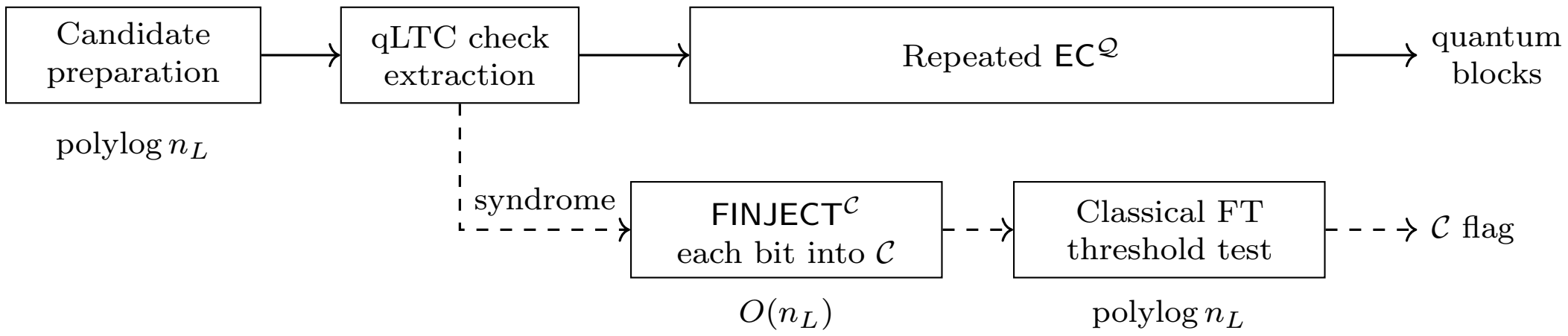
\begin{figure}[H]
 \centering
 \begin{tikzpicture}[x=1cm,y=1cm,draw=black,text=black,
   every node/.style={font=\footnotesize,align=center},
   box/.style={draw=black,minimum height=.85cm,inner sep=3pt},
   wire/.style={->,draw=black,semithick},
   classicalwire/.style={wire,dashed}]
  \node[box,text width=2.05cm] (prep) at (1.2,0)
    {Candidate\\preparation};
  \node[box,text width=1.9cm] (extract) at (4.1,0)
    {qLTC check\\extraction};
  \node[box,text width=5.5cm] (ec) at (9,0)
    {Repeated $\mathsf{EC}^{\mathcal Q}$};
  \draw[wire] (prep) -- (extract);
  \draw[wire] (extract) -- (ec);
  \draw[wire] (ec.east) -- (12.6,0)
    node[right] {quantum\\blocks};
  \node at (1.2,-.8) {$\polylog n_L$};
  \node[box,text width=2.55cm] (friendly) at (7,-1.55)
    {$\mathsf{FINJECT}^\ccode$\\each bit into $\ccode$};
  \node[box,text width=2.55cm] (threshold) at (10.4,-1.55)
    {Classical FT\\threshold test};
  \draw[classicalwire] (extract.south) -- (4.1,-1.55)
    -- node[above] {syndrome} (friendly.west);
  \draw[classicalwire] (friendly) -- (threshold);
  \draw[classicalwire] (threshold.east) -- (12.6,-1.55)
    node[right] {$\ccode$ flag};
  \node at (7,-2.3) {$O(n_L)$};
  \node at (10.4,-2.3) {$\polylog n_L$};
 \end{tikzpicture}
 \caption{Static flagged state injection
 (\zcref{lemma:fully-quantum-injection}). Compared to~\zcref{lemma:noisy-resource-injection}, the qLTC syndromes are coherently extracted in $O(1)$ depth, then friendly injection and
 classical FT turn the extracted syndrome bits into an encoded
 acceptance flag while quantum EC maintains the candidate.
 Dashed arrows carry quantum registers holding the classical bits;
 the test registers do not interact with the candidate after qLTC syndrome extraction. The depth is annotated below each subroutine.}
 \label{fig:fq-flagged-injection}
\end{figure}

\begin{proof}
\textbf{Construction.} We use the concatenated code-based preparation of candidate codestates as in~\zcref{lemma:noisy-resource-injection}.
Then we coherently extract the $m=O(n_L)$ qLTC checks and, while $\mathsf{EC}^{\mathcal{Q}}$ runs on the candidate state, we
use \zcref{lem:classical-unpromised-computation} (which includes a friendly injection step followed by a classically-fault-tolerant computation) to compute a
repetition-encoded flag that records the threshold function on the syndrome string. The classical function is $f(x)=\mathbf1\{|x|>cn_L/(4\kappa)\}$.
Here $\kappa= n_L/(\delta_L\min\{r_X,r_Z\})$ is a constant specified by the code parameters (see~\zcref{lem:good-qltc}) and $c = \delta_L/100$ as we chose at the beginning of the section.

\paragraph{Resources.}
The candidate preparation takes $\polylog n_L$ depth by \zcref{lemma:noisy-resource-injection}.
Since the function $f$
can be computed in $O(\log n_L)$-depth,~\zcref{lem:classical-unpromised-computation} has total depth $O(n_L)$ and $\poly n_L$ width.

\paragraph{Correctness.}
Fix a sufficiently small constant $\mu>0$ and set $k= \mu n_L$.
Let $L_{\rm SE}$ be the qLTC check extraction circuit locations and $\mathcal F_{\mathrm{arb},k}^\ccode$ the bad family of the flag computing
circuit from \zcref{lem:classical-unpromised-computation}. As in~\zcref{lemma:noisy-resource-injection}, write $\mathcal F_{\mathsf{EC},j}^{\mathcal Q}$ for the bad family of the $j$th
quantum EC gadget, and $\mathcal P_{\rm AB},\mathcal E_i$ for the bad families of the concatened code-based candidate preparation~\cite{aharonov2008fault} and the $i$th concatenated-code ejection, respectively. On the physical locations of $\inject^{\mathcal Q}$ define
\begin{equation}
 \begin{aligned}
  \mathcal M_{\inject}^{\mathcal Q}
   &=\mathcal F_{\mathrm{arb},k}^\ccode\boxplus\{S\subseteq L_{\rm SE}:|S|=k\}
     \boxplus \left(\mathop{\boxplus}_{j}\mathcal F_{\mathsf{EC},j}^{\mathcal Q} \right),\\
  \mathcal G_{\inject}^{\mathcal Q}
   &=\mathcal M_{\inject}^{\mathcal Q}\boxplus\mathcal P_{\rm AB}\boxplus
     \left(\mathop{\boxplus}_{\substack{I\subseteq[bn_L]\\ |I|=k}}
           \mathop{\circledast}_{i\in I}\mathcal E_i\right).
 \end{aligned}
 \label{eq:static-injection-families}
\end{equation}

\textit{Tester.} Invoking \zcref{lem:pauli-fault-reduction} we may restrict attention to Pauli faults.

On an $\mathcal M_{\inject}^{\mathcal Q}$-avoiding support, fewer than $\mu n_L$ syndrome extraction circuit locations are faulty and the fault support in the classical flag computing circuit is
$\mathcal F_{\mathrm{arb},k}^\ccode$-avoiding. Let $S$ be the extracted syndrome register, $D$ the $b$ candidate
blocks, and $R$ any reference. For $s,s'\in\{0,1\}^m$, the matrix element
$A_{s,s'}=\langle s|_S\rho_{SDR}|s'\rangle_S$ of the post-syndrome-extraction
operator acts on $DR$. The circuit of~\zcref{lem:classical-unpromised-computation} acts only on $S$, giving
\begin{align}
 |s\rangle\langle s'|\otimes A_{s,s'}
 \ \xrightarrow{\ \text{compute flag}\ }\
 \sum_{y,y'}\alpha^{s,s'}_{y,y'}|y\rangle\langle y'|\otimes A_{s,s'} .
 \label{eq:conditional-syndrome-flag-1}
\end{align}
For each $y,y'$, \zcref{lem:classical-unpromised-computation} gives the existence of
words $w,w'$ satisfying
\begin{align}
   d_H(w,s)<\mu n_L,\qquad d_H(y,f(w)^{n_L})\le cn_L/10, \\
 d_H(w',s')<\mu n_L,\qquad d_H(y',f(w')^{n_L})\le cn_L/10.
  \label{eq:conditional-syndrome-flag-2}
\end{align}
That is, the computed flag is
$\baderrors_{c/10}^{\ccode}$-classically-deviated from $\ccode$.

Next, we analyze the output quantum data state after projecting $\Pi_{\rm acc}$ on the flag register. Since the majorities of bits in $y,y'$ are $f(w),f(w')$, projecting the flag onto $\Pi_{\rm acc}$ gives
\[
 \Pi_{\rm acc}|y\rangle\langle y'|\Pi_{\rm acc}
 =\mathbf1\{f(w)=f(w')=0\}\,|y\rangle\langle y'| .
\]
In every surviving term, $|w|,|w'|\le cn_L/(4\kappa)$ by the definition of $f$. Thus, using~\zcref{eq:conditional-syndrome-flag-2} and accounting for the syndrome extraction faults $L_{\rm SE}$, the surviving terms correspond to true syndromes of weight at most $cn_L/(4\kappa) + O(\mu n_L) \leq cn_L/(3\kappa)$ for sufficiently small $\mu$.
Therefore, using qLTC soundness and including the $O(\mu n_L)$ data errors from syndrome  extraction faults, we conclude thatthe $\Pi_{\rm acc}$-conditional state right after syndrome extraction is deviated from the quantum code space by
\[
 \kappa \cdot \bigl(cn_L/(3\kappa)\bigr)+O(\mu n_L) <cn_L/2.
\]
The $\mathsf{EC}^\mathcal{Q}$ gadget then corrects the $\Pi_{\rm acc}$-conditional state to a $\mathcal{B}^\mathcal{Q}_{c/10}$-deviation of $\mathcal{Q}$.

\textit{Logical error rate.}
On a $\mathcal G_{\inject}^{\mathcal Q}$-avoiding support, the candidate state deviates from the intended codeword on
$\mu n_L$ qubits. Each affected qubit
participates in only a bounded number of checks, and each fault in the syndrome extraction circuit affects only a
bounded number of syndrome and data qubits. Thus the syndrome and quantum data error
weights are both $O(\mu n_L) \ll c n_L$ for sufficiently small $\mu$. Thus $\mathsf{EC}^\mathcal{Q}$ yields a $\mathcal{B}^\mathcal{Q}_{c/10}$-deviation of the desired $\ket{\overline{\psi}}$. For the flag register, we consider terms $\ket{s}\bra{s'}$ of extracted syndrome strings $s,s'$, as in \zcref{eq:conditional-syndrome-flag-1}. Because $|s|,|s'|, k \leq O(\mu n_L)$,~\zcref{lem:classical-unpromised-computation} guarantees that the flag is $\baderrors_{c/10}^{\ccode}$-classically-deviated from strings of the form $f(w)^{n_L}$, where
$|w|\le O(\mu n_L) < cn_L/(4\kappa)$,
which gives $f(w)=0$.

\paragraph{Weight enumerator.}
Since $\mu$ is constant and the syndrome extraction is constant depth, the weight enumerator $\weightenum{L_{\rm SE}}{x}$ is bounded by $e^{-\Omega(n_L)}$ below a constant noise
threshold. Similarly, $\weightenum{\mathcal F_{\mathrm{arb},k}^\ccode}{x}$ by \zcref{lem:classical-unpromised-computation}.
Adding the bounds of \zcref{lemma:ec-gadget} for the $O(n_L)$ EC rounds gives
$\weightenum{\mathcal M_{\inject}^{\mathcal Q}}{x}\le e^{-\Omega(n_L)}$.
Using the concatenated-code preparation and ejection weight enumerator of~\cite[Claim~4.1]{nguyen2024quantum} (see also proof of \zcref{lemma:noisy-resource-injection})
with error budget $\epsilon_{\mathrm{logical}}/2$, the sum rule gives
$\weightenum{\mathcal G_{\inject}^{\mathcal Q}}{x}
\le\epsilon_{\mathrm{logical}}/2+e^{-\Omega(n_L)}\le\epsilon_{\mathrm{logical}}$.
\end{proof}
\FloatBarrier

\subsubsection{Static distillation factories and gate gadgets}
\label{sec:fq-resource-gadgets}
In this section, we construct static versions of the distillation factories and gate teleportation gadgets from \zcref{lemma:np25-factory-gates}. The main idea is to replace the classical computation with~\zcref{prop:replicated-classical}.
We also use the encoded flags from the static flagged injection gadget~\zcref{lemma:fully-quantum-injection}
to route accepted candidates in the distillation factories of \zcref{lemma:np25-factory-gates}.

\begin{prop}[Static factories and gate gadgets]
\label{prop:fully-quantum-np25}
We can construct static gadgets with the following guarantees:
\begin{enumerate}
\item \emph{(Distillation gadget)} For a chosen $b$-qubit resource state
$\ket{\psi}\in\mathsf{RESOURCE}=\{\ket{0},\ket{+},\ket{+i},\CZ\ket{++},\CCZ\ket{+++}\}$, there is a static gadget
$\mathsf{FACTORY}^{\mathcal Q}$ such that
\begin{itemize}
  \item It takes no input and returns $Mb$ code blocks of type
  $(\mathcal Q,\mathcal B_{c/10}^{\mathcal Q})$, where $M=\exp(O(\log n_L\log\log n_L))$. In other words, it outputs a batch of $M$ resource states.
  \item It has depth $O(n_L)$ and width $M\poly(n_L)$.
  \item It is a $(\mathsf{INIT}_{\ket{\psi}^{\otimes M}},\mathcal F_{\mathsf{FACTORY}}^{\mathcal Q})$-fault-tolerant
  gadget. Its weight enumerator satisfies
  \[
   \weightenum{\mathcal F_{\mathsf{FACTORY}}^{\mathcal Q}}{x}\le e^{-\Omega(n_L)} \qquad (0\le x\le\epsilon_*).
  \]
\end{itemize}
\item \emph{(Gate teleportation gadget)} For each $a$-qubit gate $U$ in the
fixed Clifford+$\CCZ$ gate set, there is a static gadget $U^{\mathcal Q}$ such that
\begin{itemize}
  \item It has depth $\polylog n_L$, width $\poly(n_L)$, and $\poly(n_L)$ locations.
  \item It takes as ancillas $O(1)$ resource states from
  $\mathsf{RESOURCE}$ determined by $U$, encoded in blocks of
  type $(\mathcal Q,\mathcal B_{c/10}^{\mathcal Q})$ (obtained from the distillation gadget).
  It has $a$ data output blocks. All blocks have code type $(\mathcal Q,\mathcal B_{c/10}^{\mathcal Q})$.
  \item It is a $(U,\mathcal F_U^{\mathcal Q})$-fault-tolerant gadget on the data blocks.
  For $0\le x\le\epsilon_*$, its bad family on the gate locations
  satisfies $\weightenum{\mathcal F_U^{\mathcal Q}}{x}\le e^{-\Omega(n_L)}$.
\end{itemize}
\end{enumerate}
\end{prop}

\begin{figure}[H]
 \centering
 \begin{tikzpicture}[x=1cm,y=1cm,>=latex,
   every node/.style={font=\footnotesize,align=center},
   box/.style={draw=black,rounded corners=2pt,inner sep=3pt},
   wire/.style={draw=black,->,semithick}]
  \node at (2.1,3.2) {$M'$ candidates};
  \node at (6.1,3.2) {$M'$ spares};
  \node[box] (keep) at (.85,2.6) {Candidate $1$\\accept};
  \node at (2.1,2.6) {$\cdots$};
  \node[box] (reject) at (3.55,2.6) {Candidate $i$\\reject};
  \node[box] (spare) at (6.1,2.6) {Spare $j$\\accept};

  \draw[rounded corners=2pt] (0,-.35) rectangle (4.5,.35);
  \node at (.85,0) {Input $1$};
  \node at (2.1,0) {$\cdots$};
  \node at (3.8,0) {Input $i$};
  \draw[wire] (keep.south) -- (.85,.35);
  \draw[dashed,->] (1.28,0 |- keep.south) -- node[right] {$f_{1}$} (1.28,1.38);
  \draw[wire] (3.8,0 |- reject.south) -- (3.8,.35);
  \draw[wire] (5.85,0 |- spare.south) -- (5.85,.91)
    node[right,font=\scriptsize] {rejected candidate $i$};
  \draw[dashed] (3.12,0 |- reject.south) -- node[left] {$f_{i,k}$} (3.12,1.38);
  \draw[dashed] (6.53,0 |- spare.south) -- node[right] {$f_{j,k}$} (6.53,1.38);
  \draw[semithick] (3.12,1.38) -- (6.53,1.38);
  \fill (3.12,1.38) circle (2pt);
  \draw[fill=white] (6.53,1.38) circle (2pt);
  \foreach \x in {3.8,5.85}{
    \draw[semithick] (\x,1.38) ++(-.09,-.09) -- ++(.18,.18);
    \draw[semithick] (\x,1.38) ++(-.09,.09) -- ++(.18,-.18);
  }
  \node[below=2pt,font=\scriptsize] at (2.25,-.35)
    {Selection and bitonic routing\\$\polylog n_L$ depth};

  \node[box] (distill) at (6.6,0) {Logical distillation\\with readout and control};
  \node[below=2pt,font=\scriptsize] at (distill.south) {$\polylog n_L$ depth};
  \node[box] (choi) at (10.25,0) {Distilled Choi state\\for a Clifford $U$};
  \draw[wire] (4.5,0) -- (distill);
  \draw[wire] (distill) -- (choi);

  \node (data) at (4.6,-1.8) {Encoded input $\ket{\xi}$};
  \node[box] (bell) at (7.65,-1.8) {Coherent\\readout};
  \node[box] (pauli) at (11.95,-1.8) {Controlled Pauli\\correction};
  \node[anchor=west] (output) at (13.35,-1.8) {$U\ket{\xi}$};
  \draw[wire] (data) -- (bell);
  \draw[wire] (choi.south west) -- (bell.north);
  \draw[wire] (choi.south east) -- (pauli.north);
  \draw[wire,dashed] (bell) -- node[above,font=\scriptsize] {encoded\\outcomes} (pauli);
  \draw[wire] (pauli) -- (output);
  \draw[thin] (3.2,-2.38) -- (3.2,-2.49) -- (14.1,-2.49) -- (14.1,-2.38);
  \node[below=2pt,font=\scriptsize] at (8.65,-2.49)
    {Gate teleportation takes $\polylog n_L$ depth once the resource is ready};
 \end{tikzpicture}
 \caption{Static version of \zcref{fig:adaptive-factory-teleportation}.
 The $2M'$ parallel static injections $\inject^{\mathcal Q}$ (\zcref{lemma:fully-quantum-injection}) each return a candidate and a repetition-encoded flag. For example, in the routing step shown, the two flag bits at coordinate $k \in [n_L]$ control a SWAP of the corresponding
 candidate qubits when $f_{i,k}=1$ (reject) and $f_{j,k}=0$ (accept). Thus the accepted spare block $j$
 goes to location $i$ (up to small physical errors). The distillation algorithm itself uses adaptive corrections conditioned on logical
 readouts. \zcref{fig:fq-local-control} shows their static implementation, also used in gate teleportation. This figure considers Clifford gate teleportation; for $\CCZ$, the required Clifford correction
 can itself be applied recursively.}
 \label{fig:static-factory-teleportation}
\end{figure}
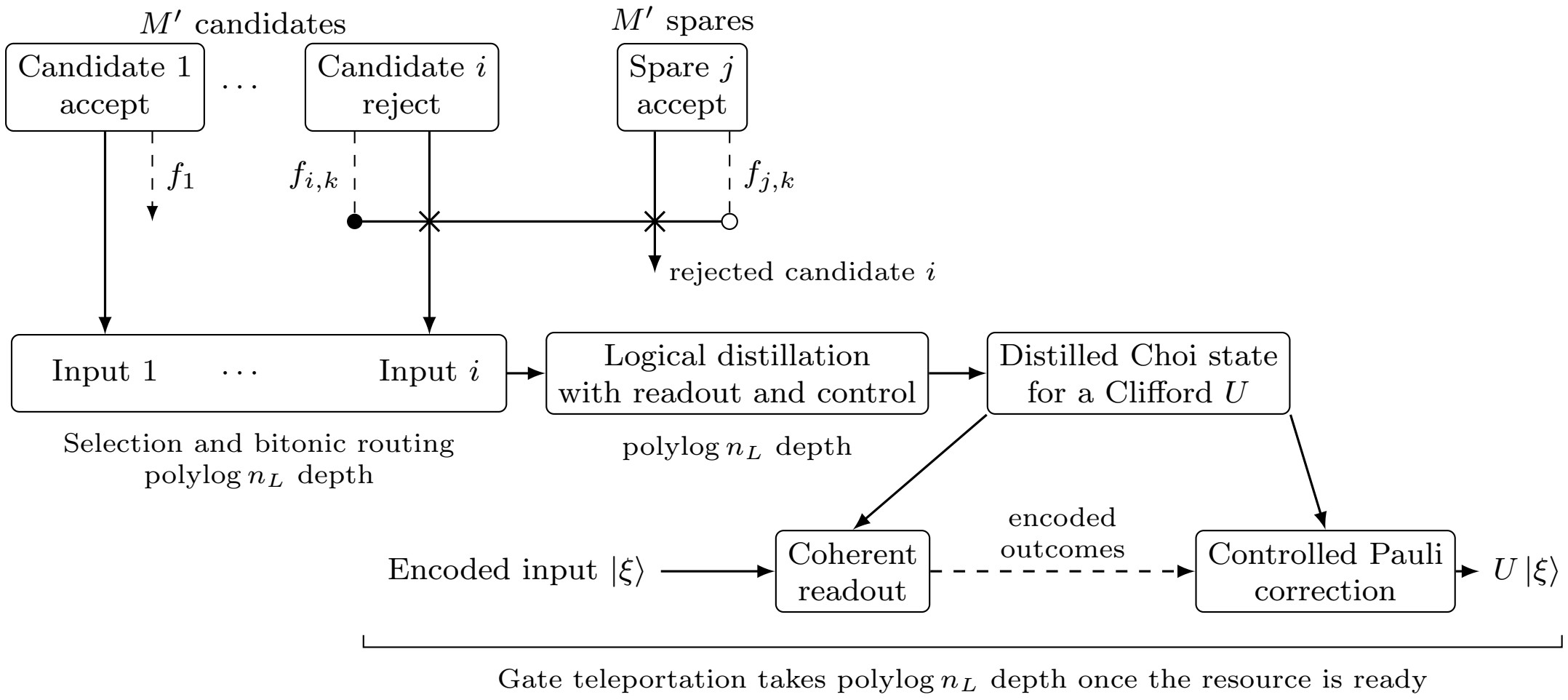

\begin{figure}[H]
 \centering
 \begin{tikzpicture}[x=1cm,y=1cm,
   every node/.style={font=\footnotesize,align=center,text=black},
   box/.style={draw=black,minimum height=.85cm,inner sep=4pt},
   wire/.style={->,draw=black,semithick},
   classicalwire/.style={wire,dashed}]
  \node (source) at (0,0) {Readout word\\$v\in\{0,1\}^{n_L}$};
  \node[box,text width=2.7cm] (read) at (3.35,0)
    {Robust readout\\$u=f(v)$};
  \node[above] at (read.north) {$O(\log n_L)$ depth};
  \draw[classicalwire] (source) -- (read);
  \node (data) at (0,-1.85) {Target block};
  \node[box,text width=2.7cm] (targetec) at (3.35,-1.85)
    {$\mathsf{EC}^{\mathcal Q}$ during readout};
  \node[box,text width=2.8cm] (act) at (8.0,-1.85)
    {Apply $P_j^{w_j}$ to\\each target qubit $j$};
  \node[below] at (act.south) {$O(1)$ depth};
  \node[box] (ec) at (11.0,-1.85) {$\mathsf{EC}^{\mathcal Q}$};
  \draw[classicalwire,rounded corners=2pt] (read.east)
    -- node[above] {repetition word $w$} (8,0) -- (act.north);
  \draw[wire] (data) -- (targetec);
  \draw[wire] (targetec) -- (act);
  \draw[wire] (act) -- (ec);
  \draw[wire] (ec.east) -- (12.0,-1.85);
 \end{tikzpicture}
 \caption{A logical readout controls a Pauli correction on one target block.
 From the physical word $v$, \zcref{prop:replicated-classical} computes the logical
 outcome $u=f(v)$ encoded in the repetition code. Let $w$ be the (noisy) repetition encoding output by the readout circuit. Its bit $w_j$ directly controls the single-qubit Pauli $P_j$ on target qubit $j$. This procedure can be generalized to multi-block readouts and more complicated classical functions of the readout outcomes. This can be used to remove classical adaptivity in the distillation factories and gate teleportation gadgets of \zcref{lemma:np25-factory-gates} because, for example, the stabilizer state distillation algorithm~\cite[Lemmas~3.4 and 4.7]{nguyen2024quantum} uses only transversal CNOTs, destructive logical $X$- and $Z$-basis measurements, and adaptive Pauli corrections determined by the logical measurement outcomes.}
 \label{fig:fq-local-control}
\end{figure}
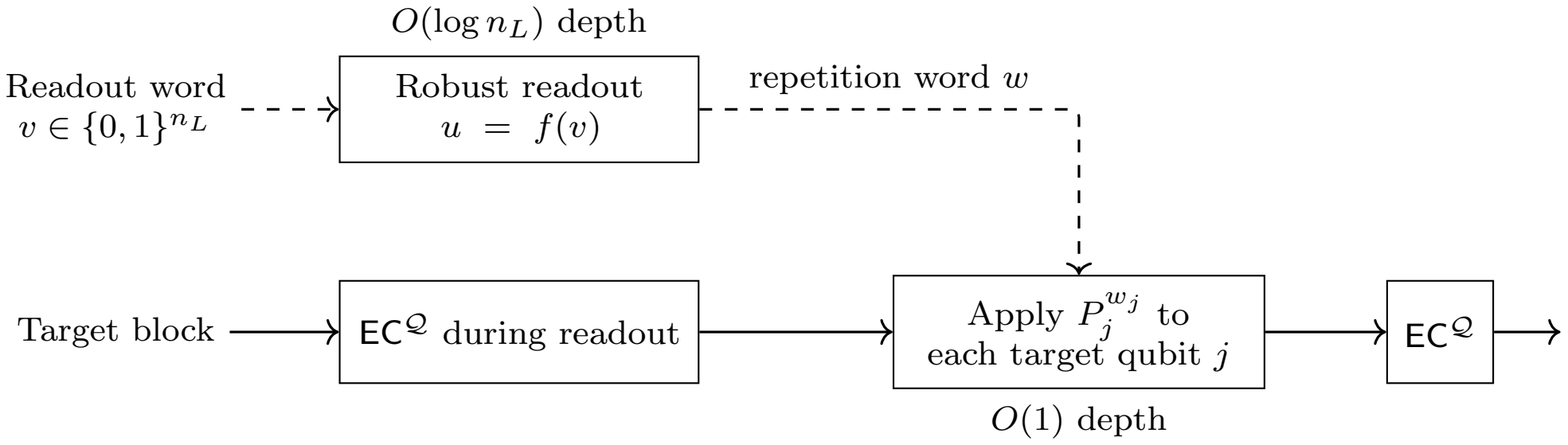
\begin{proof}
\textbf{Construction.}\enspace
We use the factories and gate teleportation circuits of \zcref{lemma:np25-factory-gates} with three differences:

First, we replace the dynamic flagged injection by its static version in \zcref{lemma:fully-quantum-injection}. See~\zcref{fig:static-factory-teleportation}.

Second, we use the repetition-encoded flag register to route the accepted candidate resource states into the distillation factory. See~\zcref{fig:static-factory-teleportation}. In particular, for a pair $i< j$, on the registers $\mathrm{Enc}_{\mathcal C} (\ket{z_i,z_{j}}) \otimes \mathrm{Enc}_{\mathcal Q}( \ket{\psi_i, \psi_{j}})$, we apply coordinate-wise the operator
\begin{align*}
  \mathsf{F} = \sum_{a,b \in \{0,1\}} \ketbra{a,b} \otimes \mathsf{SWAP}^{\mathsf{1}_{a>b}},
\end{align*}
which swaps the accepted block to the smaller-indexed location.
Two bitonic networks run in parallel. The first sorts copies of the first $M'$ flags with rejections first and records the swap decisions. The second sorts the last $M'$ candidates (the spares) with acceptances first. Since $\mathsf F$ leaves the flags unchanged, we update the spare flags separately using the repetition-code gadgets of~\zcref{sec:classical-gadgets}. We then apply the recorded swaps in reverse order to the sorted spares and their flags. Finally, we apply $\mathsf F$ to each original and its corresponding spare in parallel.

Third, we replace the destructive readout by coherent extractions and classical computations and adaptive operations by \zcref{prop:replicated-classical}
(for $X$-basis readout, we first apply transversal Hadamard gates). See \zcref{fig:fq-local-control} for an illustration.

\begin{figure}

\end{figure}

In particular, consider a simplest example of dynamic circuits, where we destructively measure a code block to obtain a logical $Z$ measurement outcome $u \in \{0,1\}$ and then adaptively apply Pauli $P=\bigotimes_{j=1}^{n_L}P_j$ (see \zcref{fig:fq-local-control}). To make this static, we use \zcref{prop:replicated-classical}
to compute the logical decoding function $f(v)$. Here $f$ admits a Boolean circuit of $O(\log n_L)$ depth and is defined as follows: it first applies the log-depth decoder from~\zcref{lem:good-qltc} to obtain the corrected version of $v$, then it computes the logical bit by taking the inner product of the corrected word and a logical Z operator representative.~\zcref{prop:replicated-classical} gives a string $w$ which is supposed to be the repetition encoding of the logical outcome $u=f(v)$. This string $w$ is then used to control the Pauli $P$ coordinatewise on the target block.

The same procedure can be generalized to multi-block readouts, functions $f$ on multiple values, and arbitrary adaptive transversal gates. For example,~\zcref{lemma:np25-factory-gates} also uses logical readouts of multiple blocks to determine whether to apply a transversal Pauli / SWAP gates (such as inside multi-qubit gate teleportation and distillation factories). In doing these, we always keep applying $\mathsf{EC}^{\mathcal Q}$ in between the quantum transversal operations to maintain the quantum code blocks, as well as $\mathsf{EC}^{\mathcal C}$ to maintain the alive classical code blocks. In the rest of the proof, we will assume the simple case of a single Z-basis readout and a single target block to avoid notational burden, but the same argument applies to the general case.

\paragraph{Resources.}
The static injections run in parallel in depth $O(n_L)$. As in~\zcref{lemma:np25-factory-gates}, routing layers
on the candidate states take $\polylog n_L$ depth. When removing adaptive operations with~\zcref{prop:replicated-classical}, we only incur a $O(\log n_L)$ depth overhead factor. Thus, substituting in
\zcref{eq:np25-factory-resources} gives depth $O(n_L)$ and width $M\poly(n_L)$ for the gadget $\mathsf{FACTORY}^{\mathcal Q}$.
With the resource states supplied, the gate teleportation gadget $U^{\mathcal Q}$ has depth $\polylog n_L$ and width $\poly(n_L)$.

\paragraph{Correctness.}

For $V=\mathsf{FACTORY}^{\mathcal Q}$ or $U^{\mathcal Q}$, define on its physical locations
\[
 \mathcal F_{\mathrm{operations}}(V)=
 \Bigl(\mathop{\boxplus}_{r}\mathcal F_{\mathrm{rob},r}^{\ccode}\Bigr)
 \boxplus\Bigl(\mathop{\boxplus}_{j}\{S\subseteq L_j:|S|=k\}\Bigr)
 \boxplus\Bigl(\mathop{\boxplus}_{g}\mathcal F_g\Bigr).
\]
Here $\mathcal F_{\mathrm{rob},r}^{\ccode}$ is the bad family of \zcref{prop:replicated-classical}
for each logical readout $r$ in $V$.
In the second sum, $j$ indexes transversal control layers, one per controlled block operation,
as well as the transversal Hadamard layer of each $X$-basis readout,
and $L_j$ is the set of physical gate locations in that layer, with $|L_j|\le A=O(n_L)$.
Set $k= cn_L/10 $. Outside the flagged injections, readouts and control layers,
$g$ ranges only over the remaining (non-controlled) transversal Pauli, CNOT, and SWAP, repetition-code gadgets for computing
control bits, and classical or quantum EC rounds (including on waiting blocks).
Each $\mathcal F_g$ is the bad family on the locations of $g$.

Let $\mathcal A$ be the distillation algorithm's bad family on $[M']$
from~\cite{nguyen2024quantum}, and let $\mathcal G_i,\mathcal M_i$ be the
two bad families of static injection $i\in[2M']$ from \zcref{lemma:fully-quantum-injection}. Set
\begin{align*}
 \mathcal F_{\mathsf{FACTORY}}^{\mathcal Q}
 &=
   \underbrace{\left(\mathop{\boxplus}_{\substack{I\subseteq[2M']\\ |I|=M'+1}}
     \mathop{\circledast}_{i\in I}\mathcal G_i\right)}_{\text{too few acceptances}}
   \boxplus\underbrace{\left(\mathop{\boxplus}_{I\in\mathcal A}
     \mathop{\circledast}_{i\in I}\mathcal G_i\right)}_{\text{distillation fails}}
   \boxplus\underbrace{\left(\mathop{\boxplus}_{i\in[2M']}\mathcal M_i\right)}_{\text{tester fails}}
   \boxplus\mathcal F_{\mathrm{operations}}(\mathsf{FACTORY}^{\mathcal Q}),\\
 \mathcal F_U^{\mathcal Q}&=\mathcal F_{\mathrm{operations}}(U^{\mathcal Q}).
\end{align*}
For the $\ket{\CCZ}$ factory, we also include in $\mathcal F_{\mathsf{FACTORY}}^{\mathcal Q}$ the bad family of each auxiliary stabilizer factory.

\textit{Stabilizer distillation factory.} Consider the execution with an $ \mathcal F_{\mathsf{FACTORY}}^{\mathcal Q}$-avoiding Pauli fault. First, the $2M'$ static injections produce a linear combination of states of the form
\begin{align}
  E \left ( \mathrm{Enc}_{\mathcal C} (\ket{z_1,...,z_{2M'}}) \otimes \mathrm{Enc}_{\mathcal Q}( \ket{\psi_1}\otimes ... \otimes \ket{\psi_{2M'}}) \otimes \rho_{\rm rest} \right),
\end{align}
where the Pauli $E$ is $\mathcal{B}^{\mathcal C}_{c/10}$-classically-avoiding on each flag register. Furthermore, $z_j=0$ for at least $M'$ indices; and for such $j$, $E$ is $\mathcal{B}^{\mathcal Q}_{c/10}$-avoiding on the associated quantum code register.

Next, such a state enters the routing part. This encompasses coordinatewise applications of the flag-controlled SWAP gate $\mathsf{F}$ in a bitonic sorting network on the spares and the subsequent controlled swaps, interleaved with classical and quantum EC gadgets on the flag and quantum code registers to maintain the $\mathcal{B}^{\mathcal C}_{c/10}$ classical avoidance and $\mathcal{B}^{\mathcal Q}_{c/10}$ avoidance guarantees. Importantly, while the flag registers could have unbounded Pauli Z errors, these do not propagate into the quantum code blocks because $\mathsf{F}$ act diagonally on the flag bits. If $r$ original candidates are rejected, the first $r$ sorted spares are accepted. The inverse permutation therefore pairs each rejected original with an accepted spare. Thus, the state after the routing part is a linear combination of states of the form
\begin{align}
  E' (\mathrm{Enc}_{\mathcal Q}( \ket{\psi_1}\otimes ... \otimes \ket{\psi_{M'}}) \otimes
  \rho'_{\rm rest}),
\end{align}
where the Pauli $E'$ is $\mathcal{B}^{\mathcal Q}_{c/10}$-avoiding on all the $M'$ quantum code registers. And the set of indices for which $\ket{\psi_j} \neq \ket{\psi}$ is $\mathcal{ A}$-avoiding.
Indeed, each $i\in[M']$ with a $\mathcal G_i$-avoiding fault support keeps its correctly prepared original candidate, so the claim follows from the second term in $\mathcal F_{\mathsf{FACTORY}}^{\mathcal Q}$.

Next, the distilation algorithm is applied on the above $M'$ code blocks. It uses transversal gates as well as the logical readout procedure in \zcref{fig:fq-local-control} to emulate measurement and adaptive gates in gate teleportation. In particular, consider the task of reading out the logical value of a code block and adaptively performing a transversal Pauli gate $P$ on the second block. At the beginning, the state on two $\mathcal{Q}$-code blocks is a superposition of terms of the form
\begin{align}
  E'' (\ket{z} \otimes \mathrm{Enc}_{\mathcal Q}(\ket{\psi}) \otimes \rho'') ,
\end{align}
where the Pauli $E''$ is $\mathcal{B}^{\mathcal Q}_{c/10}$-avoiding on each block,  and the string $z$ is a representative of the logical outcome $u \in \{0,1\}$, based on which we could like to apply the transversal Pauli $P=\bigotimes_{j=1}^{n_L}P_j$. The logical readout function $f$ is $\delta_L$-robust by \zcref{lem:good-qltc}, where recall $c=\delta_L/100$. $E''$ acting on $z$ gives a string $v$ with $d_H(v,z)\leq c n_L/10$ as input to the robust readout procedure~\zcref{prop:replicated-classical} (see~\zcref{fig:fq-local-control})\footnote{For $X$-basis readout, the faulty Hadamards give at most $k$ additional errors, so $d_H(v,z)\le cn_L/10+k\le cn_L/5<\delta_L n_L/2$, still sufficient for~\zcref{prop:replicated-classical}.}. Thus, on an $\mathcal F_{\mathrm{rob}}^{\ccode}$-avoiding fault,
\zcref{prop:replicated-classical} outputs a $\mathcal{B}^\mathcal{C}_{c/10}$-classical deviation of $\mathrm{Enc}_\mathcal{C}(\ket{u})$. That is, the state at this point is a linear combination over states of the form
\begin{align}
  E''' (\mathrm{Enc}_\mathcal{C}(\ket{u})  \otimes \mathrm{Enc}_{\mathcal Q}(\ket{\psi}) \otimes \rho'''_{\rm rest}) ,
\end{align}
where the Pauli $E'''$ is $\mathcal{B}^\mathcal{C}_{c/10}$-classically-avoiding on the first register and $\mathcal{B}^\mathcal{Q}_{c/10}$-avoiding on the second. The Pauli $E'''$ acting on $\mathrm{Enc}_\mathcal{C}(\ket{u})$ gives a string $w$ which control the application of $P$: for each $j \in [n_L]$, $w_j$
controls $P_j$ (see~\zcref{fig:fq-local-control}). Since this controlled operation acts diagonally on the first register, the arbiratry Pauli Z errors do not propagate to the second register. And the $k$ faulty gate coordinates gives an error support on the target block of size at most
\[
cn_L/10+cn_L/10+k<c n_L/2 .
\]
Finally, the $\mathsf{EC}^\mathcal{Q}$ \zcref{lemma:ec-gadget} returns the target block to type
$(\mathcal Q,\mathcal B_{c/10}^{\mathcal Q})$. Thus, the adaptively chosen logical gate has been applied correctly on the conditional state of the
target blocks for each sequence of logical readout outcomes on the control blocks.

As stated before, a similar procedure also works for logical Hadamard basis readout and general adaptive transversal gates. Since the ideal distillation algorithm on $\mathcal{A}$-avoiding input states outputs the pure state
$\ket{\psi}^{\otimes M}$~\cite[Lemma~4.7]{nguyen2024quantum}, we obtain a $\mathcal B_{c/10}^{\mathcal Q}$-deviation of $\ket{\overline{\psi}}^{\otimes M}$ at the end.

\textit{Clifford gate teleportation.} Provided with a  $\mathcal B_{c/10}^{\mathcal Q}$-deviation of the correct logical stabilizer resource state, then we can use transversal gates and~\zcref{fig:fq-local-control} to simulate logical readout and adaptive transversal Pauli exactly as described above to implement a logical Clifford gate. For any input \(\ket{\phi}\), possibly entangled with a reference, ideal gate teleportation outputs \(U\ket{\phi}\) up to a scalar for every sequence of logical measurement outcomes. By linearity, this scalar is independent of \(\ket{\phi}\). Thus the above argument applies separately to the ket and bra of any input operator.

\textit{CCZ distillation factory and gate teleportation.} The correctness arguments are essentially the same for CCZ. A small change is that in CCZ gate teleportation, we also need to perform adaptive CZ gate. Instead of controlling the entire circuit that implements the CZ gate, we can simply perform adaptive transversal SWAP between the target block and a placeholder $\ket{\overline{0}}$ block, on which we perform static CZ, and then adaptively swap the two blocks back.

\paragraph{Weight enumerator.}
By Chernoff bound, the weight enumerator contribution of each layer of transversal
gates / controlled gates is at most $e^{-\Omega(n_L)}$.
Classical fault tolerance, quantum EC gadgets, and~\zcref{fig:fq-local-control} have the same exponential bound, below a common constant threshold. For gate teleportation, sum
over its $\poly(n_L)$ operations. For the factory, substitute
the two injection bounds of \zcref{lemma:fully-quantum-injection} in \zcref{eq:np25-factory-enumerator},
taking $\epsilon_{\mathrm{logical}}$ sufficiently small constant.  this gives
\begin{align*}
 \weightenum{\mathcal F_{\mathsf{FACTORY}}^{\mathcal Q}}{x}
 &\le M\poly(n_L)e^{-\Omega(n_L)}=e^{-\Omega(n_L)},\\
 \weightenum{\mathcal F_U^{\mathcal Q}}{x}
 &\le \poly(n_L)e^{-\Omega(n_L)}=e^{-\Omega(n_L)}.
\end{align*}
\end{proof}

\subsubsection{Combining everything}

\begin{theorem}[Low-depth fault tolerance]
\label{thm:main}
There is a constant $\epsilon_*>0$ such that, for every
$\epsilon_L\in(0,1)$ and classical-input/classical-output
Clifford+$\CCZ$ circuit $C$ of width $W$ and depth $D$, there is an
efficiently constructible static circuit $\overline C$ with
\begin{align}
 \overline W&\le W\polylog\frac{WD}{\epsilon_L}
                  +\left(\frac{WD}{\epsilon_L}\right)^{o(1)},\notag\\
 \overline D&\le D\cdot\polyloglog\frac{WD}{\epsilon_L}
                          +O\left(\log\frac{WD}{\epsilon_L}\right).
 \label{eq:main-resources}
\end{align}
For arbitrary $\epsilon$-locally stochastic physical faults with
$\epsilon < \epsilon_*$, its decoded output distribution is
$\epsilon_L$-close in total variation distance to that of $C$.
The circuit permits no
mid-circuit measurements or noiseless classical computation.
\end{theorem}
\begin{proof}
\textbf{Construction.}\enspace
We use the factories and gate gadgets of \zcref{prop:fully-quantum-np25}
at code block length $n_L$ to be chosen. Let $T=O(n_L)$ be the factory
depth and $\tau=\polylog n_L$ the depth of a gate teleportation layer, once provided with the resource states.
For gate layer $j$ in circuit $C$, we start its resource state factories at $(j-1)\tau$ and its fault-tolerant implementation at
$T+(j-1)\tau$, as in \zcref{fig:factory-pipeline}. To initialize the computtation, prepare the logical states $\ket{\overline{0}}$ in the first $T$ steps. Apply $\mathsf{EC}^{\mathcal{Q}}$ \zcref{lemma:ec-gadget} to any waiting blocks during the computation. For a fixed classical input, we include the Pauli $X$ gates preparing it from $\ket{0^W}$ in $C$.
At the end we measure each output block in the computational basis. Given the measured word $v$, we apply the log-depth decoder of \zcref{lem:good-qltc} to $H_Zv$ to obtain the $X$ correction $f_X$ and return
$f(v)=\langle\ell,v+f_X\rangle\bmod 2$, where $\PAULIZ^\ell$ represents logical $Z$ on the first logical qubit and acts trivially on the remaining logical qubits.

\begin{figure}[H]
 \centering
 \begin{tikzpicture}[x=1cm,y=1cm,draw=black,
   every node/.style={font=\footnotesize,align=center},
   prep/.style={draw=black,fill=gray!12},
   gate/.style={draw=black,fill=gray!25},
   guide/.style={draw=black!35,densely dashed}]
  \draw[->] (0,.8) -- (11.5,.8) node[right] {time};
  \foreach \xx/\tt in {0/0,1.5/\tau,3/2\tau,6/T,
      7.5/T+\tau,9/T+2\tau,10.5/T+3\tau} {
   \draw (\xx,.73) -- (\xx,.87);
   \node[above] at (\xx,.9) {$\tt$};
  }
  \foreach \xx in {6,7.5,9}
   \draw[guide] (\xx,.6) -- (\xx,-2.75);
  \foreach \jj/\start/\finish/\yy in
      {1/0/6/0,2/1.5/7.5/-.7,3/3/9/-1.4} {
   \node[anchor=east] at (-.25,\yy) {Layer $\jj$ batches};
   \draw[prep] (\start,\yy-.22) rectangle (\finish,\yy+.22);
   \node at ({(\start+\finish)/2},\yy) {prepare resources (latency $T$)};
   \fill[black] (\finish,\yy) circle (1.4pt);
  }
  \node at (10.6,-1.4) {$\cdots$};
  \node[anchor=east] at (-.25,-2.55) {Logical layers};
  \draw[draw=black!50,dashed] (0,-2.82) rectangle (6,-2.28);
  \node at (3,-2.55) {initial preparation; EC};
  \foreach \jj/\start/\finish in {1/6/7.5,2/7.5/9,3/9/10.5} {
   \draw[gate] (\start,-2.82) rectangle (\finish,-2.28);
   \node at ({(\start+\finish)/2},-2.55) {layer $\jj$};
  }
  \node at (11,-2.55) {$\cdots$};
  \draw[<->] (0,-3.22) -- node[below] {one startup delay $T$} (5.96,-3.22);
  \draw[<->] (6.04,-3.22) -- node[below] {$\tau$ per logical layer} (10.5,-3.22);
 \end{tikzpicture}
 \caption{The factory schedule in \zcref{thm:main}.
 Preparation for layer $j$ starts at $(j-1)\tau$ and finishes at
 $T+(j-1)\tau$, when that layer begins. Thus resources arrive every
 $\tau=\polylog n_L$ time steps after the first delay $T=O(n_L)$. Factory preparation
 overlaps earlier logical layers, giving total depth $T+O(D\tau)$ to simulate $D$ logical layers.
 Waiting quantum blocks undergo EC throughout.}
 \label{fig:factory-pipeline}
\end{figure}
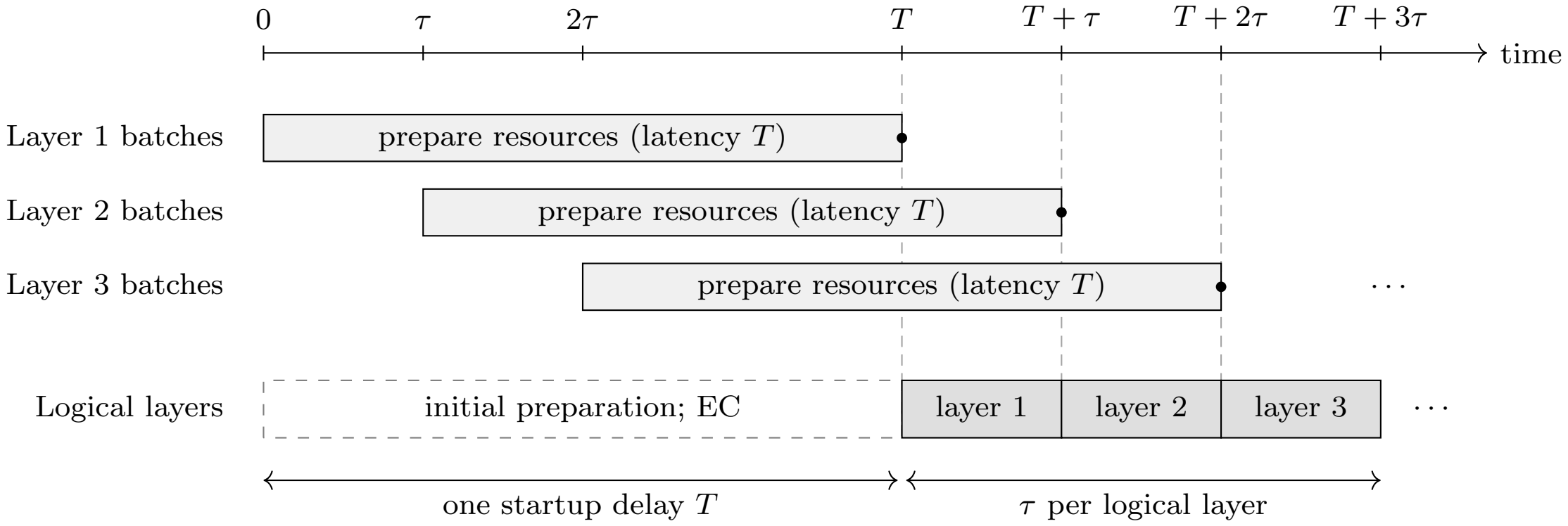

\paragraph{Resources.}
We have $\overline D\le T+O(D\tau)=O(n_L)+D\polylog n_L$.
Each layer needs $O(W)$ resources of $O(1)$ types from the gate set Clifford+CCZ. A factory
produces $M=\exp(O(\log n_L \loglog n_L))$ copies in width $M\poly(n_L)$, so $O(\lceil W/M\rceil)$
factories suffice per layer. Since $M\lceil W/M\rceil\le W+M$ and
at most $1+\lceil T/\tau\rceil$ layers' factories run simultaneously,
$\overline W\le (W+M)\poly(n_L)$.

\paragraph{Correctness.}
Let $\mathcal F_g$ be the bad family of each factory, gate, readout,
or EC gadget $g$, lifted to its locations in $\overline C$.
For each code register $w$ of $\overline{C}$ encoding an output qubit in $C$, let $L_w$ be its measurement
locations at the end of $\overline{C}$.
Set
\[
 \mathcal F_{\mathrm{tot}}
 =\left(\mathop{\boxplus}_g\mathcal F_g\right)\boxplus
  \left(\mathop{\boxplus}_w
     \{S\subseteq L_w:|S|\ge c n_L/10\}\right).
\]
On an $\mathcal F_{\mathrm{tot}}$-avoiding support, we can compose the fault tolerance guarantees of the gadgets, sequentially and in parallel by \zcref{lemma:gadget-composition} and \zcref{lemma:gadget-side-by-side}.
Let $\sigma$ be the reduced state of $C\ket{0^W}$ on the $m$ output qubits and let $V=\mathrm{Enc}_{\mathcal Q}^{\otimes m}$ be the encoding isometry with the $m$ used logical qubits ordered first.
The final state, after tracing out all ancillas and including measurement errors, is of the form
\begin{align}
    \Psi = \sum_{P,P'} P V(\sigma\otimes A_{P,P'})V^\dagger P',
\end{align}
where $A_{P,P'}$ are operators on the unused logical qubits, and the sum is over Pauli pairs $P,P'$ such that \(
\operatorname{supp}(P)\cup\operatorname{supp}(P')
\) is $\mathcal{B}^{\mathcal Q}_{2c/10}$-avoiding on each code block (the last gadget and measurement each contribute at most $cn_L/10$ faults per block.)
Measuring in the computational basis and applying $f$ block-wise yields the distribution
\begin{align} \rho = \sum_{z \in \{0,1\}^{m n_L}}
    \bra{z}\Psi \ket{z} \ketbra{f(z)}.
\end{align}

We claim that $\rho = \rho_{\rm ideal} = \sum_{u\in\{0,1\}^{m}} \bra{u}\sigma\ket{u} \ketbra{u}$. Indeed,
let $\Pi_u=\sum_{z:f(z)=u}\ketbra{z}$. Then
\[
 \Pi_u P V=P V(\ketbra{u}\otimes I),\qquad
 V^\dagger P' P V=\alpha_{P,P'} I
\]
for some scalar $\alpha_{P,P'}$. For the first equality, $H_Zv$ is the syndrome of the $X$ component of $P$ on that block. By \zcref{lem:good-qltc}, the correction cancels it modulo $\rowspan(H_X)$, which is orthogonal to $\ell$. Thus $f$ returns the first logical bit. The second equality follows since $P'P$ has weight at most $2cn_L/10<d_L$ per block. Hence
\[
 \bra{u}\rho\ket{u}=\Tr(\Pi_u\Psi)
 =\bra{u}\sigma\ket{u}\sum_{P,P'}\alpha_{P,P'}\Tr(A_{P,P'})
 =\bra{u}\sigma\ket{u}\Tr(\Psi)=\bra{u}\sigma\ket{u}.
\]

\paragraph{Weight enumerator.}
By \zcref{prop:fully-quantum-np25,lemma:ec-gadget}, each gadget has weight enumerator bounded by
$e^{-\Omega(n_L)}$ below a common constant threshold. Per block, the terminal measurement contributes at most $e^{-\Omega(n_L)}$ by Chernoff.
Summing over the $O(D\lceil W/M\rceil)$ factories, the
$O((W+M) D \poly(n_L))$ gate, readout and waiting EC gadgets outside
them, and the terminal measurements gives
\begin{equation}
 \weightenum{\mathcal F_{\mathrm{tot}}}{x}
 \le (W+M)D\poly(n_L)e^{-\Omega(n_L)}
 \le W D e^{-\Omega(n_L)}
 \qquad(0\le x\le\epsilon_*),
 \label{eq:main-bad-enumerator}
\end{equation}
for sufficiently small $\epsilon_*$, since
$\log M=O(\log n_L\log\log n_L)=o(n_L)$ by \zcref{lemma:np25-factory-gates}.
For $\epsilon$-locally stochastic physical faults $\fault$ with $\epsilon<\epsilon_*$, the decoded output distribution is $\mathbb E_{\fault}\rho$. Since $\rho=\rho_{\rm ideal}$ on every $\mathcal F_{\mathrm{tot}}$-avoiding support, \zcref{eq:enumerator-noise-bound} gives the total variation bound
\[
 \tfrac12\|\mathbb E_{\fault}\rho-\rho_{\rm ideal}\|_1
 \le \Pr(\supp\fault\text{ is not }\mathcal F_{\mathrm{tot}}\text{-avoiding})
 \le \weightenum{\mathcal F_{\mathrm{tot}}}{\epsilon}.
\]
Choose an available
$n_L=\Theta(\log(WD/\epsilon_L))$ with sufficiently large constant
factor by \zcref{lem:good-qltc}. Then \zcref{eq:main-bad-enumerator} gives
$\weightenum{\mathcal F_{\mathrm{tot}}}{\epsilon}\le \epsilon_L$,
and $M\poly(n_L)=(WD/\epsilon_L)^{o(1)}$ gives \zcref{eq:main-resources}.

Finally, it is evident that the explicit gadgets and schedule in $\overline{C}$ can be generated in time
polynomial in the size of $C$.
\end{proof}
\FloatBarrier

\section{Factoring with log-depth noisy quantum circuits}

The fault-tolerant scheme of the previous section still may use mid-circuit initializations. Furthermore, to go from \zcref{thm:main} to our flagship application to factoring and, more generally, circuits in $\mathsf{QNC}^0_f$, we also still need to fault-tolerantly implement the unbounded fanout gates. In Section~\ref{sec:delayed}, we deal with mid-circuit initialization. In Section~\ref{sec:proofqnc0f}, we handle unbounded fanout gates and deduce~\zcref{thm:qncf0nisq}. In Section~\ref{sec:factoring}, for the sake of completeness, we give a self-contained proof of the result of~\cite{hoyer2005quantum} showing that factoring can be done in $\mathsf{QNC}^0_f$.

\subsection{Mid-circuit initialization at log depth}
\label{sec:delayed}

Here we address the remaining use of mid-circuit
initialization, using the majority gadget constructed in
\cite[Theorem~4]{aharonov1996limitations}. First, we give an adaptation of that construction to our setting of local stochastic faults.

\begin{lemma}[Delayed initialization gadget]
\label{lem:delayed-initialization}
There are constants $c_{\mathrm{init}}\ge1$ and $\epsilon_{*,\mathrm{init}}>0$
such that for every integer $t>0$ there is a static gadget $\gadget_t$ with
the following properties.
\begin{itemize}
 \item It has depth $t$, width $2^{O(t)}$.
 \item It takes no input and returns one unencoded qubit at time $t$.
 After initializing all qubits to $\ket0$ at time zero, it uses only
 Clifford+$\CCZ$ gates (and discards).
 \item It is $(\INIT,\mathcal F_t)$-fault-tolerant, with exact output
 $\ket0\!\bra0$ for every physical fault with $\mathcal F_t$-avoiding support.
 Its bad family satisfies
 \begin{equation}
  \weightenum{\mathcal F_t}{x}\le c_{\mathrm{init}}x
  \qquad(0\le x\le\epsilon_{*,\mathrm{init}}).
  \label{eq:delayed-init-enumerator}
 \end{equation}
\end{itemize}
\end{lemma}
\begin{proof}
\textbf{Construction.}\enspace
Start with one time-zero initialization. To delay the output by another
$h$ steps, run three disjoint copies in parallel and apply the operation
\[
 \mathsf{M} : (a,b,c)\longmapsto
 \bigl(\MAJ(a,b,c),a\oplus b,a\oplus c\bigr).
\]
This operation $\mathsf{M}$ uses $\CNOT_{a\to b}$ and $\CNOT_{a\to c}$, then Toffoli with target
$a$. Implement Toffoli by conjugating $\CCZ$
by $\Had$ on $a$. Let $h=5$ be the circuit depth and $a_0=11$ its number
of locations, including identity gates on idle wires. Let $j=\lfloor t/h\rfloor$, we use $3^j$ initializations at time zero and run $j$ levels of ternary tree of operations $\mathsf{M}$, retaining only the first output of each \(\mathsf M\) for the next level. Finally, we apply \(t-jh\) identity gates to the remaining qubit.

\paragraph{Resources.}
The depth is $t$. The $3^j$ initializations and $(3^j-1)/2$ majority
circuits give width $3^j$.

\paragraph{Correctness.}
Let $\gadget_0$ be a single initialization at location $\ell_0$ and set $\mathcal F_0=\{\{\ell_0\}\}$.
At level $k+1$, we apply $\mathsf M$ to the outputs of three copies of $\gadget_{kh}$.
Let $\mathcal F_{kh}^{(i)}$ be the bad fault family of the $i$th copy and $L$ the set of locations of this $\mathsf M$. We define
\[
 \mathcal F_{(k+1)h}
 =\{\{\ell\}:\ell\in L\}\boxplus
  \mathop{\boxplus}_{1\le i<i'\le3}
       \bigl(\mathcal F_{kh}^{(i)}\circledast\mathcal F_{kh}^{(i')}\bigr).
\]
Finally, we obtain $\mathcal F_t$ by adding to $\mathcal F_{jh}$ the set $\{\ell\}$ for each of the last $t-jh$ identity gate locations $\ell$.

By \zcref{lem:pauli-fault-reduction}, it suffices to consider Pauli faults, which factor across the three copies.
We show by induction on $k$ that under an $\mathcal F_{kh}$-avoiding fault, $\gadget_{kh}$ outputs $\ket0\!\bra0$.
For $k=0$, the initialization is fault-free.
Under an $\mathcal F_{(k+1)h}$-avoiding fault, $\mathsf M$ is fault-free and at least two of the three copies have $\mathcal F_{kh}^{(i)}$-avoiding fault support.
By induction, each of these two copies outputs $\ket0\!\bra0$.
Since $\MAJ(0,0,c)=0$ in any ordering, the first output of $\mathsf M$ is again $\ket0\!\bra0$ for any operator on the remaining input.
Under an $\mathcal F_t$-avoiding fault, the last $t-jh$ identity gates are also fault-free.
For a physical fault with this support, summing the Pauli terms gives exactly $\ket0\!\bra0$ since the output has trace one.
\par

\paragraph{Weight enumerator.}
There are $a_0$ locations in $\mathsf M$ and three choices of a pair of copies of $\gadget_{kh}$.
Since the copies have disjoint locations, by the sum and product rules of \zcref{claim:ring_of_bad_sets} we have
\[
 \weightenum{\mathcal F_0}{x}=x,\qquad
 \weightenum{\mathcal F_{(k+1)h}}{x}
 \le a_0x+3\bigl(\weightenum{\mathcal F_{kh}}{x}\bigr)^2.
\]
Choose $\epsilon_{*,\mathrm{init}}=1/(12a_0)$. For $0\le x\le\epsilon_{*,\mathrm{init}}$, we have $a_0x+3(2a_0x)^2\le 2a_0x$.
Thus by induction, $\weightenum{\mathcal F_{kh}}{x}\le 2a_0x$ for all $k\le j$.
Including the last $t-jh$ identity gates, we get
\[
 \weightenum{\mathcal F_t}{x}\le \weightenum{\mathcal F_{jh}}{x}+(t-jh)x\le (2a_0+h)x,
\]
which gives \zcref{eq:delayed-init-enumerator} with $c_{\mathrm{init}}=2a_0+h$.
\end{proof}

\subsection{Proof of \zcref{thm:qncf0nisq}}
\label{sec:proofqnc0f}

We are now ready to prove our main result showing that static noisy quantum circuits can fault-tolerantly implement any $\mathsf{QNC}^0_f$ circuit. For the sake of completeness, we recall the definition of this class of circuits below:

\begingroup
\begin{definition}
\label{def:qnc0f}
A $\mathsf{QNC}^0_f$ circuit family $(C_n)_{n\ge1}$ is polynomial-time uniform,
with size $\poly(n)$, depth $O(1)$, and classical inputs and outputs.
The allowed gates are arbitrary single-qubit unitaries (with uniformly
polynomial-time computable entries) and the unbounded fanout gates
\[
 \FANOUT_k\ket{a,y_1,\ldots,y_k}
 =\ket{a,y_1\oplus a,\ldots,y_k\oplus a}
 \qquad (k\ge1).
\]
\end{definition}

\begin{remark}[Choice of elementary gates]
H\o yer and \v{S}palek~\cite[Definition~3]{hoyer2005quantum} define
$\mathsf{QNC}^0_f$ over a fixed discrete gate set. Our \zcref{thm:fanout-ft} below covers arbitrary single-qubit gates.
\end{remark}
\endgroup

The following lemma lets us approximate arbitrary single-qubit
gates over Clifford+$\CCZ$ within polyloglog depth.

\begin{lemma}[{\cite[Theorem~8.3 and Section~13.7]{kitaev2002classical}}]
For a single-qubit unitary $U$ and
$\delta>0$, there is a Clifford+$\CCZ$ circuit $V$ of
size $\polylog(1/\delta)$ and depth $\polyloglog(1/\delta)$,
using $a=\polylog(1/\delta)$ zero ancillas, such that
\(
 \sup_{\|\psi\|=1}
 \bigl\|V(\ket{\psi}\ket{0^a})
             -(U\ket{\psi})\ket{0^a}\bigr\|\le\delta.
\)
\end{lemma}

We are now ready to prove our main result:

\begin{theorem}[Restatement of~\zcref{thm:qncf0nisq}]
\label{thm:fanout-ft}
Any $n$-qubit quantum circuit in $\mathsf{QNC}^0_f$ can be efficiently compiled into a fault tolerant circuit on $\poly(n)$ qubits with depth $O(\log n)$ and all qubits initialized at time zero. No mid-circuit measurements or classical adaptivity are required.
\end{theorem}

\begingroup
\begin{proof}
Let $s=\poly(n)$ be the size of the $\mathsf{QNC}^0_f$ circuit.

\paragraph{Construction.}\enspace
By the preceding lemma, we can approximate each single-qubit gate to accuracy
$1/(100s)$ over Clifford+$\CCZ$, with total error at most $1/100$.
Implement $\FANOUT_k$ exactly by copying the control to $k$ zero ancillas,
applying the target CNOTs in parallel, and uncomputing the copies.
Choose $n_L=\Theta(\log n)$ by \zcref{lem:good-qltc} and prepare the encoded
input and all gate resources in parallel. Use \zcref{lemma:transversal-gadget}
for logical CNOTs and \zcref{prop:fully-quantum-np25} for the remaining gates.
As in \zcref{thm:main}, apply EC to waiting blocks and decode each output block after measurement.
Replace each initialization at time $t>0$ by $\gadget_t$ of \zcref{lem:delayed-initialization}
running from time zero to $t$.

\paragraph{Resources.}\enspace
The factories take depth $O(n_L)$. Since the original circuit has constant depth,
the fanout gates require $O(\log n)$ logical CNOT layers of constant physical depth each.
Gate synthesis requires $\polylog n_L$ layers of physical depth $\polylog n_L$ each.
Thus the total depth is
\begin{equation}
 T=O(n_L)+O(\log n)+\polylog n_L=O(\log n).
 \label{eq:fanout-ft-depth}
\end{equation}
Thus, the delayed initializations have width $2^{O(T)}=\poly(n)$.

\paragraph{Fault tolerance.}\enspace
Before replacing the initializations, let $\mathcal F$ be the $\boxplus$-sum of the bad families
of all factories, gates and EC gadgets, together with all $\lceil cn_L/10\rceil$-subsets of
the measurement locations of each output block, as in \zcref{thm:main}.
Let $\mathcal F_{\mathrm{fanout}}$ be obtained from $\mathcal F$ by substituting
$\mathcal F_t$ at each initialization at time $t>0$.
Count such an initialization as faulty if the fault support in $\gadget_t$ contains
a member of $\mathcal F_t$. By construction, an $\mathcal F_{\mathrm{fanout}}$-avoiding
support then gives an $\mathcal F$-avoiding support in the original fault tolerant simulation.
Every gagdet $\gadget_t$ outputs a multiple of $\ket0\!\bra0$
by \zcref{lem:delayed-initialization}.
Thus the decoded output has the distribution of the synthesized circuit.

Each gadget in $\mathcal F$ contributes at most $e^{-\Omega(n_L)}$ by
\zcref{lemma:transversal-gadget,lemma:ec-gadget,prop:fully-quantum-np25},
and each output block contributes at most $2^{n_L}x^{\lceil cn_L/10\rceil}$.
Hence, for sufficiently small $x$, \zcref{lem:witness-substitution,lem:delayed-initialization} give
\begin{equation}
 \weightenum{\mathcal F_{\mathrm{fanout}}}{x}
 \le \weightenum{\mathcal F}{c_{\mathrm{init}}x}
 \le \poly(n)e^{-\Omega(n_L)}.
 \label{eq:delayed-init-substitution}
\end{equation}
Each physical gate can be implemented by $O(1)$ one- and two-qubit gates.
Counting a gate as faulty if any of these locations is faulty increases the local
stochastic error rate by at most a constant factor. For sufficiently small physical error rate and sufficiently large constant in
$n_L=\Theta(\log n)$, the union bound gives failure probability at most $1/100$.
Including the synthesis error, the total variation distance is at most $1/50$.
\end{proof}
\endgroup

\subsection{Proof of~\zcref{cor:factoring}}
\label{sec:factoring}

By H\o yer and \v{S}palek~\cite[Section~7.3]{hoyer2005quantum},
Shor's quantum subroutine admits $\mathsf{QNC}^0_f$ circuits, with polynomial-time classical pre- and
post-processing. It follows that:

\begin{cor}[Restatement of~\zcref{cor:factoring}]
\label{cor:shor-log-depth}
Factoring can be efficiently computed by a log-depth noisy quantum circuit with polynomial-time classical pre- and
post-processing.
\end{cor}

For completeness, we describe how H\o yer and \v{S}palek~\cite{hoyer2005quantum} compile Shor's algorithm, along with several simplifications.

\begin{proof}
First we recall how Shor's factoring algorithm works~\cite{shor1999polynomial}. Given an $n$-bit composite integer $N$, we wish to find a nontrivial factor of $N$.
We may assume $N$ is odd and not a perfect power.
We sample a uniformly random $a\in\mathbb Z_N^\times$.
Let $f(x)=a^x\bmod N$, let $r$ be the order of $a$ modulo $N$ and set $Q=2^{2n}$.
We prepare a uniform superposition, compute $f$ and apply the inverse quantum Fourier transform (QFT) to the first register,
\begin{align}
 \frac{1}{\sqrt Q}\sum_{x=0}^{Q-1}\ket{x}\ket{0^n}
 \longmapsto \frac{1}{\sqrt Q}\sum_{x=0}^{Q-1}\ket{x}\ket{f(x)}
 \longmapsto \frac{1}{Q}\sum_{x,y=0}^{Q-1}e^{-2\pi ixy/Q}\ket{y}\ket{f(x)} \label{eq:shor-quantum-part}
\end{align}
We measure $y$ and compute the continued fraction expansion of $y/Q$.
With probability $\Omega(1/\log n)$, $|y/Q-s/r|\le 1/(2Q)$ for some $s$ coprime with $r$~\cite{shor1999polynomial}. Since $Q>r^2$, $s/r$ is a convergent in the continued fraction of $y/Q$. Thus we can find $r$ by computing the continued fraction and its convergents. If we find such $r$ and it is even, we compute $\gcd(a^{r/2}-1,N)$ and return it if it is a nontrivial factor.
For at least half the choices of $a$, the order $r$ is even and $\gcd(a^{r/2}-1,N)$ is a nontrivial factor~\cite{shor1999polynomial}.
Thus one trial succeeds with probability $\Omega(1/\log n)$. We run $O(\log n)$ independent trials in parallel, each with a fresh choice of $a$ to obtain success probability at least \(9/10\).

Cleve and Watrous~\cite{cleve2000fast} implemented the quantum part,~\zcref{{eq:shor-quantum-part}}, in logarithmic depth. We explain how fanout reduces this to constant depth~\cite[Theorems~4.8 and~4.12]{hoyer2005quantum}.

\textit{Modular exponentiation.}\enspace
Writing $x=\sum_{j=0}^{2n-1}2^jx_j$, we supply the classically precomputed $a_j=a^{2^j}\bmod N$ as inputs. To compute $f(x)=(\prod_j a_j^{x_j})\bmod N$, we select $1$ or $a_j$ according to $x_j$, multiply and take the remainder. Multiplying $\poly (n)$ $n$-bit numbers can be done exactly in $\mathsf{TC}^0$~\cite{reif1987threshold,hesse2002uniform}, i.e., polynomial-size constant-depth circuits of unbounded fan-in threshold gates (and fanout gates). Below we will show how to implement $\mathsf{TC}^0$ approximately in $\mathsf{QNC}^0_f$.

\textit{Quantum Fourier transform.}\enspace
We describe the forward QFT, which we run in reverse in Shor's algorithm. We first prepare $\ket{x}\ket{\psi_x}$ from $\ket{x}$, where
\[
 \ket{\psi_x}=\frac{1}{\sqrt Q}\sum_{y=0}^{Q-1}e^{2\pi ixy/Q}\ket y
 =\bigotimes_{j=1}^{2n}\frac{\ket0+e^{2\pi ix/2^j}\ket1}{\sqrt2}.
\]
For each $i<j$, $x_i$ controls a phase rotation by $2\pi 2^{i-j}$ on the $j$th qubit initialized to $\ket+$.
We fan out both operands, apply all these gates in parallel and undo the fanout. Each controlled phase gate uses two CNOTs and single-qubit gates.

It remains to erase $x$. To do so we first make $k=O(\log n)$ copies of $\ket{\psi_x}$.
Indeed, applying the map $(y_1,\ldots,y_k)\mapsto(y_1,y_2-y_1,\ldots,y_k-y_{k-1})$ modulo $Q$ to $\ket{\psi_0}^{\otimes(k-1)}\ket{\psi_x}$ gives $\ket{\psi_x}^{\otimes k}$~\cite{cleve2000fast}. Both this map and its inverse (prefix sums) are in $\mathsf{TC}^0$, so we can compute the map and use its inverse to erase the input.
Using the copies $\ket{\psi_x}$, we can (approximately) reconstruct $x$ and thus erase the original $\ket{x}$
\[
\begin{aligned}
|x\rangle|\psi_x\rangle
&\longmapsto |x\rangle|\psi_x\rangle^{\otimes k}
&\overset{\approx}{\longmapsto} |x\rangle|\psi_x\rangle^{\otimes k}|x\rangle
&\longmapsto |0\rangle|\psi_x\rangle^{\otimes k}|x\rangle
&\longmapsto |0\rangle|\psi_x\rangle.
\end{aligned}
\]

To estimate $x$,~\cite{cleve2000fast} coherently records the $X$-basis single-qubit measurement outcomes on half the remaining copies and the $Y$-basis outcomes on the other half (setting aside one copy $\ket{\psi_x}$). For each $j$, we estimate the phase $\theta_j=x/2^j\bmod 1=(0.x_{j-1}\cdots x_0)_2$ by the measurement statistics on the $j$-th qubits of each measured copy. Counting the 4 outcomes $X+,Y+,X-,Y-$ allows us to estimate to $\theta_j$ to precision $1/4$. A Chernoff bound gives estimate error strictly below $1/4$ for all $\theta_j$ except with probability $\delta = 2ne^{-\Omega(k)}$. In particular, if the most frequent outcome is $Y+$, then $\theta_j \in (0,1/2)$, so $x_{j-1}=0$. Similarly if the most frequent outcome is $Y-$ then $x_{j-1}=1$. For $X+$ the phase $\theta_j$ lies in $[0,1/4)$ or $(3/4,1)$, so the first two bits are $00$ or $11$, i.e., $x_{j-1}=x_{j-2}$. For $X-$ they are $01$ or $10$, so $x_{j-1}=x_{j-2} \oplus 1$. Then we can then recover $x_0,x_1, ...$ from the $\theta_j$ estimates.

Comparing the counts and recovering all bits are standard arithmetic and can be done in $\mathsf{TC}^0$~\cite{reif1987threshold,hesse2002uniform}. We CNOT the estimate into the original register $\ket{x}$, then uncompute the estimate and undo the copying, leaving $\ket{\psi_x}$. If the estimate is wrong with probability $\delta$, the trace distance error can be shown to be at most $2\sqrt\delta$~\cite{cleve2000fast}.

\textit{Threshold gates.}\enspace
It remains to (approximately) implement the $\mathsf{TC}^0$ circuits in $\mathsf{QNC}^0_f$~\cite{hoyer2005quantum}. The most basic gate is the threshold test: to test $|z|=t$ for $z\in\{0,1\}^m$, we use phase kickback on a cat state prepared by a Hadamard gate followed by fanout. Each $z_i$ controls a phase $e^{i\theta}$ on qubit $i$. We undo fanout and apply a phase $e^{-it\theta}$ to the first qubit,
\begin{align}
 \frac{\ket{0^m}+\ket{1^m}}{\sqrt2}
 \longmapsto \frac{\ket{0^m}+e^{i\theta |z|}\ket{1^m}}{\sqrt2}
 \longmapsto \frac{\ket0+e^{i\theta(|z|-t)}\ket1}{\sqrt2}\ket{0^{m-1}} \longmapsto \underbrace{H \left(\frac{\ket0+e^{i\theta(|z|-t)}\ket1}{\sqrt2}\right)}_{=\ket{0} \text{ if } |z|=t}.
 \label{eq:phase-kickback}
\end{align}
We do this in parallel for $\theta=2\pi j/L$, $0\le j<L$, with $L>m$ to obtain a register $y$.
If $|z|=t$, then we get $y=0^L$. Otherwise,
\begin{align}
 \mathbb E|y|=\sum_{j=0}^{L-1}\left|\frac{1-e^{2\pi i j(|z|-t)/L}}{2}\right|^2
 =\sum_{j=0}^{L-1}\sin^2\!\left(\frac{\pi j(|z|-t)}{L}\right)=\frac L2,
 \qquad \operatorname{Var}(|y|)\le\frac L4.
 \label{eq:y-large-weight}
\end{align}

Thus we have reduce to the problem of distinguishing between the case $y=0^L$ and the case $y$ has large Hamming weight of~\zcref{eq:y-large-weight}. We apply the same phase kickback on cat state procedure in~\zcref{eq:phase-kickback} with $y$ as controls (rather than $z$), phase $e^{ 2\pi i/L}$ and target weight $0$, the output qubit is in state $\ket{0}$ with probability $\mathbb E\cos^2(\pi|y|/L)$. This probability is $1$ in the first case and at most $\pi^2\operatorname{Var}(|y|)/L^2\le\pi^2/(4L)$ in the second.

To go from the threshold equality test to $\mathsf{TC}^0$, we compute the threshold function $\mathsf{1}_{|z|\ge t}$ by taking the parity of the equality tests for $t,\ldots,m$ in parallel. Parity is fanout conjugated by Hadamards. As above, the estimate error converts to $O(\sqrt {m/L})$ error in trace distance.

We choose $k=O(\log n)$ and $L=\poly(n)$ so the trace distance error is most $1/100$, and apply \zcref{thm:fanout-ft} once to the $\mathsf{QNC}^0_f$ circuit. The additional discrete gate set synthesis and logical errors are each at most $1/100$, giving success probability above $2/3$.
\end{proof}

\printbibliography

\appendix

\end{document}